%% file: ms.tex
\documentclass[twocolumn]{aastex631}
\usepackage{amsmath}
\input{numbers.tex}

\newcommand{\gdr}{\textit{Gaia}~DR4}
\newcommand{\Mj}{M_{\rm J}}
\newcommand{\Me}{M_\oplus}
\newcommand{\zenodoDOI}{10.5281/zenodo.25757462}

\submitjournal{AJ}
\shorttitle{HZ giant-planet candidates in Gaia DR4}
\shortauthors{Chawla \& Dubey}

\begin{document}

\title{Habitable-zone Giant-planet Candidates with Astrometric Masses from Gaia DR4: Targets for Exomoon and Trojan Searches}

\author[0009-0009-6806-8566]{Sehaj Hitesh Chawla}
\affiliation{Independent Researcher, Chicago, IL, USA}
\correspondingauthor{Sehaj Hitesh Chawla}
\email{sehaj.chawla44@gmail.com}

\author[0000-0002-7033-209X]{Dwaipayan Dubey}
\affiliation{Universit\"ats-Sternwarte, Fakult\"at f\"ur Physik, Ludwig-Maximilians-Universit\"at M\"unchen, Scheinerstr.~1, D-81679 M\"unchen, Germany}
\affiliation{Exzellenzcluster `Origins', Boltzmannstr.~2, D-85748 Garching, Germany}

\begin{abstract}
Giant planets in the habitable zone (HZ) could host habitable moons and Trojan planets, but most known ones have only minimum masses. \textit{Gaia} DR4 provides astrometric orbits for thousands of nearby companions, and hence true masses if they are dark. We find about \Nohz\ giant-planet candidates (\NohzLumDownS--\NohzLumUpS\ for luminosity shifts of $\pm0.025$\,dex) that are more likely than not to have masses below $13\,\Mj$ and orbits in the optimistic HZ. Of these, \Nnew\ are in systems with no known planet, \NAB\ have the most reliable DR4 solutions, and \Nhundred\ lie within 100\,pc. The \textit{Gaia} consortium's exoplanet probabilities sum to only about \sumPexo\ among the \NpexoHz\ candidates that have one. A refit of the epoch astrometry of the \NlongP\ candidates with DR4 periods above 1400\,d, assuming a log-flat period prior and substellar companions, leaves \NrefitStayPhrase\ likely in the HZ. For \Nwindow\ candidates a moon could be dynamically stable and, on average, below the runaway-greenhouse flux; for \NwinPeri\ of them it would exceed that flux near pericenter. Trojans survive $10^4$ orbits in \Ntrojan\ systems at the DR4 eccentricities, and in about \NtrojanPrior\ (\trojRangeLo--\trojRangeHi) for a plausible eccentricity distribution. At periods of 800--2000\,d we find \gamLong\ (\gamLongLo--\gamLongHi) HZ giants of 1--13\,$\Mj$ per 100 stars per unit $\ln P$ for the RV mass function (\gamFlat--\gamSteep\ for others). RV surveys predict \gamCum--\gamCumMass. Without previously known planets, our rate has a lower limit of \gamNoKnown. We give RV predictions and a machine-readable list.
\end{abstract}


\section{Introduction} \label{sec:intro}

The moons of giant planets in the habitable zone (HZ) are among the most plausible places for life other than Earth-like planets \citep{Williams1997, Heller2014}. No moon of a planet orbiting a star has been confirmed. The two candidates reported from \textit{Kepler} photometry, Kepler-1625b~I and Kepler-1708b~I, remain debated \citep{Teachey2018, Kreidberg2019, Kipping2022, Heller2024, Kipping2024}, and JWST has begun to exclude moons as small as $0.1\,R_\oplus$ around a temperate rocky planet \citep{Kipping2026}. Beyond planets around stars, radial velocities have given strong evidence for a satellite of a directly imaged brown-dwarf companion \citep{Hoy2026}, and JWST photometry has revealed candidate transiting moons of a young planet of about $8.5\,\Mj$ in the Orion Nebula \citep{Vanderburg2026}. The Solar System suggests that such moons can be large: Ganymede and Titan are both larger in radius than Mercury, and a gas giant of several Jupiter masses that forms beyond the water ice line with a massive circumplanetary disk could build satellites as massive as Mars \citep{Heller2015}.

A moon's climate depends on more than the starlight it receives. Reflected light and thermal emission from the planet add to its energy budget, and tidal heating can be strong enough to push an otherwise temperate moon into a runaway greenhouse \citep{Heller2012, Heller2013}. The moon's orbit must also survive for the age of the system, which requires it to stay well inside the planet's Hill sphere \citep{Domingos2006, RosarioFranco2020} even as tides raised on the planet push it outward \citep{Barnes2002, Briseno2026}. Together, the stability limit and what \citet{Heller2013} call the habitable edge, the inner limit set by heating, bound a circumplanetary habitable zone whose extent depends on the mass and orbit of the planet as well as on the star.

Trojan planets, which share a giant planet's orbit near its $L_4$ or $L_5$ Lagrange point, are a second kind of potentially habitable body in such systems. For circular orbits they are linearly stable when $M_2/(M_1+M_2)$ is below the critical value of about 0.0385 found by \citet{Gascheau1843}. In the elliptic problem the linearly stable range of mass ratio changes with the giant's eccentricity \citep{Danby1964}, the stable region around $L_4$ and $L_5$ shrinks as the eccentricity grows \citep{Nauenberg2002}, and the long-term survival of Trojans depends on both \citep{Laughlin2002, Robutel2024}. Trojan configurations have been modeled for individual systems such as HD~23079 \citep{Dvorak2004, Eberle2011}, one of our highest-ranked targets, whose moons have also been studied \citep{Cuntz2013}. \citet{Kane2025} examined the HZ dynamics of Gaia-4 and Gaia-5, two systems found in \textit{Gaia} DR3 astrometry and confirmed with radial velocities (RVs; \citealt{Stefansson2025}).

Target lists for both exomoon and Trojan studies have so far been drawn almost entirely from transit and RV surveys. \citet{Kane2016} identified Kepler candidates in the HZ, \citet{Hill2018} studied the giant planets among them and computed their Hill radii, and \citet{Hill2023} extended the census to all known HZ planets. \citet{Hinkel2013} examined the moons of known HZ giants, and \citet{Dobos2022} ranked known planets as hosts of habitable moons using a model that includes tidal heating. Both kinds of survey have drawbacks for this purpose. Transiting giants are rare at the long periods that place them in the HZ of a Sun-like star, and RV planets have only a minimum mass, $M\sin i$. Moon stability is sensitive to that mass, because the stable region scales as $M^{1/3}$ and the largest moon that survives tidal migration as $M^{8/3}$ (Section~\ref{sec:moons}).

The fourth \textit{Gaia} data release (\gdr; \citealt{GaiaDR4}) removes both limitations for a large sample of nearby stars. Its orbital solutions come from two pipelines, one designed for unresolved binaries and one for exoplanets \citep{Sahlmann2026}, and the \Ncand\ sources with exoplanet candidates are collected in a dedicated catalog \citep{Sozzetti2026}. An astrometric orbit includes the inclination, and the mass of a dark companion then follows from the stellar mass and the parallax. The orbital periods extend from days to somewhat beyond the 66-month span of the data, which covers the HZ of FGK stars, and because the astrometric signal falls off as $1/d$, the hosts are necessarily nearby. \citet{Segransan2026} validate the orbits and study the brown-dwarf desert, \citet{Bowler2026} measure the eccentricity distribution of the giants, and \citet{Dubey2026} find that candidates with wide stellar companions tend to orbit in the same sense as their companions. \citet{Sozzetti2026} identify DR4 candidates around stars on the target list of the Habitable Worlds Observatory (HWO), and \citet{LiJ2026} find long-period giants around such stars by combining HARPS velocities with \textit{Hipparcos}--\textit{Gaia} astrometry. To our knowledge, no published study has examined which of the companions orbit in the HZ. The only such list we know of is an unrefereed ranking of DR4 HZ candidates by planet probability, posted as a software repository without moon or Trojan dynamics \citep{PlanetsOfInterest2026}; 189 of its 293 candidates are in our HZ sample, including 17 of its 20 highest ranked.

Here we carry out the HZ, moon-stability and Trojan calculations for all DR4 exoplanet candidates with an astrometric orbital solution. We estimate for each companion the probability that it lies in the HZ with a mass below $13\,\Mj$ if it is dark, compute the stability and tidal limits on its moons, and test the survival of Trojan companions with $N$-body integrations. We compare the DR4 orbits of previously known planets with the literature and use those planets to calibrate a completeness-corrected occurrence rate. Radio technosignature searches select nearby stars with potentially habitable worlds, and we therefore check which of the hosts lie in fields already observed by the Breakthrough Listen program \citep{Isaacson2017, Enriquez2017, Price2020}; broadband searches of nearby \textit{Gaia} stars are complementary \citep{Croft2026}.

The data and our vetting are described in Section~\ref{sec:data} and the calculations in Section~\ref{sec:methods}. Section~\ref{sec:validation} tests the DR4 orbits against known planets, radial velocities and the epoch astrometry. Section~\ref{sec:results} presents the HZ sample, the moon and Trojan results and the highest-ranked targets. Section~\ref{sec:sens} tests the sensitivity of the results to our assumptions, Section~\ref{sec:discussion} discusses their limitations and Section~\ref{sec:conclusions} summarizes our conclusions.

\section{Data and Sample Selection} \label{sec:data}

Several counts in this section refer to the \Nohz\ HZ candidates that we select in Section~\ref{sec:hz}.

\subsection{The DR4 Exoplanet Candidates} \label{sec:dr4}

We retrieved the \Nentries\ entries (\Ncand\ unique sources) of the \texttt{gaiadr4.gaia\_exoplanet\_candidates} table from the \textit{Gaia} archive. Each candidate carries an identifier of the form Gaia-ASOI-NNNNN (astrometric object of interest), which we use throughout. The catalog combines astrometric, spectroscopic and transit detections \citep{Sozzetti2026}; we removed the \Nrej\ entries whose comment field marks them as rejected, spurious, or a spectroscopic or eclipsing binary. For each remaining source we took the orbit from \texttt{nss\_two\_body\_orbit} and from its supplementary table \texttt{nss\_two\_body\_orbit\_supp}, which holds solutions for some sources that do not appear in the main table. We kept solutions of type \texttt{Orbital} and \texttt{OrbitalAlternative} with a positive semimajor axis and parallax, preferring the \texttt{Orbital} solution where both exist and otherwise the one with the highest significance. Solutions of type \texttt{OrbitalPoorlyConstrained} are excluded from the baseline and tested in Section~\ref{sec:sens}.

The two solution types come from different pipelines. \texttt{Orbital} solutions are produced by the unresolved-binary pipeline and published only above a significance of about 5, where the significance is $a_0/\sigma_{a_0}$ and $a_0$ is the semimajor axis of the photocenter orbit, whereas \texttt{OrbitalAlternative} solutions come from the exoplanet pipeline, whose thresholds are lower \citep{Sahlmann2026, Sozzetti2026}. Of the \Nohz\ companions that we select below as habitable-zone (HZ) candidates (Section~\ref{sec:hz}), \NorbOhz\ have \texttt{Orbital} and \Nalt\ \texttt{OrbitalAlternative} solutions. Of the latter, \NsigLow\ have $a_0/\sigma_{a_0}<5$ and \NsigVeryLow\ have $a_0/\sigma_{a_0}<3$. For these the mass is barely constrained and, like the eccentricity (Section~\ref{sec:census}), probably overestimated, because a noisy $a_0$ is biased high. Table~\ref{tab:top} and the machine-readable table give the significance of every solution.

Host masses $M_1$ come from the isochrone-based values in \texttt{nss\_masses} (and its supplementary table), taking the row that belongs to the adopted orbit. Where none exists we use the mass in the \texttt{ap\_xp} table, with a 10\% uncertainty. That mass comes from the Final Luminosity Age Mass Estimator (FLAME), the module of the \textit{Gaia} Data Processing and Analysis Consortium (DPAC) that derives masses, ages and luminosities from isochrones \citep{Creevey2023, Creevey2026}. Keeping hosts with $0.08<M_1<1.6\,M_\odot$ leaves \Nastro\ astrometric orbits. Table~\ref{tab:selection} lists the number of objects remaining after each step.

\input{table_selection.tex}

\subsection{Stellar Luminosity and Temperature} \label{sec:stellar}

The HZ boundaries depend on the stellar luminosity $L$ and effective temperature. Colors and absolute magnitudes are first corrected for extinction. We integrate the extinction density of the three-dimensional dust map of \citet{Vergely2022} along each line of sight in 1\,pc steps. The map covers $|X|,|Y|\le3$\,kpc and $|Z|\le400$\,pc, sampled at 5\,pc with a resolution of 10\,pc \citep[see also][]{Lallement2022}, and contains \pctInCube\% of our sight lines entirely; for the others we integrate the part inside it. We convert the resulting $A_0$ to $A_G$, $A_{\rm BP}$ and $A_{\rm RP}$ with the color-dependent coefficients of \citet[their Table~1]{Babusiaux2018}, iterating because the coefficients depend on the intrinsic color. Within 100\,pc a 10\,pc kernel cannot resolve individual clouds; maps with parsec-scale resolution exist \citep{Edenhofer2024}, but the extinction is so small there that the choice hardly matters (Section~\ref{sec:sens}).

The catalog temperatures and luminosities cannot be used for all hosts. For a group of nearby red dwarfs, the temperatures from the General Stellar Parametrizer from Photometry (GSP-Phot) are close to 6000\,K and the FLAME luminosities are several times too high. Taken at face value, these values would place many companions of cool stars in the HZ. The likely cause is the degeneracy between temperature and extinction in fits to low-resolution spectrophotometry \citep{Andrae2023}. We therefore derive a temperature from the dereddened color $(G_{\rm BP}-G_{\rm RP})_0$, using a monotonic relation built from the sigma-clipped median GSP-Phot temperature of the candidate hosts in color bins 0.05\,mag wide, starting at $(G_{\rm BP}-G_{\rm RP})_0=0.1$. In each bin we use the hosts with $\varpi>10$\,mas if there are at least eight, and otherwise all hosts with $\varpi>3$\,mas, whose colors are dereddened with the dust map; the hosts with wrong temperatures are too few to shift these medians. The relation reaches \tcolMax\,K in its bluest bin, centered at $(G_{\rm BP}-G_{\rm RP})_0=\bprpBlue$. We keep the GSP-Phot temperature unless it differs from the color temperature by more than 500\,K, which happens for \pctTeffBad\% of the sample. In that case we adopt the color temperature, except for stars bluer than that bin for which GSP-Phot gives the hotter value. \NteffHotW\ HZ hosts are hotter than 7200\,K (up to \maxTeffHz\,K), the upper limit of the HZ boundaries of Section~\ref{sec:hz}, and for them we evaluate the boundaries at 7200\,K.

The luminosity is then
\begin{equation}
\log_{10}(L/L_\odot) = -0.4\,(M_G + {\rm BC}_G - 4.74),
\end{equation}
where $M_G$ is the extinction-corrected absolute $G$ magnitude from the parallax and ${\rm BC}_G$ is the bolometric correction polynomial of \citet[their Table~4]{Andrae2018}, evaluated within its 3300--8000\,K range of validity. We compared these luminosities with the FLAME values for the hosts within 200\,pc that have a reliable GSP-Phot temperature. For the \NLumHot\ hosts of 4500\,K or more, the median offset (ours minus FLAME) is \dLumMedHot\,dex and the scatter (1.48 times the median absolute deviation) is \dLumSigHot\,dex. For the \NLumCool\ cooler hosts the median offset is \dLumMedCool\,dex, even where the temperatures agree, but only \Ncool\ of the HZ hosts are this cool. We adopt \lumErr\,dex, the scatter for the warmer hosts, as the calibration uncertainty of $L$, to which the Monte Carlo adds the parallax error. Because the two methods share the photometry and parallax, this scatter is a lower limit to the true error; the luminosity shifts in Section~\ref{sec:sens} bracket the systematic part. We assign temperature uncertainties of 100\,K to GSP-Phot values and 150\,K to color temperatures. The uncertainty in the extinction is not propagated, which matters only for the few distant hosts with large $A_G$ (Section~\ref{sec:sens}).

\subsection{Reliability Tiers and Vetting} \label{sec:vetting}

Some DR4 orbits are spurious, and some real orbits are caused by stellar companions. We sort the solutions into four tiers using the validation table that DPAC released with DR4 \citep{Segransan2026}. The tiers measure how far the DR4 solution can be trusted as the orbit of a dark companion, not whether a planet exists. A known planet can therefore sit in a low tier if its DR4 orbit is poor (Section~\ref{sec:validation}). The machine-readable table flags separately the planets that are confirmed by an independent period match or by radial velocities. Tier A is the DPAC \texttt{gold\_sample}, which is drawn only from G9--M1.5 dwarfs within 200\,pc that have spectroscopic metallicities \citep{Segransan2026}; all tier A hosts are cooler than \maxTeffA\,K. Tier B is the DPAC \texttt{strict\_sample}, together with any solution for which $p_{\rm dark}>0.5$, where $p_{\rm dark}$ is the DPAC probability, from a color--magnitude test, that the companion is dark. Of the tier B HZ candidates, \NpdOnly\ enter through $p_{\rm dark}$ alone, \NpdOnlyHot\ of them around hosts hotter than 6000\,K, where $p_{\rm dark}$ is least reliable (next paragraph). They are marked in Table~\ref{tab:top} and the machine-readable table. Tier D overrides the other tiers. A solution is placed in it if (i) more than 10\% of its image windows are multi-peaked (\texttt{ipd\_frac\_multi\_peak}~$>10$), which suggests an unresolved neighbor; (ii) it has $P<1$\,yr and a large scan-angle-dependent signal (\texttt{astro\_scanangle\_ampl35\_over\_error}~$>5$; \citealt{Holl2023a}); (iii) the host is a white-dwarf candidate; or (iv) DPAC preferred a scan-angle harmonic model to a Keplerian orbit on the Bayesian information criterion ($\Delta{\rm BIC}<0$). Tier C holds everything else.

Most of tier C has not been validated. In the HZ sample, \NCnoval\ of the \NC\ tier C planets have no entry in the DPAC validation table. A low $p_{\rm dark}$ does not move a solution out of its tier, because for F and G hosts the color--magnitude test behind $p_{\rm dark}$ cannot separate dark from luminous companions \citep[Section~3.4.2]{Segransan2026}. Known planets show this: of the \NknownPd\ previously known HZ planets that have a $p_{\rm dark}$, \NknownPdLow\ have $p_{\rm dark}<0.1$. Tier B also contains \NBpdLow\ HZ candidates from the \texttt{strict\_sample} that have $p_{\rm dark}<0.5$. Section~\ref{sec:rvcheck} gives an independent test against luminous companions from the DR4 spectroscopy. The renormalized unit weight error (RUWE), the usual sign of an unmodeled companion, cannot help either: it is undefined in DR4 for \NruweNull\ of the \Nohz\ HZ hosts, whose \texttt{gaia\_source} astrometry is taken from the orbital solution.

DPAC also gives two further quantities \citep{Sozzetti2026}. The first is an exoplanet probability, $P_{\rm exo}$: the probability that the companion is a dark object below $20\,\Mj$ (DPAC's definition of an exoplanet, not our $13\,\Mj$ limit), estimated from the position of the host relative to the single-star and binary sequences. The second is an upper limit on the companion mass that allows for light from the companion. We do not use them in the tiers, but we report them. Of the \Nohz\ HZ candidates, \NpexoHi\ have $P_{\rm exo}\ge0.5$ (\NpexoHiAB\ of them in tiers A and B), \NpexoLo\ have $P_{\rm exo}<0.5$ and \NpexoNone\ have no value. The sum of $P_{\rm exo}$ over the \NpexoHz\ that have one is \sumPexo, which is the number of planets expected among them if the probabilities are calibrated. They may not be: for the \NpexoKnown\ previously known HZ planets that have a value they sum to only \sumPexoKnown, so the sum is a rough guide rather than a calibrated count. The upper mass limit is below $30\,\Mj$ for only \NmupLow\ of the \NmupKnown\ that have one and above $80\,\Mj$ for \NmupHigh\ (\NmupHighAB\ of the \NmupKnownAB\ in tiers A and B), so for most of the sample the DR4 masses are planetary only if the companion is dark. We therefore refer to the members of the HZ sample as giant-planet candidates, or HZ candidates for short; where we write ``planet'' for one of them, a candidate is meant.

Spurious periods are a second concern, and we flag them in two ways. Both flags lower a target's ranking (Section~\ref{sec:ranking}) but do not move it to tier D. Periodogram searches of \textit{Gaia} astrometry are prone to spurious signals at the scanning-law frequencies $f_{mn}=5.8\,m+n$\,yr$^{-1}$ for small integers $m$ and $n$ \citep{Holl2023a, RamirezDelgado2026}. We flag periods within 2\% of $1/f_{mn}$ for $m\in\{0,1,2\}$ and $|n|\le3$. This flags \Nscanaliasall\ solutions in the full sample and \Nscanalias\ in the HZ sample. We separately flag the \Nyearalias\ HZ candidates with periods within 10\% of one year. 

These fixed tests miss combinations of a true frequency with the sampling frequencies, which depend on each source's own scan pattern \citep{RamirezDelgado2026}. Following their recommendation, we computed for every HZ candidate the spectral window of its DR4 field-of-view transits (the individual passages of the star across the \textit{Gaia} focal plane; Section~\ref{sec:epoch}), $W_k(f)=|\sum_j\exp[i(2\pi f t_j+k\psi_j)]|/N$ for $k=0$, 1 and 2, where $\psi_j$ is the scan angle, and listed its main sidelobes ($W_k\ge0.3$) at periods of 50--10{,}000\,d. We flag a planet if its frequency lies within $1/(2T)$ of a sidelobe or of a sidelobe combined with the one-year parallax frequency, where $T$ is the span of its transits. This flags \NawFlag\ HZ candidates (\NawFlagAB\ in tiers A and B). Most of these flags are chance coincidences, however. The flagged frequency ranges cover on average \pctAwCover\% of the periods in the HZ sample, so about \NawExp\ planets would be flagged by chance. The test also flags \NawKnownFlag\ of the \NawKnown\ known HZ planets whose DR4 periods match the literature. Counting only strong sidelobes ($W_k\ge0.5$) flags \NawStrong\ planets where \NawStrongExp\ would be expected by chance, and \NawKnownStrongW\ of the \NawKnown\ known planets. The HZ periods therefore show no detectable clustering near the aliases of their own sampling. Because a large part of the period range is flagged, the test has little power, and it cannot single out individual aliases. We report the flag in the machine-readable table but do not use it in the ranking.

A wide stellar companion can disturb an astrometric orbit, so we searched around every host for stars within a projected 10,000\,au that meet the parallax and proper-motion criteria of \citet[their Equations~2 and 3]{ElBadry2021} for bound pairs, neglecting the host's proper-motion errors. Repeating the search around positions shifted by $0.5^\circ$ in declination, with each host's parallax and proper motion, finds \wideChancePhrase, so chance alignments are negligible. Wider pairs also exist: \wideFar\ hosts have a companion at 10,000--20,000\,au, \wideFarOnly\ of them with none closer (Gaia-ASOI-\wideFarNames); these wider companions are listed in the repository (\texttt{results/wide\_summary.json}) but not in the machine-readable table. Such a companion can affect a DR4 orbit in two ways. Within about 2\arcsec\ it can shift the photocenter by different amounts at different scan angles \citep[see][for the separations at which DR4 resolves companions]{Ziegler2026}. A close companion also accelerates the host. Over the DR4 baseline of $T_{\rm obs}=66$\,months, a companion of mass $M=1\,M_\odot$ at projected separation $r_\perp$ displaces the host by up to $\frac12(GM/r_\perp^2)(T_{\rm obs}/2)^2$. Where this exceeds $a_0$, the acceleration alone could distort or mimic the orbit. Both conditions are flagged in the machine-readable table but do not enter the score. A bright neighbor can disturb the astrometry even if it fails the tests for a bound pair, so we also flag the \NbrightNb\ hosts with a brighter star within 10\arcsec\ (Gaia-ASOI-\brightNbNames). Finally, \NaccSol\ HZ hosts (\NaccSolAB\ in tiers A and B) also have a DR4 acceleration solution in \texttt{nss\_acceleration\_astro}, which may indicate a further, longer-period companion.

\section{Methods} \label{sec:methods}

Table~\ref{tab:notation} summarizes the quantities defined in this section and the previous one.

\subsection{Companion Mass and Orbit} \label{sec:mass}

For each solution we drew \nmc\ Monte Carlo samples of the period $P$, the photocenter semimajor axis $a_0$, the parallax $\varpi$, the eccentricity $e$, the host mass and the stellar luminosity and temperature. We draw $\varpi$, $a_0$, $e$ and $P$ jointly from a multivariate Gaussian built from the catalog uncertainties and the published correlation matrix of each solution, and clip $e$ to $0\le e\le0.97$. Host mass, luminosity and temperature are drawn independently of the orbit. Since the isochrone mass and $L$ share the photometry and parallax and are positively correlated, while $\langle S\rangle\propto L/M_1^{2/3}$ at fixed period, independent draws slightly overstate the scatter of the insolation. Every HZ candidate has a published correlation vector; the median absolute correlation among the four drawn parameters is \medAbsCorr, and the strongest is between $a_0$ and $e$ (median $|\rho|=\maxCorrVal$).

Using these correlations requires knowing the order of the entries in each solution's \texttt{correlations} vector. For \texttt{Orbital} solutions it is that of \citet[Table~D.2]{Arenou2026}, preceded by right ascension and declination as in DR3 \citep{Halbwachs2023}. As a check, the argument of periastron $\omega$ and the periastron time $T_{\rm P}$ of low-eccentricity \texttt{Orbital} solutions are almost perfectly correlated (median $|\rho|=\corrOmTp$), as expected when the periastron is poorly defined. \texttt{OrbitalAlternative} solutions are fitted in Thiele--Innes elements (linear combinations of $a_0$, $i$, $\omega$ and the node $\Omega$) and also list the derived Campbell elements; for these we identified the positions empirically. Propagating the Thiele--Innes block through to $a_0$ reproduces the published $\sigma_{a_0}$ to within $10^{-6}$ for \altNwithinOne\ of \altNtested\ test solutions (every 25th in the catalog), and to within $2\times10^{-5}$ for \altNwithinTwo; the \altNefixed\ exceptions have no fitted eccentricity. For sources with solutions of both types, the correlations at the positions we take for $e$ and $P$ track those of the \texttt{Orbital} solution (Pearson $r\ge\altRhoMin$). The script \texttt{check\_corr.py} carries out these tests.

Assuming that the companion contributes no light, the photocenter traces the star's orbit about the barycenter, with semimajor axis $a_1=a_0/\varpi$ in au for $a_0$ and $\varpi$ in mas. The companion mass then follows from
\begin{equation}
\frac{M_2^3}{(M_1+M_2)^2} = \frac{a_1^3}{P^2},
\end{equation}
with masses in $M_\odot$ and $P$ in years, which we solve by iteration. The relative semimajor axis is $a=[P^2(M_1+M_2)]^{1/3}$. For the \NmtwoCmp\ solutions that also have a DPAC mass in \texttt{nss\_masses}, computed in the same way, the median ratio of our $M_2$ to theirs is \mtwoRatio. We define $p_{\rm planet}$ as the fraction of samples with $M_2<13\,\Mj$, the deuterium-burning limit.

\subsection{Habitable Zone} \label{sec:hz}

We use the HZ boundaries of \citet{Kopparapu2013, Kopparapu2014}. The conservative HZ (CHZ) lies between the runaway-greenhouse and maximum-greenhouse limits, and the wider optimistic HZ (OHZ) between the ``recent Venus'' and ``early Mars'' limits. Each edge is given as an effective insolation $S_{\rm eff}$ that is a polynomial in $T_{\rm eff}$, valid for 2600--7200\,K. For an eccentric orbit we compare them with the orbit-averaged insolation \citep{Williams2002, Mendez2017},
\begin{equation}
\langle S\rangle = \frac{L}{a^2\sqrt{1-e^2}},
\end{equation}
in units of the insolation at Earth, $S_\oplus$, with $L$ in $L_\odot$ and $a$ in au.

The probabilities $p_{\rm OHZ}$ and $p_{\rm CHZ}$ are the fractions of Monte Carlo samples that are both below $13\,\Mj$ and in the optimistic or conservative HZ. We call a companion an HZ candidate if $p_{\rm planet}>0.5$ and $p_{\rm OHZ}>0.5$, and the set of such companions the HZ sample. We also record $p_{\rm whole}$, the probability that the whole orbit, from pericenter to apocenter, stays within the optimistic HZ. These probabilities include only the catalog uncertainties. For periods above 1400\,d the DR4 period can be wrong by much more than its formal error (Section~\ref{sec:validation}), and $p_{\rm OHZ}$ is then overconfident.

\subsection{Moon Stability and Tidal Limits} \label{sec:moons}

A moon is stable only well inside the planet's Hill sphere. \citet{RosarioFranco2020} integrated prograde moons on initially circular orbits for $10^5$ planetary orbits, with 20 random starting phases for each configuration and planetary eccentricities of 0--0.5. They found that a moon is stable if its semimajor axis about the planet is below
\begin{equation}
a_{\rm crit} = 0.4061\,(1-1.1257\,e)\,R_H,
\end{equation}
where $R_H=a\,(M_2/3M_1)^{1/3}$ is the Hill radius. The fit already contains the dependence on the planet's eccentricity, and $R_H$ is therefore evaluated at the semimajor axis. It replaces the earlier fit of \citet{Domingos2006}, $0.4895\,(1-1.0305\,e)\,R_H$, which gives limits 20--30\% larger for $e\le0.3$; we use the latter as a variant in Section~\ref{sec:sens}. The fit was calibrated for $e\le0.5$; \NEhalf\ of our HZ candidates have larger fitted eccentricities, and for them the limit is an extrapolation that reaches zero at $e=0.89$. Our $N$-body test of the limit (Section~\ref{sec:nbody}) covers mainly $e<0.5$ and does not remove this caveat. We assume a planetary radius $R_p=1\,R_{\rm J}$, the plateau of the mass--radius relation of \citet{Chen2017} for 1--13\,$\Mj$.

Tides raised on the planet drive a moon outward, and it is lost if it reaches $a_{\rm crit}$ within the age $T$ of the system. For a planet spinning faster than the moon orbits and a moon much less massive than the planet, \citet{Barnes2002} showed that the largest moon that survives has
\begin{equation}
M_{\rm m,max} = \frac{2}{13}\,\frac{a_{\rm crit}^{13/2}\,Q_p\,M_2}{3\,k_{2,p}\,T\sqrt{G M_2}\,R_p^5}.
\label{eq:mmax}
\end{equation}
We take $Q_p/k_{2,p}=10^5/0.51$ and $T$ from FLAME where available (4.5\,Gyr for the \Nagedefault\ HZ hosts without it). Since $a_{\rm crit}\propto M_2^{1/3}$, Equation~(\ref{eq:mmax}) gives $M_{\rm m,max}\propto M_2^{8/3}$: doubling the planet mass raises the limit about sixfold.

The inner edge of the circumplanetary HZ, the habitable edge of \citet{Heller2013}, which we denote $a_{\rm heat}$, is set by the energy the moon absorbs. Following \citet{Heller2013}, we place it where the absorbed starlight plus the tidal surface flux on an Earth-like moon reaches the runaway-greenhouse limit of 295\,W\,m$^{-2}$. For starlight alone and an albedo of 0.3 this corresponds to an insolation of 1.24 times the solar constant, less strict than the runaway-greenhouse boundary of the conservative HZ (a median of 1.13 for these hosts), because the two limits come from different climate models. We adopt their Bond albedo of 0.3 and the smallest moon eccentricity they consider, 0.001, but compute the tidal heating in the constant-phase-lag model with $k_2/Q=0.003$ (for example $k_2=0.3$ and $Q=100$) instead of their constant-time-lag model. For a synchronously rotating moon the tidal flux through its surface is then
\begin{equation}
F_{\rm t}=\frac{21}{2}\,\frac{k_2}{Q}\,\frac{G M_2^2 R_{\rm m}^5\, n\, e_{\rm m}^2}{a_{\rm m}^6}\,\frac{1}{4\pi R_{\rm m}^2},
\end{equation}
where $R_{\rm m}$, $a_{\rm m}$, $e_{\rm m}$ and $n=\sqrt{G M_2/a_{\rm m}^3}$ are the moon's radius, semimajor axis, eccentricity and mean motion. We ignore light from the planet itself. The edge is not allowed to fall inside the fluid Roche limit of an Earth-density moon. A planet has a ``moon window'' if $a_{\rm heat}<a_{\rm crit}$, and $p_{\rm win}$ is the fraction of Monte Carlo samples in which the planet both lies in the optimistic HZ and has a moon window (and is below $13\,\Mj$, as for $p_{\rm OHZ}$).

With these parameters the starlight term dominates: for $\langle S\rangle>\Srunaway$ the absorbed stellar flux alone exceeds the runaway limit and no window exists. Resonances with other moons can force eccentricities above the 0.001 assumed here (0.004 for Io), in which case $a_{\rm heat}$ lies farther out. Since $p_{\rm win}$ also requires an HZ orbit, it cannot exceed $p_{\rm OHZ}$. It is computed from the orbit-averaged flux, and the moon of a planet on an eccentric orbit can still exceed the runaway limit near the planet's pericenter.

\subsection{N-body Integrations} \label{sec:nbody}

We use $N$-body integrations with the WHFast integrator \citep{Rein2015} in REBOUND \citep{Rein2012} for two purposes: to test the survival of Trojan companions and to check the analytic moon-stability limit. Every HZ candidate satisfies the Gascheau criterion for circular orbits (Section~\ref{sec:intro}), so the survival of its Trojans depends on its eccentricity and mass ratio.

For each HZ candidate we integrated the star, the planet at its median mass and DR4 orbit, and 18 massless test particles for $10^4$ orbits with a time step of $P/200$. The particles start near the elliptic $L_4$ and $L_5$ points: they share the planet's eccentricity and mean anomaly, with the apsidal line rotated by $\pm50^\circ$, $\pm60^\circ$ or $\pm70^\circ$, and periods offset by $-1.5$\%, 0 and $+1.5$\% from the planet's, which offsets the semimajor axes by about $-1$\%, 0 and $+1$\%. Since the particles' orbits are set relative to the star alone, they all start about $\mu/3$ inside the planet's semimajor axis, in fractional terms. We check the particles every 10 orbits (every 100 orbits in the longer runs below) and count one as lost once its semimajor axis differs from the planet's by more than 20\% or it is found within one Hill radius of the planet at a check. The fraction that remains co-orbital, $f_{\rm Troj}$, is our stability indicator, and we call a system Trojan-stable if $f_{\rm Troj}\ge0.5$. The indicator does not distinguish tadpole from horseshoe orbits.

We repeated the integration for $10^5$ orbits for the Trojan-stable systems. We also repeated the $10^4$-orbit integrations with two further random starting phases, common to the planet and its particles. Integrations of $10^4$--$10^5$ orbits ($\lesssim10^6$\,yr) do not test stability over the Gyr ages of these systems. Where the DR4 planet matches a known planet (Section~\ref{sec:validation}) and other planets are known in the system, we also repeated it, checking every 25 orbits, with those planets included on coplanar orbits at the archive masses (minimum masses unless a true mass is known). So that the orbits are mutually consistent, the HZ candidate in these runs takes the literature period and eccentricity (the DR4 eccentricity if none is listed) with its DR4 mass. Known planets within 25\% of the HZ candidate's period are taken to be the DR4 planet, and planets with periods below 1/20 of it are added to the stellar mass.

To check the \citet{RosarioFranco2020} limit, we integrated circular, prograde test moons at 0.10, 0.12, \ldots, 0.60\,$R_H$ around the twenty highest-ranked tier A and B planets for $10^4$ planetary orbits, with a time step of 1/30 of the innermost moon's period. The outcome depends on the starting phases, so we ran \Nmoonphase\ sets: one with the planet at pericenter and fixed moon phases, and the others with the planet's mean anomaly and every moon's phase drawn at random. The first set was also run for $10^5$ orbits. A moon counts as lost once its osculating planetocentric orbit is unbound or its osculating semimajor axis exceeds $R_H$, evaluated at the planet's semimajor axis, so stability here refers to the osculating semimajor axis rather than to the instantaneous distance; the moons are checked every 20 planetary orbits (every 200 in the $10^5$-orbit runs). To test this choice, we repeated the first \NmoonDistSets\ sets with 2000 checks per run and a different loss criterion: a moon counts as lost once its distance from the planet exceeds the planet's Hill radius at its current distance from the star. We call an orbit stable if the moon on it, and the moons on all smaller orbits, survive, and place the stability edge midway between the largest stable orbit and the next one out.

\subsection{Detectability} \label{sec:detect_method}

To guide follow-up, we computed three observables for each HZ candidate: the angular size of the semimajor axis, $\theta_a=a/d$; the reflected-light contrast at quadrature for a geometric albedo of 0.5, a Lambertian phase function and $R_p=1\,R_{\rm J}$; and the RV semi-amplitude $K$ for the true mass and DR4 inclination.

A Trojan is harder to detect, because it shares the planet's period. Both RVs and astrometry trace the star's reflex motion, which responds to planet and Trojan together, and a single-Keplerian fit to either absorbs a Trojan near the Lagrange point into the planet's orbit \citep{Laughlin2002}. The Trojan can be revealed by comparing the reflex orbit with the position of the planet itself, as \citet{Ford2006} and \citet{Leleu2017} proposed for transiting planets, or, for large libration amplitudes, by the modulation that the libration imposes on the reflex signal \citep{Leleu2015}; archival RV and transit-timing searches have so far set only upper limits \citep{LilloBox2018, ZhangZ2026}. When the planet is compared with its reflex orbit, the two orbital phases differ to first order by $\phi\approx(\sqrt3/2)\,m_T/(M_2+m_T)$. For a direct image of the planet this is a positional offset $\phi\,\theta_a$ (for a circular orbit, before projection), which we compute for $m_T=10\,\Me$. \citet{Limbach2026} show that HWO could detect single lunar eclipses by Earth-size moons out to about 12\,pc, and we note which targets lie within that distance.

\subsection{Ranking} \label{sec:ranking}

We order the HZ candidates by a score,
\begin{eqnarray}
s &=& p_{\rm OHZ}\,\left(\tfrac12+\tfrac12\,p_{\rm win}/p_{\rm OHZ}\right)\left(\tfrac12+\tfrac12\,p_{\rm whole}\right) \nonumber\\
  & & \times\, \exp(-d/100\,{\rm pc})\,w_{\rm alias}\,w_{\rm tier}\,w_P,
\end{eqnarray}
where $p_{\rm win}/p_{\rm OHZ}$ is the probability of a moon window given that the planet is in the HZ, $w_{\rm alias}$ is 0.5 if either alias flag of Section~\ref{sec:vetting} is set and 1 otherwise, $w_{\rm tier}$ is 1, 0.7, 0.4 and 0.1 for tiers A to D, and $w_P$ is 0.5 for $P>1400$\,d, where DR4 periods are often wrong (Section~\ref{sec:validation}), and 1 otherwise. The weights are subjective; they favor reliable, nearby planets that stay in the HZ throughout their orbits, and the machine-readable table gives every ingredient of $s$ so that the list can be re-ranked.

\subsection{Occurrence Rate} \label{sec:occ_method}

To turn the detections into an occurrence rate we need the completeness of DR4 to HZ giants. We selected a parent sample of \Nparent\ stars within 100\,pc from \texttt{gaia\_source}. The query requires $\varpi>10$\,mas, $\varpi/\sigma_\varpi>10$, $0.4<G_{\rm BP}-G_{\rm RP}<2.0$ and $M_G>3(G_{\rm BP}-G_{\rm RP})+0.5$, which removes giants but not all subgiants. We further removed stars below the main sequence ($M_G>3.5(G_{\rm BP}-G_{\rm RP})+4$) and kept color temperatures of 3900--7200\,K. Luminosities follow from Section~\ref{sec:stellar} but without the extinction correction, which is negligible within 100\,pc (the median $A_G$ of the HZ hosts, most of which are more distant, is \medAG\,mag), and masses from the main-sequence relation $L\propto M^4$; the median parent star is a \medMParent\,$M_\odot$ K dwarf with $T_{\rm eff}=\medTeffParent$\,K.

Around each star we injected 400 planets on circular orbits, with periods log-uniform across the star's optimistic HZ and masses of 1--13\,$\Mj$ distributed as $dN/d\ln M\propto M^{-0.31}$, the mass function that \citet{Cumming2008} found from RV surveys. Using the same mass function as the RV rate we compare with (Section~\ref{sec:occ}) makes the comparison independent of the mass function to first order; we also give the rates for a log-uniform distribution and for $dN/d\ln M\propto M^{-1}$. A planet counts as detected if $P\le2000$\,d and its predicted significance, $a_0/(\rho\,\sigma_\varpi)$, is at least \thrSig. Here $a_0=a\varpi M_2/(M_1+M_2)$ is the photocenter semimajor axis for a dark companion, $\sigma_\varpi$ is the parallax error in \texttt{gaia\_source}, and $\rho=\sigma_{a_0}/\sigma_\varpi$ is an empirical ratio calibrated below. The threshold \thrSig\ is the lowest significance $a_0/\sigma_{a_0}$ of any \texttt{Orbital} solution among the candidate hosts. We calibrated $\rho$ on the \NrhoCal\ \texttt{Orbital} solutions with $P\le2000$\,d around parent-sample stars, in four 500\,d period bins. For each injected planet we draw $\rho$ from its bin; the median rises from \rhoShort\ in the shortest bin to \rhoLong\ in the longest. For the calibration hosts, however, $\sigma_\varpi$ is the parallax error of the orbital solution, which at fixed magnitude is about \nssErrRatio\ times the five-parameter error of a single parent star. The model therefore overestimates the signal-to-noise ratio, and the completeness, of the parent stars; we test a correction in Section~\ref{sec:occ}.

The occurrence rate (planets per star) is $\eta=N_{\rm obs}/\sum_i C_i$, where $C_i$ is the detected fraction for star $i$. Of the HZ candidates outside tier D, \NdetRaw\ orbit parent-sample stars and have $M_2\ge1\,\Mj$, $P\le2000$\,d and a significance of at least \thrSig. We remove the \NdetExclRvcW\ whose RV-constrained DR4 solutions place them outside the HZ (Section~\ref{sec:rvcheck}) and the \NdetExclModelW\ whose period lies outside the HZ that the injection model computes for the same star; no injected planet could have such a period, so the denominator could not contain them. This leaves $N_{\rm obs}=\NdetParent$. We repeat the calculation for the other mass functions, for mass bins, and for K (3900--5300\,K), G (5300--6000\,K) and F (6000--7200\,K) hosts.

Because the injected periods are log-uniform across each HZ, the model also predicts how the detections should be distributed in period if the occurrence rate per unit $\ln P$ is the same at all HZ periods. We compare this prediction with the detections in three period ranges (below 400\,d, 400--800\,d and 800--2000\,d). In a range $k$, the rate per unit $\ln P$ is $\Gamma_k=N_k/(\epsilon_k\sum_i W_iC_{i,k})$, where $N_k$ is the number of detections in the range, $C_{i,k}$ is the fraction of planets injected around star $i$ that are detected in the range, $W_i=\ln(P_{\rm out}/P_{\rm in})$ is the width of the star's HZ in $\ln P$, and $\epsilon_k$ is the recovery efficiency defined below.

This model takes no account of the solutions that are lost between the astrometric time series and the published catalog. We therefore calibrated it on known planets. We took the RV giants from the NASA Exoplanet Archive with $M\sin i$ of 1--13\,$\Mj$, measured periods of 100--2000\,d and distances below 100\,pc, and predicted with the same criterion which of them DR4 should detect, using $M\sin i$ (so that $a_0$ is a lower limit) and the median $\rho$ of the planet's period bin. A predicted planet counts as recovered if a DR4 solution of its host outside tier D, with a significance of at least \thrSig, has a period within 15\% of the literature value, whatever its mass (a looser tolerance than the 10\% of Section~\ref{sec:orbits}, so that a modest period error does not count as a non-detection). We divide $\eta$ by this recovery efficiency, using for $\Gamma$ at 800--2000\,d only the known planets in that range, and propagate the Poisson uncertainty of $N_{\rm obs}$ and the binomial uncertainty of the efficiency by Monte Carlo.

\begin{deluxetable}{llc}
\tablecaption{Main quantities and terms used in this paper.\label{tab:notation}}
\tablehead{\colhead{Symbol} & \colhead{Meaning} & \colhead{Section}}
\startdata
$a_0$ & \parbox[t]{5.2cm}{Semimajor axis of the photocenter orbit} & \ref{sec:dr4}  \\
$p_{\rm dark}$ & \parbox[t]{5.2cm}{DPAC probability that the companion is dark} & \ref{sec:vetting}  \\
$P_{\rm exo}$ & \parbox[t]{5.2cm}{DPAC probability of a dark companion below $20\,\Mj$} & \ref{sec:vetting}  \\
Tiers A--D & \parbox[t]{5.2cm}{Reliability of the DR4 solution as the orbit of a dark companion} & \ref{sec:vetting}  \\
$p_{\rm planet}$ & \parbox[t]{5.2cm}{Fraction of Monte Carlo samples with $M_2<13\,\Mj$} & \ref{sec:mass}  \\
$p_{\rm OHZ}$, $p_{\rm CHZ}$ & \parbox[t]{5.2cm}{Fraction of samples below $13\,\Mj$ and in the optimistic or conservative HZ} & \ref{sec:hz}  \\
HZ candidate & \parbox[t]{5.2cm}{$p_{\rm planet}>0.5$ and $p_{\rm OHZ}>0.5$} & \ref{sec:hz}  \\
$p_{\rm whole}$ & \parbox[t]{5.2cm}{Probability that the whole orbit stays in the optimistic HZ} & \ref{sec:hz}  \\
$a_{\rm crit}$ & \parbox[t]{5.2cm}{Outer limit of stable prograde moon orbits} & \ref{sec:moons}  \\
$a_{\rm heat}$ & \parbox[t]{5.2cm}{Inner (habitable) edge of the circumplanetary HZ} & \ref{sec:moons}  \\
$p_{\rm win}$ & \parbox[t]{5.2cm}{Probability of being in the optimistic HZ with $a_{\rm heat}<a_{\rm crit}$ (a moon window)} & \ref{sec:moons}  \\
$f_{\rm Troj}$ & \parbox[t]{5.2cm}{Fraction of Trojan test particles that stay co-orbital} & \ref{sec:nbody}  \\
$\eta$, $\Gamma$ & \parbox[t]{5.2cm}{Occurrence per star, and per unit $\ln P$ per 100 stars} & \ref{sec:occ_method}  \\
New / known & \parbox[t]{5.2cm}{Whether the DR4 catalog names a known planetary system for the host} & \ref{sec:orbits}  \\
\enddata
\end{deluxetable}

\section{Validation of the DR4 Orbits} \label{sec:validation}

\subsection{Known Planets: Periods, Masses and Eccentricities} \label{sec:orbits}

\begin{figure*}
\plotone{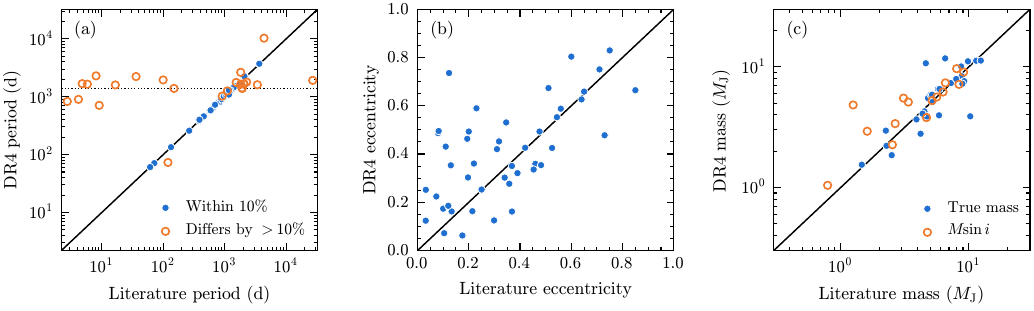}
\caption{DR4 orbits compared with literature values. (a) Period for all \valNall\ DR4 solutions with $p_{\rm planet}>0.5$ around hosts of known planets, against the closest literature planet below $13\,\Mj$; filled points agree within 10\%, and the dotted line marks 1400\,d. (b) Eccentricity and (c) mass for the \Nval\ matched pairs; in panel (c), filled points have archive true masses and open points have archive $M\sin i$. Solid lines show equality.}
\label{fig:validation}
\end{figure*}

We matched our sample to the NASA Exoplanet Archive composite parameters table (\citealt{Akeson2013}; \dataset[doi:10.26133/NEA13]{https://doi.org/10.26133/NEA13}). Throughout, we call a candidate ``known'' if the DR4 candidate catalog names a known planetary system for it (its \texttt{known\_system} field) and ``new'' otherwise. Of the \valNall\ DR4 solutions with $p_{\rm planet}>0.5$ in systems listed in the archive, \valNallTen\ have a known planet below $13\,\Mj$ whose period agrees within 10\%. The agreement depends strongly on period. It holds for \valShortK\ of \valShortN\ solutions below 1000\,d and for \valMidK\ of \valMidN\ at 1000--1400\,d, but for only \valLongK\ of \valLongN\ above 1400\,d, which is about 70\% of the DR4 time span. In \valLongLonger\ of the \valLongDisagree\ long-period solutions that disagree, the closest literature period is more than 10\% longer than the DR4 value; in three it is shorter, and in six the closest known planet has a period below 100\,d, so that the DR4 orbit matches no known companion. Long DR4 periods should therefore be treated with caution. The machine-readable table flags the \NlongP\ HZ candidates with $P>1400$\,d, and Section~\ref{sec:epoch} tests their periods with the epoch astrometry. Among the HZ candidates in known systems, \valNhzUnmatched\ (\valHzUnmatchedNames) have no literature companion with a period within 10\% of the DR4 value. Figure~\ref{fig:validation}a shows all \valNall\ solutions. Because the matching is restricted to literature planets below $13\,\Mj$, it omits a few companions that the archive lists just above that mass. One of them, HD~175167\,b, is the tier B HZ candidate Gaia-ASOI-00065. Its archive mass of 14.8\,$\Mj$ comes from the \textit{Gaia} DR3 astrometric solution, which \citet{Winn2022} found inconsistent with the Doppler data. DR4 gives $\hdOSMass\,\Mj$ at a period of \hdOSP\,d, against \hdOSPlit\,d in the literature.

For the rest of this subsection we use the \Nval\ matched pairs, \valNhz\ of which are in our HZ sample (Figure~\ref{fig:validation}). Their median fractional period difference is \valdP\%. The archive gives a true mass for \valNTrue\ of the planets. For these, the median ratio of our mass to the literature value is \valMassRatio, with a 16th--84th percentile range of \valMassLo--\valMassHi, but \valNout\ differ by more than 60\%. The largest discrepancy is for $\upsilon$~And~d, a tier C member of our HZ sample, for which DR4 gives \upsAndRatio\ times the literature mass. A single Keplerian fit may not represent this multi-planet system well. The mass comparison is not independent of \textit{Gaia}: \valNgaia\ of the \valNTrue\ literature masses come from fits that include Hipparcos--\textit{Gaia} or \textit{Gaia} astrometry.

The eccentricities agree less well. The DR4 value is the larger in \valNEhigh\ of the \Nval\ cases (two-sided sign test $p=\valSignP$; one-sided $p=\valSignPone$; Wilcoxon signed-rank $p=\valWilcoxP$). The median difference, DR4 minus literature, is \valdE, with a bootstrap 95\% interval of \valBiasLo\ to \valBiasHi. The mean difference is \valMeanDE\ and the median absolute difference is \valAbsDE. Eccentricities fitted to noisy data are biased high because $e$ cannot be negative \citep{Lucy1971, Zakamska2011}, and the bias grows with the measurement error. The offset we find is in that direction and marginally significant. These known planets orbit bright stars and are better measured than most of the HZ sample, for which the bias is probably larger.

Our vetting places at least two known planets in tier D. The planet 47~UMa\,b falls there because DPAC slightly preferred a scan-angle model. GJ~876\,b, also among the nearest stars with planet-like DR4 orbits in \citet{Kervella2026}, is recovered with a mass close to its literature value but falls in tier D, because its scan-angle amplitude exceeds our threshold for periods below one year. \citet{Sozzetti2026} use the same threshold, from \citet{Holl2023a}, only as a caution flag and note that GJ~876\,b exceeds it. We keep the cut and accept that tier D will contain some real planets. GJ~876\,b remains in the machine-readable table with its flag.

\subsection{Radial-Velocity Checks} \label{sec:rvcheck}

We tested the HZ candidates against radial velocities in four ways: the joint astrometry--RV fits published in DR4, archival HARPS velocities, the HARPS-N follow-up of \citet{Sozzetti2026}, and the scatter of the \textit{Gaia} RVS velocities. First, DR4 includes joint fits of the astrometry and literature RVs for many known planets, in two tables of RV-constrained solutions for single and multiple systems. Such a fit exists for \NrvcHZ\ of our HZ candidates. We took the best fit (in multi-planet fits, the companion closest in period to the astrometric orbit), solved for the companion mass as in Section~\ref{sec:mass}, and recomputed the insolation with our stellar parameters. Of the \NrvcHZ, \NrvcStay\ remain in the optimistic HZ and \NrvcLeaveW\ (\rvcLeaveNames) leave it. All have astrometric periods above 1400\,d, and their RV-constrained periods (\rvcLeavePmin--\rvcLeavePmax\,d) are longer by factors of \rvcLeaveRmin\ to \rvcLeaveRmax, the same long-period discrepancy as in Section~\ref{sec:orbits}. The median ratio of our mass to the RV-constrained mass is \rvcMedRatio; the largest RV-constrained mass, \rvcMaxMass\,$\Mj$ for \rvcMaxName, is one of those that leave the HZ. The RV-constrained eccentricities are lower: for the \rvcDeTot\ planets that stay in the HZ, the DR4 value is the larger in \rvcDeN\ (binomial $p=\rvcDeP$), by a median of \rvcDeMed. The machine-readable table gives the RV-constrained period where one exists.

Second, we searched the HARPS RV database of \citet{Trifonov2020}, as updated by \citet{Perdelwitz2024}, for the HZ hosts. We matched within 3\arcsec\ of the host's position propagated along its proper motion. The database has velocities for \NarchAll\ hosts. One of them, \archFewNames, hosts a new candidate but has only \archFewNRV\ velocities; the other \NarchHZ\ are known planet hosts, so the archive tests none of the new candidates. The median star has \archMedRV\ velocities spanning \archMedSpan\,yr. We removed gross outliers, fitted separate zero points before and after the 2015 fiber upgrade, and added 5\,m\,s$^{-1}$ of jitter in quadrature to the errors. For each star we then fitted the full DR4 orbit with only the semi-amplitude $K$ free and compared it with a constant velocity. We call a planet consistent if this fit lowers $\chi^2$ by more than 25 and its $K$ lies within the central 95\% of the $K$ predicted from the DR4 orbit and its uncertainties. Table~\ref{tab:rv} gives the results. Of the \NarchTestable\ planets the test can judge, \NarchCons\ pass and \NarchIncons\ fail: for HD~89839 and HD~221420 the DR4 period is wrong, as the RV-constrained solutions also show, while for HD~224538 a fit at the DR4 period with free phase recovers the predicted amplitude but the DR4 phase does not fit. For \NarchUnc\ more the predicted $K$ spans more than a factor of ten, so the test has no power, and the remaining \NarchMulti\ are multi-planet systems that a single Keplerian cannot test.

\input{table_rv.tex}

Third, \citet{Sozzetti2026} obtained HARPS-N velocities for \NhnObs\ sources (\NhnCand\ of them catalog candidates) and list \NhnVal\ as validated, pending full confirmation: their velocities, from two to seven epochs within about a year, are broadly compatible with the DR4 orbit, in some cases after a phase shift or offset. \hnValSampleSentence\ \NhnHZW\ are HZ candidates, with \hnRVmin--\hnRVmax\ velocities each, \hnHZabPhrase\ (Gaia-ASOI-\hnNames); of these, \hnLowPpl\ has a mass close to $13\,\Mj$, so its validation does not establish a planetary mass. They are marked in Table~\ref{tab:top}, and the machine-readable table gives the HARPS-N status of the other observed candidates: observed once with a single-lined cross-correlation function, or double-lined. With only \hnRVmin--\hnRVmax\ velocities each, these orbits cannot be fixed, so these planets also remain candidates.

Fourth, DR4 publishes for most bright stars the scatter of the radial velocities measured by its Radial Velocity Spectrometer (RVS) over the mission, in \texttt{all\_source\_rvs}. These velocities have errors of order 1\,km\,s$^{-1}$ and cannot detect a planet, but a stellar companion on the DR4 orbit would produce a semi-amplitude of about 1\,km\,s$^{-1}$ or more (median \medKeightyExcl\,km\,s$^{-1}$ at $80\,\Mj$ for the hosts below). For each of the \NrvsHz\ HZ hosts with RVS data we took the robust standard deviation $\sigma_{\rm RVS}$ of its $N$ transit velocities as an upper limit on the orbital signal, without subtracting the measurement errors, and raised it to a 95\% upper limit by the $\chi^2$ distribution. Because $\sigma_{\rm RVS}$ is a quantile-based estimate, whose scatter is larger than that of the classical standard deviation, we used $0.37(N-1)$ degrees of freedom, the efficiency of an interquartile-range estimator for Gaussian data. Dividing by the root-mean-square of a unit-amplitude Keplerian with the DR4 eccentricity and argument of periastron gives an upper limit on $K$, and hence, with the DR4 inclination and host mass, on $M_2$. This limit lies below $80\,\Mj$ for \NrvsExclNom\ hosts. We calibrated it by injection: for each of them we simulated an $80\,\Mj$ companion on the DR4 orbit, observed at $N$ random epochs with the RVS errors and analyzed in the same way. On average it would be wrongly excluded in \injFalseExcl\% of trials, and in more than 5\% for \injNgt\ hosts, so we count a stellar companion as excluded only where this false-exclusion rate is at most 5\%. That leaves \NrvsExcl\ of the \NrvsHz\ hosts. By tier, these are \NrvsExclA\ of the \NrvsNA\ in tier A, \NrvsExclB\ of \NrvsNB\ in tier B, \NrvsExclC\ of \NrvsNC\ in tier C and \NrvsExclD\ of \NrvsND\ in tier D; the fraction is low in tier C because its hosts are fainter. Two sanity checks support the method. None of the \NrvsKnown\ known HZ planets that match a literature planet is excluded at its own mass. Likewise, none of \NrvsCtl\ control binaries, which have DR4 \texttt{Orbital} solutions and mass functions above 0.003 (median companion mass about \medCtlMass\,$\Mj$), is excluded, and \NrvsCtlCons\ of them have upper limits consistent with their own masses. Both sets lie far from the $80\,\Mj$ threshold, so they test the method, not its calibration. 

The test has one important blind spot. It cannot see near-equal binaries, the most common photocenter impostors: their blended lines shift little because the two stars move in opposite directions, and only \NrvsBlend\ HZ host is flagged as double-lined. Such systems are what $p_{\rm dark}$ tests (Section~\ref{sec:vetting}), so the two tests are complementary. Semi-amplitudes measured directly from the RVS spectra of astrometric binaries \citep{Bashi2026} could sharpen the test where available. 

The RVS data can also point toward a stellar companion: \NrvsVar\ HZ hosts have RVS velocities that DPAC finds variable ($p<10^{-3}$ that they are constant): none in tier A, \NrvsVarB\ in tier B and \NrvsVarC\ in tier C. A planet cannot produce such variability, so these are likely stellar binaries, although pulsation, activity or a third body could also cause it; \NrvsVarExcl\ of them (Gaia-ASOI-\rvsVarExclNames) also have a stellar companion on the DR4 orbit excluded, so their variability must have another cause. Variable hosts are flagged in Table~\ref{tab:top}, Table~\ref{tab:rvplan} and the machine-readable table. Of the \NBpdLow\ tier B planets with $p_{\rm dark}<0.5$ (Section~\ref{sec:vetting}), \NrvsBlowPdExcl\ have a faint stellar companion on the DR4 orbit excluded; for them, a twin companion remains the main alternative to a planet.

\subsection{Refit of the Epoch Astrometry} \label{sec:epoch}

DR4 publishes the individual along-scan positions behind each solution. To test the long periods, we refitted these data for the \NrefitHz\ HZ candidates with $P>1400$\,d (\NrefitAB\ in tiers A and B) and for the planets with known long periods that test the method. For each field-of-view transit we averaged the positions of the CCDs used in the DR4 astrometric solution, weighted by their inverse variances, and modeled the along-scan position as
\begin{eqnarray}
w &=& \Delta\alpha^*\sin\psi+\Delta\delta\cos\psi+\varpi\,\Pi_{\rm AL}+(\mu_{\alpha^*}\sin\psi+\mu_\delta\cos\psi)\,t \nonumber\\
  & & +\,(BX+GY)\sin\psi+(AX+FY)\cos\psi,
\end{eqnarray}
where $\psi$ is the scan angle, $\Pi_{\rm AL}$ the along-scan parallax factor, $A$, $B$, $F$ and $G$ the Thiele--Innes constants, $X=\cos E-e$ and $Y=\sqrt{1-e^2}\sin E$, with $E$ the eccentric anomaly. At fixed $P$, $e$ and periastron time the model is linear, and we solved it by weighted least squares on a grid of 500 periods (log-spaced over 100--10{,}000\,d), ten eccentricities (0--0.9) and 24 periastron phases, adding an error term in quadrature so that the best fit has a reduced $\chi^2$ of 1 (median \refitJit\,mas). At each grid point we take the minimum $\chi^2$ over the linear parameters (a profile likelihood). The Thiele--Innes constants and the fitted parallax give the photocenter orbit, and hence the mass of a dark companion. Above the $\approx2000$\,d span of the data the free Thiele--Innes terms absorb the curvature of any longer orbit, so that $\chi^2$ hardly changes with $P$ while the implied mass grows. We therefore report two quantities. The first needs no prior: the lower limit on $P$ at which $\chi^2$ exceeds its minimum by 4. The second is a posterior over the grid, with flat priors in $\ln P$, $e$ and phase, restricted to grid points at which the companion is substellar ($<80\,\Mj$); with the stellar parameters of Section~\ref{sec:stellar} it gives the probability that the orbit lies in the optimistic HZ and the companion is below $13\,\Mj$, as for $p_{\rm OHZ}$. To test its dependence on the prior we repeated it with the period grid cut at 5000\,d and without the mass restriction. Independent refits of the DR4 epoch astrometry, with calibrated uncertainties and the correlations between CCDs, are given by \citet{ElBadry2026}.

For the \NrefitVal\ test planets with independent periods (literature or RV-constrained DR4 solutions), the reference period lies above the profile lower limit in all \NrefitValAbove\ cases and within the 16th--84th percentile range of the posterior in \NrefitValIn. The test is weak: \NrefitValLonger\ of the reference periods are longer than the DR4 values, and several test planets were selected precisely because DR4 is known to be too short for them. It shows only that the refit is not biased low. For the HZ candidates, the DR4 period is consistent with the data ($\Delta\chi^2<4$) for \NrefitDrFour\ of the \NrefitHz\ (and $\Delta\chi^2<1$ for \NrefitDrOne), and the median lower limit is \refitPloRatio\ times the DR4 period, but for \NrefitOpen\ the data place no upper limit on $P$ within the grid. The DR4 periods of these planets are therefore best read as approximate lower limits. In the refit, the probability of lying in the HZ exceeds 0.5 for \NrefitStayPhrase\ of the \NrefitHz\ candidates (\NrefitStayABPhrase\ of the \NrefitAB\ in tiers A and B), where a range spans the two period grids. The probabilities sum to \refitSumLo--\refitSumHi. The number above 0.5 becomes \NrefitStayNoMass\ without the mass restriction, and \NrefitDRcount\ if the period is held within 10\% of the DR4 value. If the refit probabilities replaced $p_{\rm OHZ}$ for these planets, the HZ sample would have \NohzRefit\ candidates (\NABrefit\ in tiers A and B); \NrefitDropC\ of the \NrefitDrop\ that would leave are in tier C. We do not make this replacement in the baseline because, above the time span, the refit probabilities depend on the assumed period prior and mass limit rather than on the data. Whether these planets lie in the HZ is thus uncertain beyond what the DR4 errors imply, which is why we lower their ranking (Section~\ref{sec:ranking}); individual probabilities depend more on the prior than these totals. The lower limits and HZ probabilities are given in the machine-readable table. The fits are approximate, since they use a grid and neglect the correlations between CCDs within a transit.

\section{Results} \label{sec:results}

\subsection{The Habitable-zone Sample} \label{sec:census}

Of the \Nastro\ astrometric orbits, \Nplanet\ have $p_{\rm planet}>0.5$. Our HZ criterion selects \Nohz\ of them, \Nchz\ of which also lie in the conservative HZ. They divide into \NA\ planets in tier A, \NB\ in tier B, \NC\ in tier C and \ND\ in tier D. Of these, \Nsupp\ come from the supplementary orbit table and \Nalt\ are \texttt{OrbitalAlternative} solutions. Most (\Nnew) are in systems with no previously known planet; the remaining \Nknownhz\ are mostly RV planets recovered by DR4, although for \valNhzUnmatched\ of them the DR4 period matches no known companion (Section~\ref{sec:validation}). Within 100\,pc there are \Nhundred\ HZ candidates, and within 50\,pc \Nfifty. 

The count depends on the 0.5 threshold, since \Nnear\ solutions have $0.4<p_{\rm OHZ}<0.6$. The expected number of HZ companions below $13\,\Mj$, which is the sum of $p_{\rm OHZ}$ over all \Nastro\ astrometric solutions, is $\sumPohz\pm\sdSumPohz$. The sum exceeds the count because the many solutions with small but non-zero $p_{\rm OHZ}$ contribute more than the HZ candidates with $p_{\rm OHZ}<1$ lose. (Multiplying by $p_{\rm planet}$ as well would apply the mass condition twice, since $p_{\rm OHZ}$ already requires $M_2<13\,\Mj$ in each Monte Carlo sample; it would give \sumPohzPpl.) Both the count and the sum assume dark companions, so neither is an expected number of planets; the sum of $P_{\rm exo}$, \sumPexo\ (Section~\ref{sec:vetting}), is a closer, though uncalibrated, estimate. FLAME places \Nevolved\ of the hosts beyond the main sequence (its evolutionary-stage index exceeds 360). The HZ of such stars is moving outward, and Section~\ref{sec:sens} gives the counts without them.

The median HZ candidate has a mass of \medMhz\,$\Mj$ and a fitted eccentricity of \medEhz. Most of these eccentricities are not significant. The median uncertainty is $\sigma_e=\medSigE$ and the median ratio $e/\sigma_e$ is \medEsig. By the \citet{Lucy1971} test, which requires $e>2.45\,\sigma_e$, \pctElsHz\% of the \NeFit\ planets with a fitted eccentricity (\NEls) have no significant eccentricity. For circular orbits measured with this precision, the fitted eccentricities would have a median of about \noiseMedE. The planets are probably not circular, however. \citet{Bowler2026} correct the DR4 giants for this bias and find that the mean eccentricity rises with mass, from about 0.3 at $1\,\Mj$ to 0.5 at 10--20\,$\Mj$ (their binned means, used in Section~\ref{sec:trojans}, are 0.38 and 0.47), and \citet{Gilbert2026} find that giants below about $6\,\Mj$ have $e\approx0.1$--0.3 and heavier ones $e\approx0.45$--0.65. Some apparently eccentric orbits may instead be pairs of planets near a 2:1 period ratio, a degeneracy that RVs can resolve \citep{Yahalomi2026}. Only \Nwhole\ planets have $p_{\rm whole}>0.5$; with eccentricities below $2.45\,\sigma_e$ set to zero the number rises to \NwholeLS. In the HZ sample, \Necfixed\ eccentricities were not fitted. Of these, \NecZeroW\ are exactly zero, which we take to be fits pinned to the circular boundary (\NecZeroAltPhrase\ \texttt{OrbitalAlternative} solutions), and \NecNoSigW\ are \texttt{Orbital} solutions in which $e$ and $\omega$ have no uncertainty or correlation entries. We hold all of them at the listed value.

\begin{figure}
\plotone{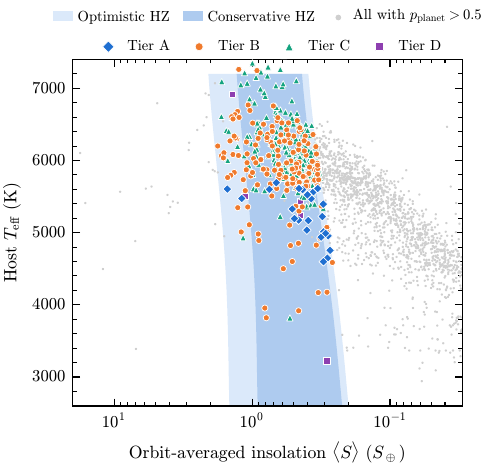}
\caption{Host effective temperature against orbit-averaged insolation for all \NplAll\ astrometric DR4 companions with $p_{\rm planet}>0.5$ (gray) and for the HZ sample, colored and shaped by tier (\NA\ in tier A, \NB\ in B, \NC\ in C and \ND\ in D). The dark and light bands are the conservative and optimistic HZ of \citet{Kopparapu2014}. Insolation decreases to the right.}
\label{fig:hz}
\end{figure}

The planets are concentrated toward the outer, low-insolation part of the HZ (Figure~\ref{fig:hz}), as expected for a survey whose sensitivity increases with orbital separation. The outer 40\% of the optimistic HZ, measured in $\log\langle S\rangle$, holds \NouterHZ\ of them. Only \Ncool\ orbit stars cooler than 4500\,K, because a planet in the HZ of an M dwarf has a short period and a small astrometric signal. Such hosts are also the most contaminated: spectra show that 16 of 24 tested M-dwarf candidates are near-twin binaries, against none of 32 G dwarfs \citep{Petigura2026}.

\subsection{Occurrence of HZ Giants} \label{sec:occ}

\begin{figure}
\plotone{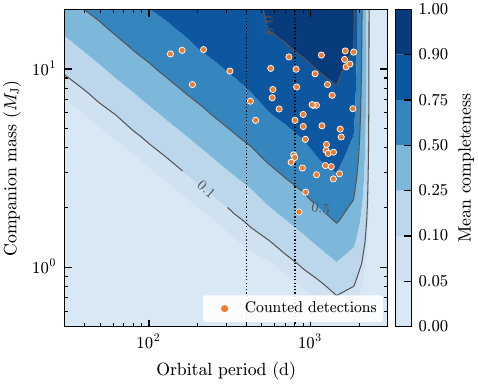}
\caption{Mean completeness of our detection model over the parent sample in the plane of companion mass and orbital period (shading and contours), with the \NdetParent\ HZ candidates counted in the occurrence rate (points). The dotted lines separate the period ranges of Section~\ref{sec:occ}; no detections are counted above 2000\,d.}
\label{fig:compl}
\end{figure}

The mean completeness of DR4 to 1--13\,$\Mj$ HZ candidates around the parent sample is \meanCompl. It rises steeply with mass, from \ComplOne\ for 1--3\,$\Mj$ to \ComplTwo\ for 3--6\,$\Mj$ and \ComplThree\ for 6--13\,$\Mj$ (Figure~\ref{fig:compl}). Of our HZ candidates outside tier D, \NdetParent\ are counted in the rate (Section~\ref{sec:occ_method}) (\NdetAB\ in tiers A and B, and \NdetEvol\ around hosts that FLAME classifies as evolved). Of the \NrvPred\ known RV giants that the model predicts DR4 should detect, \NrvRec\ (\effRecov\%) are recovered, \NrvRecPl\ of them with $p_{\rm planet}>0.5$.

The detections are not distributed in period as the model predicts (Figure~\ref{fig:compl}). If the rate per unit $\ln P$ were the same at all HZ periods, the model would place \sliceExpOne\ of the \NdetParent\ detections below 400\,d, \sliceExpTwo\ at 400--800\,d and \sliceExpThree\ at 800--2000\,d. DR4 has \sliceObsOne, \sliceObsTwo\ and \sliceObsThree, with a median period of \medPdet\,d. Two effects probably contribute. DR4 filters out short-period exoplanet-pipeline solutions that are sensitive to scan-angle terms \citep[Section~4.2]{Sahlmann2026}, and \citet{Sozzetti2026} note that the detectability drops at short periods because of poor sampling; neither is in our model, and only a few of the RV planets that calibrate it have short periods (\effShortK\ of \effShortN\ below 800\,d are recovered, against \effLongK\ of \effLongN\ above). Giant planets are also genuinely rarer inside 1\,au than beyond it \citep{Fulton2021}. Whatever the cause, the deficit is clearest for K dwarfs, whose HZ lies almost entirely below 400\,d. The model predicts \NexpK\ detections around the \NparK\ K dwarfs of the parent sample, but DR4 has \NdetK; given the \NdetParent\ detections in all, the binomial probability of so few is $\pKbinom$.

We therefore quote the rate only where the model is calibrated. At 800--2000\,d, where the HZ of \NstarsLong\ parent stars extends, the \sliceObsThree\ detections and a recovery efficiency of \effLongK/\effLongN\ give $\Gamma=\gamLong$ HZ giants of 1--13\,$\Mj$ per 100 stars per unit $\ln P$ (16th--84th percentile \gamLongLo--\gamLongHi) for the \citet{Cumming2008} mass function. With masses log-uniform the rate is \gamFlat, and with $dN/d\ln M\propto M^{-1}$ it is \gamSteep, because the completeness falls steeply toward low masses. Of the \sliceObsThree\ detections, \NgamKnown\ orbit hosts of planets known before DR4. Their hosts were selected by RV surveys, and the recovery efficiency is calibrated on the same population, so we also computed the rate from the other \NgamNoKnown\ alone: \gamNoKnown\ (\gamNoKnownLo--\gamNoKnownHi). This rate is a lower limit, not an independent estimate, because the stars searched by RV surveys remain in the denominator and the recovery efficiency is calibrated on their planets. It shows that the candidates not known before DR4 would alone account for most of the RV expectation if all are planets. All these rates count every detection as a planet. Of the \sliceObsThree, \NgamPexo\ have a DPAC exoplanet probability, and these sum to \sumGamPexo. If the probabilities were calibrated, the rates would therefore be upper limits with respect to stellar impostors; for known planets, however, the probabilities appear to be too low (Section~\ref{sec:vetting}). Table~\ref{tab:gamma} collects these rates and four further variants: splitting the range at 1400\,d, above which the DR4 periods are least reliable; using tiers A and B alone; scaling $\rho$ up by \nssErrRatio\ to correct the parallax errors (Section~\ref{sec:occ_method}); and dropping the \NaccInGammaW\ detection whose host may be accelerated by a close companion (Section~\ref{sec:vetting}).

\begin{deluxetable}{lcc}
\tablecaption{Occurrence of 1--13\,$\Mj$ HZ giants at 800--2000\,d, per 100 stars per unit $\ln P$, for the baseline and its variants.\label{tab:gamma}}
\tablehead{\colhead{Variant} & \colhead{$N_{\rm det}$} & \colhead{$\Gamma$ (16th--84th)}}
\startdata
Baseline \citep[mass function of][]{Cumming2008} & \sliceObsThree & \gamLong\ (\gamLongLo--\gamLongHi) \\
Log-uniform masses & \sliceObsThree & \gamFlat \\
$dN/d\ln M\propto M^{-1}$ & \sliceObsThree & \gamSteep \\
Previously known planets removed\tablenotemark{a} & \NgamNoKnown & \gamNoKnown\ (\gamNoKnownLo--\gamNoKnownHi) \\
800--1400\,d only & \gamShortPN & \gamShortP\ (\gamShortPLo--\gamShortPHi) \\
1400--2000\,d only & \gamLongPN & \gamLongP\ (\gamLongPLo--\gamLongPHi) \\
Tiers A and B only & \gamLongABN & \gamLongAB\ (\gamLongABLo--\gamLongABHi) \\
$\rho$ scaled up by \nssErrRatio & \sliceObsThree & \gamRho\ (\gamRhoLo--\gamRhoHi) \\
Accelerated host removed & \nodata & \gamNoAcc \\
\cutinhead{RV expectation \citep{Cumming2008}}
Sun-like stars & \nodata & \gamCum \\
Scaled with stellar mass \citep{Johnson2010} & \nodata & \gamCumMass \\
\enddata
\tablecomments{All rates count every detection as a planet.}
\tablenotetext{a}{A lower limit (see text).}
\end{deluxetable}

The stars whose HZ reaches 800\,d are mostly F stars: weighted by their contribution to the denominator, their mean mass is \mEffLong\,$M_\odot$, their mean temperature \teffEffLong\,K, and \pctWeightF\% of the weight comes from stars hotter than 6000\,K. The mass--period distribution of RV planets \citep{Cumming2008} gives \gamCum\ per 100 stars per unit $\ln P$ over the same masses and periods for Sun-like stars, and \gamCumMass\ if giant-planet occurrence scales linearly with stellar mass \citep{Johnson2010}. Both are computed with the same mass function as our baseline rate. Our rate is thus comparable to the RV expectation; the rate from tiers A and B alone and the rate without previously known planets are lower. Below 400\,d, by contrast, the same model with the RV distribution predicts \sliceCumOne\ detections where DR4 has \sliceObsOne.

For completeness, the rate averaged over all HZ periods and host types is $\eta=\etaCorr$\% (\etaPlo--\etaPhi\%), but it is a lower limit set by the short-period deficit. The variants we tried, which cover mass bins, mass functions, tiers A and B alone, \texttt{Orbital} solutions alone and $P<1400$\,d, give \etaAllLo--\etaAllHi\%. For F and G hosts together the rate is \etaFG\% (\etaFGlo--\etaFGhi\%), and \NdetGevol\ of the G-star detections orbit hosts that FLAME classifies as evolved, whose HZ lies at long periods.

\subsection{Moons} \label{sec:moon_results}

Of the \Nohz\ HZ candidates, \Nwindow\ (\pctWindow\%) have $p_{\rm win}>0.5$, and \NwinGivenHz\ have $p_{\rm win}/p_{\rm OHZ}>0.5$. In practice the window is a cut in stellar insolation. The \NSrunaway\ HZ candidates with $\langle S\rangle>\Srunaway$ have none (Section~\ref{sec:moons}). For the others, $a_{\rm heat}$ has a median of \medAedge\,$R_p$, far inside $a_{\rm crit}$, and the window count changes mainly with the assumed albedo and runaway flux (Section~\ref{sec:sens}). For \NwinPeri\ of the \Nwindow\ planets with a window, however, the moon would receive more than the runaway flux near the planet's pericenter, so that the window holds only on average over the orbit.

\begin{figure}
\plotone{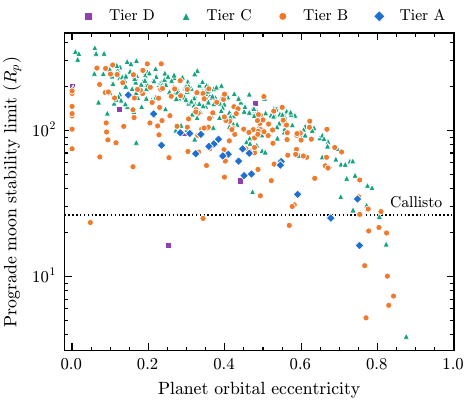}
\caption{Prograde moon stability limit $a_{\rm crit}$, in planetary radii, against planet eccentricity for the HZ sample, colored and shaped by tier. The dotted line marks Callisto's orbit around Jupiter (26\,$R_{\rm J}$). The \citet{RosarioFranco2020} fit used for $a_{\rm crit}$ is extrapolated for $e>0.5$.}
\label{fig:moons}
\end{figure}

The dynamically stable region is large because the planets are massive and on wide orbits. The median $a_{\rm crit}$ is \medAcritRp\,$R_p$ (about \medAcritDomRp\,$R_p$ with the \citet{Domingos2006} limit), compared with 26\,$R_{\rm J}$ for Callisto's orbit around Jupiter, and only \NbelowCallisto\ planets have $a_{\rm crit}$ inside that radius (Figure~\ref{fig:moons}). 

Tidal migration does not limit the moon masses of most of these planets. Equation~(\ref{eq:mmax}) gives $M_{\rm m,max}>10^3\,\Me$ for \Ncapped\ of the \Nohz, which is outside the range in which the equation holds, and we report these planets as not tidally limited. Because $M_{\rm m,max}\propto a_{\rm crit}^{13/2}$, the adopted limit gives maximum moon masses \mmaxRedLo--\mmaxRedHi\% of those with the \citet{Domingos2006} limit (for $e=0.5$ and 0), but this changes the count above $10^3\,\Me$ little. Formation sets a tighter limit. If the moons of a giant planet total about $10^{-4}$ of its mass, as in the Solar System \citep{Canup2006}, then \Ncw\ of the planets could have moon systems at least as massive as Mars ($0.107\,\Me$). That is roughly the minimum mass for long-term habitability \citep{Williams1997, Heller2014}.

We tested the \citet{RosarioFranco2020} limit with integrations of test moons around the \Nmoonsim\ highest-ranked tier A and B planets (Appendix~\ref{app:moonnbody}). Averaged over the \Nmoonphase\ sets of starting phases, the stability edge lies at a median of \moonEdgeRatio\ times the fitted value (\moonEdgeRatioLo--\moonEdgeRatioHi\ for individual planets) and \moonEdgeRatioDom\ times the \citet{Domingos2006} value. Taking for each planet the smallest edge over the sets of phases, which is closer to the definition of the fit, the median ratio is \moonMinRatio\ (\moonMinRatioLo--\moonMinRatioHi). Our integrations are therefore consistent with the \citet{RosarioFranco2020} fit, and we do not rescale it. The choice of limit matters little for the moon windows: with the larger \citet{Domingos2006} limit their number rises only from \Nwindow\ to \NwinDom, because $a_{\rm heat}$ lies far inside $a_{\rm crit}$ for all but the most eccentric planets.

\subsection{Trojans} \label{sec:trojans}

\begin{figure}
\plotone{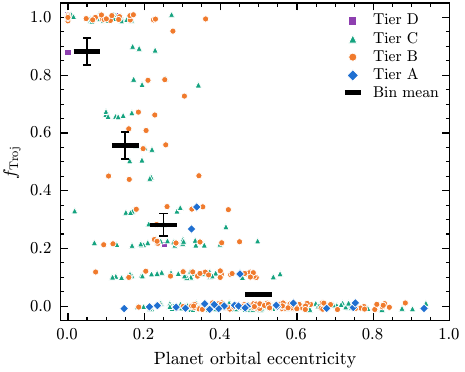}
\caption{Fraction $f_{\rm Troj}$ of the 18 Trojan test particles, started at $L_4$ and $L_5$, that remain co-orbital for $10^4$ orbits, against the planet's DR4 eccentricity. Each point is one HZ candidate, colored and shaped by tier. With 18 particles per system the fraction takes discrete values; the points are shifted vertically by up to 0.012 to show how many coincide, most of them at zero. Thick black bars give the mean in each eccentricity bin of Section~\ref{sec:trojans} ($e<0.1$, 0.1--0.2, 0.2--0.3 and $\ge0.3$), placed at the bin center, and the error bars its standard error. A system is called Trojan-stable if the fraction is at least 0.5.}
\label{fig:trojan}
\end{figure}

The surviving fraction $f_{\rm Troj}$ falls steeply with the planet's DR4 eccentricity (Figure~\ref{fig:trojan}). Its mean is \trojSurvOne\ for the \trojNOne\ planets with $e<0.1$, \trojSurvTwo\ for the \trojNTwo\ with $0.1\le e<0.2$, \trojSurvThree\ for the \trojNThree\ with $0.2\le e<0.3$ and \trojSurvFour\ for the \trojNFour\ with $e\ge0.3$. We find \Ntrojan\ Trojan-stable systems, all with $e\le\maxEtrojan$. Of the \Ntrojan, \NtrojanAB\ are in tiers A and B and \NtrojanFixed\ have DR4 eccentricities that were not fitted (Section~\ref{sec:census}), \NecZeroW\ of them exactly zero, and \Nlongsurv\ of the \Nlongrun\ remain Trojan-stable for $10^5$ orbits. The count depends on the criterion. Requiring only that both particles started at the $L_4$ and $L_5$ points (with no angle or period offset) survive gives \NtrojLag\ systems, with $e$ up to \maxELag, and at least one of the 18 particles survives in \NtrojAny. At moderate eccentricity the stable region is small and survives only near the Lagrange points, so the fraction-based criterion is the more conservative one. Of the \Nmulti\ matched HZ systems with other known planets, two are Trojan-stable without those planets and \NmultisurvPhrase\ so when they are included.

The steep decline with eccentricity is expected from the shrinking of the nonlinearly stable region around $L_4$ and $L_5$ in the elliptic restricted three-body problem \citep{Nauenberg2002}, and \citet{Dvorak2004} found the same in their integrations of HD~23079 and two other systems; at these mass ratios the points themselves are linearly stable for circular orbits, and in the elliptic problem over a range of eccentricity that narrows as the mass ratio grows \citep{Danby1964}. 

The counts above mainly reflect the eccentricity errors, because most DR4 eccentricities are not significant (Section~\ref{sec:census}). With the two random starting phases, \NtrojPhaseLo\ and \NtrojPhaseHi\ of the \Ntrojan\ systems remain Trojan-stable: particles seeded at the elliptic Lagrange points share the planet's mean anomaly, so a different starting phase follows nearly the same configuration. With eccentricities below $2.45\,\sigma_e$ set to zero, the HZ sample has \NohzLS\ planets, of which \Ntrojanls\ are Trojan-stable. With literature eccentricities for the known planets and DR4 values for the rest, \Ntrojanrvknown\ systems are Trojan-stable. Setting eccentricities to zero is an upper limit, because the population is eccentric (Section~\ref{sec:census}). To use that information, we fitted the outcome of every integration (Trojan-stable or not) as a logistic function of $e$ and of the mass ratio $\mu=M_2/(M_1+M_2)$. We then averaged this function over each planet's eccentricity posterior. The prior is a beta distribution with a standard deviation of 0.2 and the mean that \citet[Section~5.1.1 and Table~A1]{Bowler2026} find for the planet's mass (0.38 for 0.8--$4\,\Mj$ and 0.47 for 4--$120\,\Mj$). Their sample consists of G9--M1.5 dwarfs, so applying it to our F and G hosts is an extrapolation. The expected number of Trojan-stable systems is then \NtrojanPrior\ ($\pm$\NtrojanPriorSd\ from counting statistics alone, for fixed assumptions); with a flat prior the same calculation gives \NtrojanFlat, close to the direct count.

This expectation is set by the low-eccentricity tail of the prior, because the integrations find Trojans stable mostly below $e\approx0.15$ at typical mass ratios; with a standard deviation of 0.2, the prior puts \trojPlowLight\ and \trojPlowHeavy\ of its weight there for the two mass ranges. The tail depends more on the width of the distribution than on its mean. \citet{Bowler2026} constrain the mean, but the width is our assumption. Standard deviations of 0.15 and 0.25 give \trojSdLo\ and \trojSdHi\ Trojan-stable systems, and shifting the means by $\pm0.05$ gives \trojMeanLo--\trojMeanHi. Varying both together, and fitting the logistic model to the baseline integrations alone as well as to all of them, gives \trojRangeLo--\trojRangeHi, which we take as the plausible range. Widening the grid to standard deviations from \trojGridSdLo\ and mean shifts from \trojGridMeanLo\ gives \trojWideLo--\trojWideHi. The upper end of the range, for the lowest means and the widest prior, approaches the count at the DR4 eccentricities. A realistic eccentricity distribution therefore lowers the expected number in most cases, unless its low-eccentricity tail is heavy.

The mass ratio matters as much as the eccentricity. Among the planets with $e<0.2$, the mean $f_{\rm Troj}$ is \trojMuFOne\ for the \trojMuNOne\ with $\mu<0.004$, \trojMuFTwo\ for the \trojMuNTwo\ with $0.004\le\mu<0.008$, \trojMuFThree\ for the \trojMuNThree\ with $0.008\le\mu<0.012$ and \trojMuFFour\ for the \trojMuNFour\ with larger $\mu$. An RV minimum mass would understate $\mu$ and hence overstate Trojan stability.

\subsection{Highest-ranked Targets} \label{sec:top}

\begin{figure}
\plotone{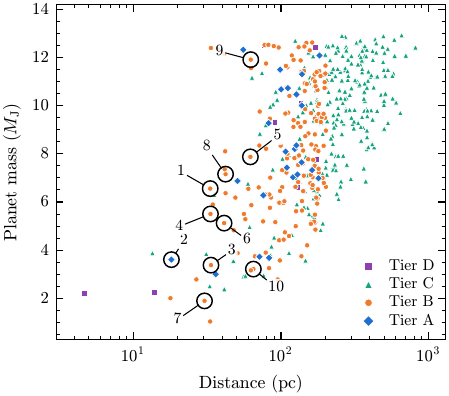}
\caption{Median companion mass $M_2$ against distance for the HZ sample, colored and shaped by tier. The ten highest-ranked tier A and B candidates are circled and labeled with their rank in Table~\ref{tab:top}.}
\label{fig:dist}
\end{figure}

Table~\ref{tab:top} lists the twenty highest-ranked candidates in tiers A and B, and Figure~\ref{fig:dist} shows the distance and mass of the whole HZ sample. The top-ranked planet, \TopName, is the known RV planet \TopLitName. DR4 gives it a mass of $\TopMtwo^{+\TopMtwoHi}_{-\TopMtwoLo}\,\Mj$, against \TopLitMass\,$\Mj$ in the archive, on a nearly circular orbit at $a=\TopA$\,au that lies within both HZ definitions. Several other planets in Table~\ref{tab:top} are known RV planets, including HD~23079\,b, whose Trojan configurations were studied by \citet{Eberle2011}. Of the \NAB\ planets in tiers A and B, \NABnew\ are new, and \NABnewHundred\ of those lie within 100\,pc. The highest-ranked new candidate by our score is \TopNewName\ (rank \TopNewRank), but it has one of the least secure orbits in Table~\ref{tab:top} and we do not regard it as established. It is a \TopNewM\,$\Mj$ companion of a star at \TopNewDist\,pc; its orbit has a significance of \TopNewSig, below the threshold of about 5 for \texttt{Orbital} solutions (Section~\ref{sec:dr4}). In its favor, DPAC gives it $P_{\rm exo}=\pexoOneSixty$ and an upper mass limit of \mupOneSixty\,$\Mj$ even allowing for light from the companion.

The host of this candidate, TYC~4885-1567-1, lies \wideOneSixtySep\arcsec\ from the bright star HIP~46509 ($\tau^1$~Hya). The two have the same parallax within the errors (\wideOneSixtyPlxHost\ and \wideOneSixtyPlxComp\,mas) and tangential velocities that differ by \wideOneSixtyDv\,km\,s$^{-1}$, so the two form a physical pair \wideOneSixtyAU\,au apart in projection. $\tau^1$~Hya is itself a single-lined spectroscopic binary with a period of about 2800\,d and a semi-amplitude of about 3\,km\,s$^{-1}$ in the SB9 catalog \citep{Pourbaix2004}, and its mean DR4 radial velocity (\wideOneSixtyRVcomp\,km\,s$^{-1}$, against \wideOneSixtyRVhost\ for the planet host) need not equal its systemic velocity. With the mean SB9 systemic velocity instead, the three-dimensional velocity difference is \wideOneSixtyDvThree\,km\,s$^{-1}$, still consistent with a bound pair. The DR4 orbit of Gaia-ASOI-00160 itself is less secure than its tier suggests: DPAC preferred it to a model of scan-angle-dependent signals by only $\Delta{\rm BIC}=\dbicOneSixty$. Such values are common. The median for the \NdbicHz\ HZ candidates that have one is \dbicHzMed, and \NdbicTopLow\ of the twenty candidates in Table~\ref{tab:top} have $\Delta{\rm BIC}<5$. So do \NdbicKnownLow\ of the \NdbicKnown\ known planets with matching DR4 periods that have a $\Delta$BIC (median \dbicKnownMed). A low value therefore does not by itself mark a spurious orbit. RVs are nevertheless needed to confirm this one. The predicted semi-amplitude is \KoneSixty\,m\,s$^{-1}$ (Table~\ref{tab:rvplan}), and RVS rules out a stellar companion (Section~\ref{sec:rvcheck}).

Gaia-ASOI-00996 (rank \rankNine) is the fainter component of the near-equal pair HD~44122: a star \nbNineSep\arcsec\ away ($\approx$\nbNineAU\,au in projection), brighter by \nbNineDG\,mag, has a parallax close to that of the host but fails the proper-motion test and has RUWE~\nbNineRuwe, which suggests that its own astrometry is disturbed. Such a neighbor can also affect the host's measurements, and this candidate, like the other hosts with brighter stars within 10\arcsec, is flagged in Table~\ref{tab:top}. We do not penalize the flag in the score, because only three hosts carry it and the effect of a neighbor depends on the scan geometry, but Gaia-ASOI-00996 should not be observed before its astrometry is checked against the neighbor's. Gaia-ASOI-04758 (rank \rankHot\ in tiers A and B) has the hottest HZ host (\teffHot\,K, so its HZ edges are evaluated at 7200\,K; Section~\ref{sec:stellar}), RVS velocities that DPAC finds variable, and an RVS limit (\mmaxHot\,$\Mj$) that allows a stellar companion on the DR4 orbit; it should be treated with caution.

\subsection{Wide Companions}

Across the HZ sample, \NwideHosts\ of the \Nohz\ hosts (\NwideHostsAB\ in tiers A and B) have a co-moving companion within 10,000\,au (Section~\ref{sec:vetting}), \NwideClose\ of them within 1000\,au; the closest is at \wideMinAU\,au. Our search differs from that of \citet{Dubey2026} in its sample, separation range and criteria, so this fraction (\pctWideHosts\%) cannot be compared directly with theirs. In tier B, \NwideBpdLow\ of the \NwideB\ hosts with companions have $p_{\rm dark}<0.5$; if their inner companions are luminous, these are hierarchical triples rather than planet hosts. RVS excludes a stellar inner companion for \NwideBpdLowExcl\ of the \NwideBpdLow\ (Section~\ref{sec:rvcheck}). Two further tier B hosts with $p_{\rm dark}<0.5$, Gaia-ASOI-05891 and 06683, have companions only at 10,000--20,000\,au. At their present separations the criterion of \citet{HolmanWiegert1999} allows stable planets at 1--3\,au unless the binary orbit is very eccentric, but Galactic tides and passing stars can drive wide companions inward over Gyr and excite the eccentricities of the planets \citep{Kaib2013, Nagpal2026}, which would affect Trojan stability. \NwideTwoAsWcap\ hosts have a companion within 2\arcsec, and for \NaccFlagW\ (all with companions within \accMaxSep\,au) the acceleration exceeds $a_0$. Of the latter, \NaccLongW\ (\accLongNames) have DR4 periods above 1400\,d, where an acceleration is hardest to separate from an orbit. All are flagged in the machine-readable table.

Two further properties of the wide pairs are exploratory: the sense of the planet's orbit relative to the pair, and the timescale on which the companion could excite the planet's eccentricity. First, \citet{Dubey2026} found that DR4 planet candidates tend to orbit in the same sense on the sky as their wide companions. For the \wideSenseN\ HZ hosts whose closest companion has a sense of relative motion measured at more than $3\sigma$ (neglecting the errors of the host's proper motion, so the cut is optimistic for close pairs), and whose inclination differs from $90^\circ$ by more than twice its error, the planet and the pair move in the same sense in \wideSenseSame\ (binomial $p=\wideSenseP$), in line with their finding and with that of \citet{Yee2026}, who finds 66 of 92 DR4 planetary companions in wide binaries orbiting in the same sense as the pair. All three analyses use the same DR4 orbits and partly the same systems, so this is not an independent confirmation. Second, a companion can excite the planet's eccentricity through the von Zeipel--Lidov--Kozai (ZLK) mechanism if the mutual inclination is large \citep{Naoz2016}. Taking the projected separation as the companion's semimajor axis and its mass from its absolute magnitude, the ZLK timescale of the closest companion is shorter than the host's age for \wideZlkAge\ of the \wideZlkN\ hosts (median \wideZlkMed\,Gyr), and shorter than the period of general-relativistic apsidal precession, which would suppress the oscillations, for \wideZlkGR. The projected separation underestimates the semimajor axis, which shortens the timescale by a factor of about two, while a circular outer orbit lengthens it, and the mutual inclination, which must exceed about $40^\circ$, is unknown; these conditions are therefore necessary, not sufficient. For some of these systems the eccentricities may not be primordial, which matters for the Trojan predictions.

\subsection{Follow-up Prospects}

Across the HZ sample the median $K$ is \medKplanet\,m\,s$^{-1}$ and the smallest is \minK\,m\,s$^{-1}$. Such amplitudes are within reach of existing high-resolution spectrographs, although the faintest hosts ($G=\maxG$) need large telescopes. Of the \NrvNewAB\ new candidates in tiers A and B, \NrvEasy\ have $G<12$ and $K>30$\,m\,s$^{-1}$ (median $K=\medKnewAB$\,m\,s$^{-1}$). Table~\ref{tab:rvplan} gives, for the fifteen highest ranked, the season of visibility and the predicted times of the first RV extrema after the start of 2027; for \NrvPhase\ of the \NrvNewAB\ the DR4 period error leaves these times uncertain by less than a tenth of the period. Because astrometry leaves the sign of the RV curve undetermined, the two extrema bracket the observations needed, and two or three epochs at high resolution, where a near-equal binary would appear double-lined, suffice to tell a planet from a stellar companion.

The median angular semimajor axis is \medThetaA\,mas and the median reflected-light contrast is $\medContrast$. The moon stability limit subtends a median of \medThetaMoon\,mas and up to \maxThetaMoon\,mas. A $10\,\Me$ Trojan would displace the planet from the position predicted by the reflex orbit by a median of \medTrojOff\,mas (at most \maxTrojOff\,mas), beyond the reach of any planned imaging facility. Only \NearName\,b, which is in tier D (Section~\ref{sec:validation}), lies within the 12\,pc at which HWO could detect lunar eclipses \citep{Limbach2026}, although Saturn-like rings may be detectable in reflected light out to 100\,pc \citep{Hopper2026}.

\subsection{Overlap with Technosignature Searches} \label{sec:seti}

After propagating the DR4 positions to the epoch of each catalog, we cross-matched the HZ hosts with the Breakthrough Listen target list of \citet{Isaacson2017} and with the catalog of \citet{Wlodarczyk2020}. The latter lists the \textit{Gaia} stars within the half-power beams of the Green Bank and Parkes observations of \citet{Price2020}, with the minimum detectable transmitter power for each. Of the HZ hosts, \NBL\ lie in an observed field, \NBLprimary\ of them as the primary target, and \NIsaacson\ are on the \citet{Isaacson2017} list. The most constraining limit, an equivalent isotropic radiated power of $\minEIRP$\,W, is for \minEIRPname\ (tier \minEIRPtier). Of the \Nfifty\ HZ hosts within 50\,pc, \Nunobservedfifty\ have not been observed. We have not searched later surveys or other facilities, so these numbers describe only the Breakthrough Listen nearby-star program. The Earth Transit Zone \citep{Heller2016, Kaltenegger2021}, the strip of sky from which Earth is seen to transit the Sun, contains \etzPhrase; since it covers about 0.5\% of the sky, \NetzExp\ would be expected by chance.

\input{table_top.tex}

\input{table_rvplan.tex}

\section{Sensitivity to Assumptions} \label{sec:sens}

Table~\ref{tab:sens} shows how the main counts change when we vary one input at a time. The largest change comes from the luminosity. With FLAME luminosities and GSP-Phot temperatures the HZ count rises by \NFlameGain. This variant adds \NFlameNew\ planets and removes a few. Of those added, \NFlameBadT\ have GSP-Phot temperatures that disagree with their colors by more than 500\,K; the bad temperatures discussed in Section~\ref{sec:stellar} thus account for about half of the gain. Shifting all our luminosities by $+0.025$ or $-0.025$\,dex, slightly more than their scatter (\dLumSigHot\,dex) and median offset (\dLumMedHot\,dex) from FLAME, gives \NohzLumUpS\ and \NohzLumDownS\ HZ candidates. Shifts of $+0.1$ and $-0.1$\,dex, more than four times the scatter against FLAME for FGK hosts, give \NohzLumUp\ and \NohzLumDown. This systematic, not the Monte Carlo scatter, dominates the uncertainty of the count.

Extinction is small for most hosts: the median $A_0$ of the HZ hosts is \medAzero\,mag, rising to \medAzeroFar\,mag for the \Nfar\ beyond 200\,pc, with a maximum of \maxAzero\,mag, and for a typical host the correction raises $L$ by \medDlogLext\,dex. Without it the count falls to \NohzNoExt, and with the extinction doubled it is \NohzExtTwo. The \NextOnly\ planets that are in the HZ only with the correction are mostly (\pctExtOnlyC\%) in tier C, and for them the unpropagated uncertainty of the map matters; the largest correction is $A_G=\maxAGhz$\,mag. We do not use the GSP-Phot extinctions, whose median $A_G$ for the HZ hosts is \medAgGsp\,mag against \medAG\,mag from the dust map, a further sign of the temperature--extinction degeneracy. Drawing the orbital elements independently, without their correlations, gives \NohzNoCorr.

Excluding evolved hosts leaves \NohzEvol\ HZ candidates. The baseline sample has \Nnotevolved\ around main-sequence hosts; the difference between the two numbers is Monte Carlo noise. Including poorly constrained solutions gives \NohzPoor. With \Nseeds\ different random seeds the count ranges from \NseedMin\ to \NseedMax\ (mean \NseedMean, standard deviation \NseedSd), and \NseedChange\ planets near the threshold move in or out. Setting insignificant eccentricities to zero gives \NohzLS\ and lowers the median eccentricity to \medELS. Replacing each DR4 period above 1400\,d by draws from the ratios of literature to DR4 periods found for known planets (Section~\ref{sec:orbits}) gives \NohzPemp.

The moon-window count depends mainly on the moon's albedo: it is \NwinAlbLo\ for an albedo of 0.1 and \NwinAlbHi\ for 0.5. Runaway limits of 270 and 320\,W\,m$^{-2}$ give \NwinFrgLo\ and \NwinFrgHi. The tidal parameters hardly matter: changing the moon's $k_2/Q$ tenfold in either direction gives \NwinKqLo\ and \NwinKqHi, and raising its eccentricity to 0.01 gives \NwinEmHi. Changing the planet's $Q_p/k_{2,p}$ affects only $M_{\rm m,max}$.

\input{table_sens.tex}

\section{Discussion} \label{sec:discussion}

\subsection{Contamination}

The DR4 candidates are not confirmed planets, and our HZ sample inherits their contamination. Tier C, which holds \NC\ of the \Nohz\ HZ candidates, is largely unvalidated (Section~\ref{sec:vetting}). A companion that is itself a faint star dilutes the photocenter motion and can mimic a giant planet, and tier C is where such systems are most likely to remain. The median mass of the tier C planets, \medMC\,$\Mj$, is higher than the \medMAB\,$\Mj$ of tiers A and B. This is partly a selection effect, because the tier C hosts are about twice as distant (median \medDistC\,pc against \medDistAB\,pc) and only more massive companions are detectable there, but it would also be expected if some are diluted stellar companions. RV follow-up of 28 DR3 candidates around M and K dwarfs showed 21 of them to be stellar binaries \citep{Stefansson2025}, whereas \citet{Lammers2025} expect genuine planets to outnumber binary impostors in DR4 by a factor of five or more, except around M dwarfs inside 1\,au. Tier C has had little validation, and a substantial fraction of impostors there would not be surprising. The RVS test of Section~\ref{sec:rvcheck} gives the first tier-by-tier constraint. It excludes stellar companions for \pctRvsExclA\% of tier A, \pctRvsExclB\% of tier B and \pctRvsExclC\% of tier C, and finds variable velocities, a likely sign of a stellar companion, for \NrvsVarA, \NrvsVarB\ and \NrvsVarC\ of them. Neither fraction bounds the false-positive rate, because the main impostors, near-equal binaries, are invisible to the test (Section~\ref{sec:rvcheck}).

The HARPS archive has enough velocities to test none of the new HZ candidates (Section~\ref{sec:rvcheck}), and HARPS-N has only \hnRVmin--\hnRVmax\ velocities for each of the \NhnHZ\ it validates. Apart from the \NhnHZ\ planets whose HARPS-N velocities \citet{Sozzetti2026} found compatible with the DR4 orbits, the new candidates remain untested by precise RVs. The DPAC exoplanet probability (Section~\ref{sec:vetting}) is at least 0.5 for only \NpexoHi\ of the HZ candidates, although it rests on the same color--magnitude position as $p_{\rm dark}$ and is not an independent test. Follow-up of DR4 candidates has begun with spectroscopy \citep{Petigura2026} and, for pulsating A and F stars, with light-travel-time variations \citep{LammersWinn2026}. Independent reductions of the DR4 astrometry \citep{ElBadry2026} offer another check on the long-period orbits.

\subsection{Eccentricities}

Of the DR4 orbital elements, the eccentricity limits our results most. The Trojan counts and the whole-orbit HZ counts change severalfold when the insignificant eccentricities are set to zero (Sections~\ref{sec:census} and \ref{sec:trojans}). The effect on the HZ classification itself is smaller: at $e=0.5$ the factor $(1-e^2)^{-1/2}$ raises the mean insolation by 15\% relative to a circular orbit, but overestimating $e$ by \valBias, the median offset for the known planets (Section~\ref{sec:orbits}), changes it by only about \pctSbias\% at that eccentricity. The RV-constrained solutions suggest a larger bias, \rvcDeMed\ (Section~\ref{sec:rvcheck}), which would change it by about \pctSbiasRvc\%. Because $e$ and $a_0$ are correlated, an overestimated $e$ can also bias the mass. For the \NrvcHZ\ HZ candidates with RV-constrained solutions, those solutions give better eccentricities; we use them only as a check, so that all planets are treated in the same way, but they would be the better choice for detailed modeling of individual known systems.

\subsection{Occurrence Rate}

Our results show that the occurrence rate of HZ giants from DR4 is limited less by statistics than by the detection model at short periods. Where the model is calibrated, at 800--2000\,d, the DR4 rate is comparable to the RV distribution of \citet{Cumming2008}, or slightly below it once the higher masses of the F-type hosts that dominate there are taken into account (Section~\ref{sec:occ}). Averaged over the HZ of all FGK stars, the RV distribution predicts \etaCumming\% for 1--13\,$\Mj$, \etaCumRatio\ times our \etaCorr\%, and the whole difference arises below 800\,d. 

\citet{Sozzetti2026} found a similar shortfall, and \citet{Chachan2026b} attribute the low DR4 yield to a fall-off in giant-planet occurrence above about 5--7\,$\Mj$ around Sun-like stars, at a mass that rises with stellar mass, as predicted by \citet{Chachan2026a}. Because our 800--2000\,d rate is dominated by F stars, such a dependence would favor the mass-scaled RV prediction. For giants of 1--20\,$\Mj$ with periods of 1--8\,yr around stars of 0.65--1.4\,$M_\odot$ within 100\,pc, \citet{Sozzetti2026} derive 2.08\% per single star from DR4 (\sozPerStar\% per star), about 2.5 times below the RV rate they quote. For the same ranges of planet mass, period, stellar mass and distance, our model gives \sozEta\% per star before any efficiency correction. The agreement is partly fortuitous: we count \sozN\ detections among \sozNpar\ stars with a mean completeness of \sozC, against their \sozTheirN\ among \sozTheirRef\ with \sozTheirC. \citet{Hill2018} found 6.5\% for G stars and 11.5\% for K stars for 3--25\,$R_\oplus$ planets in the optimistic HZ of Kepler stars, a sample dominated by planets far below the DR4 mass limit. Multiplying our average rate by the fraction of the counted planets that have a moon window (\pctWinDet\%) gives about one star in \oneInWin\ with an HZ giant that has room for a habitable moon, and one in \oneInWinFG\ for F and G stars; both are lower limits.

\subsection{Moons and Their Detection}

Our moon model omits several effects. We assume Earth-like moons with a single albedo and fixed tidal parameters, ignore the light and heat of the planet, which matter for close-in moons of young, massive giants \citep{HellerBarnes2015, Dobos2017}, and use a runaway limit that does not depend on stellar temperature. Including the planet's own emission would move $a_{\rm heat}$ outward and shrink the window. We also take moon formation for granted. Giants now in the HZ would have had to form beyond the ice line and migrate inward to build large icy moons \citep{Heller2015}, and the moons may not survive that migration \citep{PerezRodrigo2026}. Around the few M-dwarf hosts, tides may remove large moons altogether \citep{Patel2025}. A moon window is therefore necessary but not sufficient for a habitable moon.

Detecting moons of these planets is beyond current capabilities. Astrometric detection of moons around directly imaged giants has been proposed \citep{Wagner2025, Wagner2026}, and the Habitable Worlds Observatory could detect lunar eclipses in the nearest systems \citep{Limbach2026} and icy moons and rings in reflected light \citep{Hopper2026}. Our list adds \Nohz\ candidate HZ giants with astrometric masses, \Nhundred\ of them within 100\,pc, to the targets for such work.

\section{Conclusions} \label{sec:conclusions}

We have used the astrometric orbits of \gdr\ to identify about \Nohz\ giant-planet candidates with a probability above 0.5 of orbiting in the optimistic HZ of their star. Not all need be planets: the DPAC exoplanet probabilities, which refer to dark companions below $20\,\Mj$, sum to about \sumPexo\ among the \NpexoHz\ candidates that have one, and this is the expected number of planets only if those probabilities are calibrated. Most are in previously unknown systems, and \NAB\ have the most reliable DR4 solutions (tiers A and B). Because astrometry gives true masses if the companions are dark, the moon-stability and tidal limits are free of the inclination ambiguity of RV samples. The stable region for prograde moons is large for nearly all of them, and \Nwindow\ have a window in which an Earth-like moon would be both stable and below the runaway-greenhouse flux on average, although near pericenter the flux would exceed that limit for \NwinPeri\ of them.

The number of systems in which Trojans survive $10^4$ orbits depends on the eccentricities assumed. It is \Ntrojan\ at the DR4 eccentricities, \Ntrojanls\ if all insignificant eccentricities were zero, and about \NtrojanPrior\ (\trojRangeLo--\trojRangeHi) for a beta distribution with the mean eccentricity of \citet{Bowler2026} and an assumed width, where it is set mainly by the low-eccentricity tail. Their survival depends as strongly on the planet-to-star mass ratio as on eccentricity, which is where astrometric masses matter most. 

DR4 periods below 1400\,d mostly agree with those of known planets (\valBelowK\ of \valBelowN\ within 10\%); longer DR4 periods agree for only \valLongK\ of \valLongN, and where they disagree with a known planet they are more often too short than too long; \NlongP\ HZ candidates are affected. Our refit of the epoch astrometry shows that the data allow the DR4 periods but for \NrefitOpen\ of the \NrefitHz\ do not bound them from above, so these periods are best read as approximate lower limits. If the companions are required to be substellar, \NrefitStayPhrase\ of the \NrefitHz\ remain likely HZ candidates (\NrefitStayABPhrase\ of the \NrefitAB\ in tiers A and B), and the HZ sample would shrink to about \NohzRefit.

At 800--2000\,d, where our detection model is calibrated, the occurrence of 1--13\,$\Mj$ giants in the optimistic HZ is \gamLong\ (\gamLongLo--\gamLongHi) per 100 stars per unit $\ln P$, mostly around F stars, for the mass function of RV surveys, and \gamFlat--\gamSteep\ for other mass functions. This is comparable to the \gamCum--\gamCumMass\ expected from RV surveys; tiers A and B alone give \gamLongAB, and the candidates not known before DR4 give a lower limit of \gamNoKnown. At shorter periods DR4 contains far fewer HZ giants than our model predicts, so averages over the whole HZ of nearby stars are lower limits. Of the \NarchTestable\ known HZ planets whose DR4 orbits archival HARPS velocities can test, \NarchCons\ agree with the data and \NarchIncons\ do not. The DR4 RVS velocities show no single-lined stellar companion on the DR4 orbit for \NrvsExcl\ of the hosts, but cannot test near-equal binaries, the main impostors. RV monitoring of the \NAB\ candidates in tiers A and B would test them and measure the eccentricities on which the Trojan predictions depend; \NrvEasy\ of the new ones have $G<12$ and $K>30$\,m\,s$^{-1}$. Breakthrough Listen has observed the fields of \NBL\ HZ hosts, leaving \Nunobservedfifty\ of the \Nfifty\ within 50\,pc unobserved.

\section*{Acknowledgments}
This work has made use of data from the European Space Agency (ESA) mission \textit{Gaia} (\url{https://www.cosmos.esa.int/gaia}; \citealt{Gaia2016}), processed by the \textit{Gaia} Data Processing and Analysis Consortium (DPAC, \url{https://www.cosmos.esa.int/web/gaia/dpac/consortium}). Funding for the DPAC has been provided by national institutions, in particular the institutions participating in the \textit{Gaia} Multilateral Agreement. This research has made use of the NASA Exoplanet Archive, which is operated by the California Institute of Technology under contract with NASA under the Exoplanet Exploration Program, and of the VizieR catalog access tool \citep{Ochsenbein2000}. D.D.\ discloses support for the research of this work from Excellence Cluster ORIGINS, which is funded by the Deutsche Forschungsgemeinschaft (DFG, German Research Foundation) under Germany's Excellence Strategy -- EXC-2094--390783311 (\url{http://www.universe-cluster.de/}). S.H.C.\ used an AI assistant (Claude, Anthropic) to help write the analysis code, check the literature and edit the text. All results were produced by the scripts in the accompanying repository, and the authors take full responsibility for the content.

\facilities{Gaia, Exoplanet Archive}

\software{REBOUND \citep{Rein2012, Rein2015}, NumPy \citep{Harris2020}, SciPy \citep{Virtanen2020}, pandas \citep{McKinney2010}, Matplotlib \citep{Hunter2007}, Astropy \citep{Astropy2022}}

\section*{Data Availability}
All inputs are public: the DR4 tables were retrieved through the \textit{Gaia} archive TAP service, the planet parameters from the NASA Exoplanet Archive Planetary Systems Composite Parameters table (\dataset[doi:10.26133/NEA13]{https://doi.org/10.26133/NEA13}), and the Breakthrough Listen catalogs, the HARPS RV database \citep{Perdelwitz2024} and the dust map of \citet{Vergely2022} from VizieR. The DR4 epoch astrometry (Section~\ref{sec:epoch}) comes from the \textit{Gaia} archive data server. The HARPS-N outcomes and velocity counts of \citet{Sozzetti2026} and the SB9 systemic velocities of $\tau^1$~Hya were transcribed by hand (\texttt{data/harpsn\_sozzetti2026.csv} and \texttt{scripts/make\_numbers.py}). The retrieved inputs (including the 66\,MB Breakthrough Listen catalog, which the repository script downloads if it is missing), the analysis scripts and the full machine-readable table are available at \url{https://github.com/sehajchawla/gaia-dr4-hz-giants} and archived on Zenodo (\dataset[doi:\zenodoDOI]{https://doi.org/\zenodoDOI}). The scripts run with fixed random seeds and reproduce all tables, figures and quoted values from the archived inputs; the $N$-body results are reproducible to floating-point precision on a given platform.

\appendix

\section{N-body Test of the Moon-stability Limit} \label{app:moonnbody}

In our integrations of test moons around the \Nmoonsim\ highest-ranked tier A and B planets, the stability edge, averaged over the \Nmoonphase\ sets of starting phases, lies at a median of \moonEdgeRatio\ times the \citet{RosarioFranco2020} value (\moonEdgeRatioLo--\moonEdgeRatioHi\ for individual planets) and \moonEdgeRatioDom\ times the \citet{Domingos2006} value. The median ratio varies between \moonPhaseLo\ and \moonPhaseHi\ from one set of phases to another, and the edge of a given planet by a median of \moonPhaseScatter\,$R_H$. Averaged over phases, the ratio rises with the planet's eccentricity (Spearman correlation \moonRhoMean), and each of the sets with random phases shows the same sense (\moonRhoLo\ to \moonRhoHi); only the set with fixed phases does not (\moonRhoFixed). Relative to the fit, the averaged edge therefore moves outward as $e$ grows. The largest ratio, \moonEdgeRatioHi, is for \moonMaxName\ at $e=\moonMaxE$, where the fit is extrapolated; for $e\le0.5$ the range is \moonRatioLoLe--\moonRatioHiLe. The distance criterion gives the same edge as the osculating one in \NmoonDistSame\ of \NmoonDistRuns\ runs, so neither the level nor the trend depends on the loss criterion. The edges are resolved to the 0.02\,$R_H$ spacing of the test moons, about twice their scatter between sets of phases. Over $10^5$ orbits the edge for the first set is a median of \moonLongRatio\ times its $10^4$-orbit value (at least \moonLongMin), so the longer integrations barely shrink the stable region. Taking for each planet the smallest edge over the sets of phases, closer to the definition of the fit, the median ratio is \moonMinRatio\ (\moonMinRatioLo--\moonMinRatioHi), so our integrations are consistent with the \citet{RosarioFranco2020} fit, and we do not rescale it. Relative to the \citet{Domingos2006} limit, the edges of the fixed-phase set lie at a median of \moonDomFixed, with a Spearman correlation with $e$ of \moonRhoDomFixed, a trend that the random phases do not reproduce. Part of the rise of the ratio with $e$ is a matter of convention: the half-step we add to place the edge is a larger fraction of a small edge, and at $e>0.4$ the grid step is 10--15\% of the edge. \citet{Cuntz2013} found prograde moons of HD~23079\,b stable out to 0.31--0.35\,$R_H$, close to the 0.36\,$R_H$ of the \citet{RosarioFranco2020} fit at its literature eccentricity, and retrograde moons stable almost twice as far out.

\bibliography{references}{}
\bibliographystyle{aasjournal}

\end{document}

%% file: numbers.tex
\newcommand{\Nentries}{9{,}595}
\newcommand{\Ncand}{9{,}581}
\newcommand{\Nrej}{120}
\newcommand{\Nastro}{6{,}830}
\newcommand{\Nplanet}{2{,}601}
\newcommand{\Nohz}{440}
\newcommand{\Nchz}{324}

\newcommand{\NA}{24}
\newcommand{\NB}{166}
\newcommand{\NC}{242}
\newcommand{\ND}{8}
\newcommand{\NAB}{190}
\newcommand{\Nnew}{414}
\newcommand{\Nknownhz}{26}
\newcommand{\Nhundred}{90}
\newcommand{\Nfifty}{28}

\newcommand{\Nwhole}{80}
\newcommand{\Nyearalias}{8}
\newcommand{\Nscanalias}{5}
\newcommand{\Nscanaliasall}{68}

\newcommand{\etzPhrase}{none of the hosts}

\newcommand{\medEhz}{0.36}
\newcommand{\sumPohz}{524}
\newcommand{\sdSumPohz}{14}

\newcommand{\Nnear}{116}
\newcommand{\Nsupp}{40}
\newcommand{\Nalt}{84}
\newcommand{\Nevolved}{107}
\newcommand{\Nnotevolved}{333}
\newcommand{\Ncapped}{409}
\newcommand{\Ncw}{424}
\newcommand{\medEsig}{1.4}

\newcommand{\NCnoval}{231}
\newcommand{\Nfar}{172}
\newcommand{\Nagedefault}{2}

\newcommand{\NwinGivenHz}{403}
\newcommand{\NwinPeri}{182}
\newcommand{\medDistC}{256}
\newcommand{\medDistAB}{127}
\newcommand{\Necfixed}{16}
\newcommand{\NEhalf}{122}
\newcommand{\medSigE}{0.24}
\newcommand{\NEls}{317}
\newcommand{\NeFit}{424}
\newcommand{\pctElsHz}{75}

\newcommand{\Srunaway}{1.24}
\newcommand{\NSrunaway}{31}
\newcommand{\medAedge}{6}
\newcommand{\noiseMedE}{0.29}
\newcommand{\medMhz}{9.4}

\newcommand{\pctTeffBad}{3.4}
\newcommand{\NLumHot}{1{,}741}
\newcommand{\dLumMedHot}{$-$0.018}
\newcommand{\dLumSigHot}{0.022}
\newcommand{\NLumCool}{1{,}575}
\newcommand{\dLumMedCool}{$-$0.19}
\newcommand{\lumErr}{0.022}
\newcommand{\nmc}{2{,}000}
\newcommand{\mtwoRatio}{1.010}
\newcommand{\NmtwoCmp}{1{,}436}
\newcommand{\Nwindow}{377}
\newcommand{\pctWindow}{86}

\newcommand{\medAcritRp}{130}
\newcommand{\NbelowCallisto}{22}
\newcommand{\Ntrojan}{81}
\newcommand{\maxEtrojan}{0.36}
\newcommand{\NtrojLag}{138}
\newcommand{\maxELag}{0.50}
\newcommand{\NtrojAny}{195}
\newcommand{\NtrojanAB}{36}

\newcommand{\NtrojanFixed}{15}
\newcommand{\trojSurvOne}{0.88}
\newcommand{\trojNOne}{33}
\newcommand{\trojSurvTwo}{0.56}
\newcommand{\trojNTwo}{66}
\newcommand{\trojSurvThree}{0.28}
\newcommand{\trojNThree}{59}
\newcommand{\trojSurvFour}{0.04}
\newcommand{\trojNFour}{282}
\newcommand{\Nlongrun}{81}
\newcommand{\Nlongsurv}{77}
\newcommand{\Nmulti}{3}

\newcommand{\Nmoonsim}{20}
\newcommand{\Nmoonphase}{8}
\newcommand{\moonEdgeRatio}{1.10}
\newcommand{\moonEdgeRatioLo}{1.03}
\newcommand{\moonEdgeRatioHi}{1.27}
\newcommand{\moonEdgeRatioDom}{0.89}
\newcommand{\moonPhaseLo}{1.06}
\newcommand{\moonPhaseHi}{1.14}
\newcommand{\moonRhoLo}{+0.74}
\newcommand{\moonRhoHi}{+0.97}
\newcommand{\moonRhoFixed}{+0.13}
\newcommand{\moonRhoMean}{+0.97}
\newcommand{\moonLongRatio}{1.00}
\newcommand{\moonLongMin}{0.88}

\newcommand{\moonPhaseScatter}{0.011}
\newcommand{\Ntrojanrvknown}{86}
\newcommand{\Ntrojanls}{292}
\newcommand{\NBL}{7}
\newcommand{\NBLprimary}{5}
\newcommand{\NIsaacson}{5}

\newcommand{\Nunobservedfifty}{22}
\newcommand{\minEIRP}{1.9\times10^{10}}
\newcommand{\Nval}{45}
\newcommand{\valdP}{2.0}
\newcommand{\valdE}{+0.03}
\newcommand{\valMeanDE}{+0.07}
\newcommand{\valAbsDE}{0.11}
\newcommand{\valNEhigh}{29}
\newcommand{\valNTrue}{29}
\newcommand{\valMassRatio}{0.98}
\newcommand{\valNhz}{20}

\newcommand{\valBiasLo}{$-$0.01}
\newcommand{\valBiasHi}{+0.11}
\newcommand{\valSignP}{0.07}
\newcommand{\valMassLo}{0.82}
\newcommand{\valMassHi}{1.15}
\newcommand{\medKplanet}{150}
\newcommand{\medThetaA}{12}
\newcommand{\medContrast}{7\times10^{-9}}

\newcommand{\medTrojOff}{0.03}
\newcommand{\maxTrojOff}{1.9}
\newcommand{\medThetaMoon}{0.31}
\newcommand{\NearName}{GJ~876}
\newcommand{\minK}{15}

\newcommand{\maxG}{13.5}

\newcommand{\NouterHZ}{299}
\newcommand{\Ncool}{7}
\newcommand{\medMC}{10.1}
\newcommand{\medMAB}{7.8}
\newcommand{\NetzExp}{2.0}
\newcommand{\maxThetaMoon}{6.3}
\newcommand{\Nparent}{64{,}487}
\newcommand{\NdetParent}{49}
\newcommand{\NdetAB}{35}
\newcommand{\NdetEvol}{10}

\newcommand{\medTeffParent}{4850}
\newcommand{\medMParent}{0.71}

\newcommand{\meanCompl}{0.25}

\newcommand{\NrhoCal}{332}
\newcommand{\rhoShort}{1.5}
\newcommand{\rhoLong}{1.9}
\newcommand{\thrSig}{5}

\newcommand{\NrvPred}{37}
\newcommand{\NrvRec}{24}
\newcommand{\NrvRecPl}{22}

\newcommand{\effRecov}{65}
\newcommand{\etaCorr}{0.47}
\newcommand{\etaPlo}{0.40}
\newcommand{\etaPhi}{0.58}

\newcommand{\ComplOne}{0.05}

\newcommand{\ComplTwo}{0.31}

\newcommand{\ComplThree}{0.65}

\newcommand{\NparK}{41{,}806}
\newcommand{\NdetK}{4}
\newcommand{\NexpK}{28}

\newcommand{\effShortN}{7}
\newcommand{\effShortK}{4}
\newcommand{\effLongN}{30}
\newcommand{\effLongK}{20}
\newcommand{\sozC}{0.52}
\newcommand{\sozN}{206}
\newcommand{\sozEta}{1.10}

\newcommand{\sozPerStar}{1.04}
\newcommand{\etaCumming}{1.44}

\newcommand{\NohzPoor}{440}

\newcommand{\NwinAlbLo}{343}
\newcommand{\NwinAlbHi}{406}
\newcommand{\NwinEmHi}{373}
\newcommand{\NwinKqLo}{378}
\newcommand{\NwinKqHi}{375}
\newcommand{\NwinFrgLo}{367}
\newcommand{\NwinFrgHi}{385}
\newcommand{\NohzLS}{419}
\newcommand{\NwholeLS}{303}
\newcommand{\medELS}{0.00}
\newcommand{\NwinDom}{389}
\newcommand{\NohzPemp}{361}
\newcommand{\NohzExtTwo}{470}
\newcommand{\NohzEvol}{330}
\newcommand{\NohzLumUp}{570}
\newcommand{\NohzLumDown}{319}
\newcommand{\NFlameBadT}{30}
\newcommand{\NFlameNew}{56}
\newcommand{\NFlameGain}{47}
\newcommand{\valBias}{0.03}
\newcommand{\pctSbias}{2}

\newcommand{\upsAndRatio}{0.38}
\newcommand{\valNout}{3}
\newcommand{\TopName}{Gaia-ASOI-08212}

\newcommand{\TopMtwo}{6.6}
\newcommand{\TopMtwoLo}{0.6}
\newcommand{\TopMtwoHi}{0.6}

\newcommand{\TopA}{2.11}

\newcommand{\TopLitMass}{5.7}
\newcommand{\TopLitName}{HD~10697 b}
\newcommand{\NABnew}{172}
\newcommand{\NABnewHundred}{46}
\newcommand{\TopNewName}{Gaia-ASOI-00160}
\newcommand{\TopNewDist}{18.1}
\newcommand{\TopNewM}{3.6}
\newcommand{\TopNewRank}{2}

\newcommand{\NpexoHi}{299}
\newcommand{\NpexoLo}{87}
\newcommand{\NpexoNone}{54}
\newcommand{\NpexoHiAB}{142}
\newcommand{\NmupLow}{77}
\newcommand{\NmupHigh}{354}
\newcommand{\NmupKnown}{431}

\newcommand{\NsigLow}{56}
\newcommand{\NsigVeryLow}{13}

\newcommand{\NlongP}{133}

\newcommand{\maxTeffA}{5700}

\newcommand{\NorbOhz}{356}
\newcommand{\NseedMin}{436}
\newcommand{\NseedMax}{440}
\newcommand{\NseedSd}{2}
\newcommand{\NseedMean}{438}
\newcommand{\Nseeds}{9}
\newcommand{\NseedChange}{16}
\newcommand{\NohzLumUpS}{468}
\newcommand{\NohzLumDownS}{400}
\newcommand{\NtrojanPrior}{45}
\newcommand{\NtrojanPriorSd}{6}
\newcommand{\NtrojanFlat}{78}

\newcommand{\trojMuNOne}{9}
\newcommand{\trojMuFOne}{0.98}
\newcommand{\trojMuNTwo}{47}
\newcommand{\trojMuFTwo}{0.84}
\newcommand{\trojMuNThree}{39}
\newcommand{\trojMuFThree}{0.44}
\newcommand{\trojMuNFour}{4}
\newcommand{\trojMuFFour}{0.11}

\newcommand{\sliceObsOne}{5}
\newcommand{\sliceExpOne}{32}
\newcommand{\sliceCumOne}{84}
\newcommand{\sliceObsTwo}{10}
\newcommand{\sliceExpTwo}{11}

\newcommand{\sliceObsThree}{34}
\newcommand{\sliceExpThree}{6}

\newcommand{\medPdet}{1023}
\newcommand{\gamLong}{2.1}
\newcommand{\gamLongLo}{1.7}
\newcommand{\gamLongHi}{2.6}
\newcommand{\gamCum}{1.7}
\newcommand{\NstarsLong}{15{,}079}
\newcommand{\gamCumMass}{2.2}
\newcommand{\mEffLong}{1.3}
\newcommand{\teffEffLong}{6200}
\newcommand{\pctWeightF}{71}
\newcommand{\gamLongAB}{1.3}
\newcommand{\gamLongABLo}{1.0}
\newcommand{\gamLongABHi}{1.6}
\newcommand{\gamLongABN}{21}
\newcommand{\gamShortP}{1.8}
\newcommand{\gamShortPLo}{1.4}
\newcommand{\gamShortPHi}{2.3}
\newcommand{\gamShortPN}{25}
\newcommand{\gamLongP}{3.2}
\newcommand{\gamLongPLo}{2.2}
\newcommand{\gamLongPHi}{4.5}
\newcommand{\gamLongPN}{9}
\newcommand{\gamRho}{2.5}
\newcommand{\gamRhoLo}{2.0}
\newcommand{\gamRhoHi}{3.1}

\newcommand{\NdetRaw}{57}

\newcommand{\NdetExclRvcW}{three}
\newcommand{\NdetExclModelW}{five}
\newcommand{\nssErrRatio}{1.20}
\newcommand{\etaFG}{1.03}
\newcommand{\etaFGlo}{0.85}
\newcommand{\etaFGhi}{1.25}

\newcommand{\pKbinom}{4\times10^{-13}}
\newcommand{\NdetGevol}{9}

\newcommand{\etaAllLo}{0.34}
\newcommand{\etaAllHi}{0.82}
\newcommand{\pctWinDet}{84}
\newcommand{\oneInWin}{250}
\newcommand{\oneInWinFG}{120}

\newcommand{\sozTheirN}{246}
\newcommand{\sozTheirRef}{60{,}766}
\newcommand{\sozTheirC}{0.39}
\newcommand{\sozNpar}{36{,}141}
\newcommand{\valNall}{69}
\newcommand{\valNallTen}{45}

\newcommand{\valShortN}{25}
\newcommand{\valShortK}{21}
\newcommand{\valMidN}{20}
\newcommand{\valMidK}{16}
\newcommand{\valBelowN}{45}
\newcommand{\valBelowK}{37}
\newcommand{\valLongN}{24}
\newcommand{\valLongK}{8}
\newcommand{\valLongLonger}{7}
\newcommand{\valLongDisagree}{16}
\newcommand{\valNhzUnmatched}{5}
\newcommand{\valHzUnmatchedNames}{HD~89839, HD~95544, HD~132406, HD~169830, HD~221420}
\newcommand{\valNgaia}{22}
\newcommand{\valSignPone}{0.04}
\newcommand{\valWilcoxP}{0.04}

\newcommand{\TopNewSig}{4.1}
\newcommand{\minEIRPname}{GJ~876}
\newcommand{\minEIRPtier}{D}

\newcommand{\tcolMax}{7830}

\newcommand{\NohzNoCorr}{434}
\newcommand{\NohzNoExt}{403}
\newcommand{\corrOmTp}{0.998}
\newcommand{\altNtested}{114}
\newcommand{\altNwithinOne}{107}
\newcommand{\altNwithinTwo}{111}
\newcommand{\altNefixed}{3}
\newcommand{\altRhoMin}{0.92}
\newcommand{\medAbsCorr}{0.16}

\newcommand{\maxCorrVal}{0.43}
\newcommand{\pctInCube}{99}
\newcommand{\medAzero}{0.019}

\newcommand{\maxAzero}{1.77}
\newcommand{\medAzeroFar}{0.06}
\newcommand{\medAG}{0.016}
\newcommand{\medAgGsp}{0.08}
\newcommand{\medDlogLext}{0.006}
\newcommand{\NextOnly}{40}
\newcommand{\maxAGhz}{1.48}
\newcommand{\pctExtOnlyC}{82}
\newcommand{\NrvcHZ}{26}
\newcommand{\NrvcStay}{23}

\newcommand{\NrvcLeaveW}{three}
\newcommand{\rvcLeaveNames}{HD~89839, HD~95544, HD~221420}
\newcommand{\rvcMedRatio}{1.01}
\newcommand{\rvcLeaveRmin}{1.3}
\newcommand{\rvcLeaveRmax}{5.7}
\newcommand{\rvcLeavePmin}{2{,}092}
\newcommand{\rvcLeavePmax}{9{,}974}
\newcommand{\rvcMaxName}{HD~221420}
\newcommand{\rvcMaxMass}{16}
\newcommand{\rvcDeMed}{+0.11}
\newcommand{\rvcDeN}{17}
\newcommand{\rvcDeTot}{23}
\newcommand{\rvcDeP}{0.03}
\newcommand{\pctSbiasRvc}{6}
\newcommand{\NarchHZ}{12}
\newcommand{\NarchCons}{4}
\newcommand{\NarchIncons}{3}
\newcommand{\NarchUnc}{3}
\newcommand{\NarchMulti}{2}
\newcommand{\NarchTestable}{7}

\newcommand{\NarchAll}{13}

\newcommand{\archFewNames}{HD~13871}
\newcommand{\archFewNRV}{2}

\newcommand{\archMedRV}{55}
\newcommand{\archMedSpan}{15}

\newcommand{\NhnObs}{36}
\newcommand{\NhnCand}{35}
\newcommand{\NhnVal}{19}

\newcommand{\NhnHZ}{6}
\newcommand{\NhnHZW}{Six}
\newcommand{\hnNames}{00390, 00530, 00681, 00706, 02264, 03055}

\newcommand{\hnHZabPhrase}{all in tiers A or B}

\newcommand{\hnLowPpl}{Gaia-ASOI-00706 ($p_{\rm planet}=0.62$)}
\newcommand{\NruweNull}{359}
\newcommand{\NwideHosts}{87}
\newcommand{\NwideClose}{30}

\newcommand{\wideMinAU}{49}
\newcommand{\NwideHostsAB}{44}

\newcommand{\NaccFlagW}{five}

\newcommand{\accLongNames}{Gaia-ASOI-07122, Gaia-ASOI-07220}
\newcommand{\NaccLongW}{two}
\newcommand{\accMaxSep}{123}

\newcommand{\NaccInGammaW}{one}
\newcommand{\gamNoAcc}{2.0}
\newcommand{\wideOneSixtyDv}{1.1}
\newcommand{\wideOneSixtySep}{66}
\newcommand{\wideOneSixtyAU}{1{,}190}
\newcommand{\wideOneSixtyPlxHost}{55.2}
\newcommand{\wideOneSixtyPlxComp}{55.6}
\newcommand{\wideOneSixtyRVhost}{11.6}
\newcommand{\wideOneSixtyRVcomp}{9.9}
\newcommand{\wideOneSixtyDvThree}{1.4}
\newcommand{\sumPexo}{271}
\newcommand{\NpexoHz}{386}
\newcommand{\NmupHighAB}{123}
\newcommand{\NmupKnownAB}{181}

\newcommand{\maxTeffHz}{7910}
\newcommand{\bprpBlue}{0.28}
\newcommand{\NpdOnly}{28}
\newcommand{\NpdOnlyHot}{6}
\newcommand{\NBpdLow}{63}

\newcommand{\gamFlat}{1.7}
\newcommand{\gamSteep}{3.3}
\newcommand{\gamNoKnown}{1.4}
\newcommand{\gamNoKnownLo}{1.1}
\newcommand{\gamNoKnownHi}{1.8}
\newcommand{\NgamKnown}{11}
\newcommand{\NgamNoKnown}{23}
\newcommand{\etaCumRatio}{3.0}
\newcommand{\trojRangeLo}{16}
\newcommand{\trojRangeHi}{82}
\newcommand{\trojSdLo}{25}
\newcommand{\trojSdHi}{67}

\newcommand{\trojMeanLo}{34}
\newcommand{\trojMeanHi}{59}
\newcommand{\trojPlowLight}{0.13}
\newcommand{\trojPlowHeavy}{0.05}
\newcommand{\NaccSol}{36}
\newcommand{\NaccSolAB}{17}
\newcommand{\hnRVmin}{2}
\newcommand{\hnRVmax}{5}
\newcommand{\NrvNewAB}{172}
\newcommand{\NrvEasy}{164}
\newcommand{\medKnewAB}{151}
\newcommand{\NrvPhase}{43}
\newcommand{\NrvsExclNom}{126}
\newcommand{\injFalseExcl}{9}
\newcommand{\injNgt}{39}
\newcommand{\medKeightyExcl}{1.4}
\newcommand{\NrvsVarExcl}{three}
\newcommand{\rvsVarExclNames}{02136, 05884, 02837}
\newcommand{\NrvsBlend}{one}
\newcommand{\NrvsHz}{438}
\newcommand{\NrvsExcl}{87}

\newcommand{\NrvsExclA}{10}
\newcommand{\NrvsNA}{24}
\newcommand{\NrvsVarA}{0}
\newcommand{\pctRvsExclA}{42}
\newcommand{\NrvsExclB}{55}
\newcommand{\NrvsNB}{166}
\newcommand{\NrvsVarB}{13}
\newcommand{\pctRvsExclB}{33}
\newcommand{\NrvsExclC}{20}
\newcommand{\NrvsNC}{241}
\newcommand{\NrvsVarC}{29}
\newcommand{\pctRvsExclC}{8}
\newcommand{\NrvsExclD}{2}
\newcommand{\NrvsND}{7}

\newcommand{\NrvsVar}{42}

\newcommand{\NrvsKnown}{20}

\newcommand{\NrvsCtl}{213}

\newcommand{\NrvsCtlCons}{212}
\newcommand{\medCtlMass}{240}

\newcommand{\NrvsBlowPdExcl}{23}
\newcommand{\NknownPd}{20}
\newcommand{\NknownPdLow}{11}

\newcommand{\KoneSixty}{117}
\newcommand{\NrefitHz}{133}
\newcommand{\NrefitAB}{27}

\newcommand{\NrefitVal}{12}
\newcommand{\NrefitValIn}{8}

\newcommand{\refitJit}{0.022}

\newcommand{\NrefitOpen}{77}
\newcommand{\NrefitDrFour}{131}
\newcommand{\NrefitDrOne}{115}
\newcommand{\refitPloRatio}{0.91}
\newcommand{\NrefitValAbove}{12}
\newcommand{\NrefitValLonger}{7}

\newcommand{\refitSumLo}{55}
\newcommand{\refitSumHi}{59}

\newcommand{\NawFlag}{159}
\newcommand{\NawFlagAB}{71}

\newcommand{\NawExp}{164}
\newcommand{\NawKnown}{20}
\newcommand{\NawKnownFlag}{6}
\newcommand{\pctAwCover}{37}
\newcommand{\NawStrong}{22}

\newcommand{\NawStrongExp}{25}

\newcommand{\wideChancePhrase}{no chance alignment within 20{,}000\,au}
\newcommand{\wideFar}{4}
\newcommand{\wideFarOnly}{3}
\newcommand{\wideFarNames}{03565, 05891, 06683}
\newcommand{\wideSenseN}{42}
\newcommand{\wideSenseSame}{30}
\newcommand{\wideSenseP}{0.008}
\newcommand{\wideZlkN}{87}
\newcommand{\wideZlkAge}{59}
\newcommand{\wideZlkGR}{24}
\newcommand{\wideZlkMed}{1.1}
\newcommand{\NbrightNb}{3}
\newcommand{\brightNbNames}{00996, 03857, 07038}
\newcommand{\nbNineSep}{8.7}
\newcommand{\nbNineAU}{924}
\newcommand{\nbNineRuwe}{10.8}

\newcommand{\NwideBpdLow}{13}
\newcommand{\NecZeroAltPhrase}{all of them}
\newcommand{\NmultisurvPhrase}{1 remains}
\newcommand{\NwideTwoAsWcap}{Six}
\newcommand{\hnValSampleSentence}{All 19 are in our sample.}
\newcommand{\dbicOneSixty}{4.0}
\newcommand{\rankNine}{15}
\newcommand{\rankHot}{52}
\newcommand{\teffHot}{7910}
\newcommand{\mmaxHot}{190}
\newcommand{\nbNineDG}{0.4}
\newcommand{\hdOSMass}{8.3}
\newcommand{\hdOSP}{1272}
\newcommand{\hdOSPlit}{1175}
\newcommand{\NteffHotW}{Twelve}
\newcommand{\NecZeroW}{nine}
\newcommand{\NecNoSigW}{seven}
\newcommand{\NawKnownStrongW}{none}
\newcommand{\sumPohzPpl}{436}
\newcommand{\NpexoKnown}{17}
\newcommand{\sumPexoKnown}{10.4}
\newcommand{\medAcritDomRp}{170}
\newcommand{\mmaxRedLo}{15}
\newcommand{\mmaxRedHi}{30}
\newcommand{\NdbicKnown}{38}
\newcommand{\dbicKnownMed}{5.7}
\newcommand{\NdbicKnownLow}{14}
\newcommand{\dbicHzMed}{7.0}
\newcommand{\NdbicTopLow}{7}
\newcommand{\NgamPexo}{26}
\newcommand{\sumGamPexo}{17}
\newcommand{\NwideB}{35}
\newcommand{\NwideBpdLowExcl}{4}
\newcommand{\pctWideHosts}{20}
\newcommand{\NmoonDistSets}{four}
\newcommand{\NmoonDistRuns}{80}
\newcommand{\NmoonDistSame}{80}
\newcommand{\moonMaxE}{0.59}
\newcommand{\moonMaxName}{Gaia-ASOI-00160}
\newcommand{\moonRatioLoLe}{1.03}
\newcommand{\moonRatioHiLe}{1.23}
\newcommand{\NtrojPhaseLo}{80}
\newcommand{\NtrojPhaseHi}{81}
\newcommand{\NrefitStayNoMass}{58}
\newcommand{\NrefitDRcount}{122}
\newcommand{\NohzRefit}{363}
\newcommand{\NABrefit}{183}
\newcommand{\NrefitDrop}{77}
\newcommand{\NrefitDropC}{70}
\newcommand{\moonMinRatio}{1.05}
\newcommand{\moonMinRatioLo}{0.99}
\newcommand{\moonMinRatioHi}{1.25}
\newcommand{\moonRhoDomFixed}{$-$0.69}
\newcommand{\moonDomFixed}{0.88}
\newcommand{\NdbicHz}{210}
\newcommand{\trojWideLo}{6}
\newcommand{\trojWideHi}{100}
\newcommand{\trojGridMeanLo}{$-$0.10}
\newcommand{\trojGridSdLo}{0.10}
\newcommand{\NrefitStayABPhrase}{20}
\newcommand{\NrefitStayPhrase}{56--57}
\newcommand{\pexoOneSixty}{1.0}
\newcommand{\mupOneSixty}{4.5}
\newcommand{\NplAll}{2,601}

%% file: table_selection.tex
\begin{deluxetable}{lr}
\tablecaption{Construction of the habitable-zone sample.\label{tab:selection}}
\tablewidth{\columnwidth}
\tablehead{\colhead{Selection step} & \colhead{Number}}
\startdata
Entries in \texttt{gaia\_exoplanet\_candidates} & 9{,}595 \\
Unique sources & 9{,}581 \\
\quad unflagged, with an orbit$^{a}$ & 6{,}958 \\
\quad with a host mass & 6{,}955 \\
\quad with $0.08<M_1<1.6\,M_\odot$ & 6{,}830 \\
\quad with $p_{\rm planet}>0.5$ & 2{,}601 \\
\quad with $p_{\rm OHZ}>0.5$ (HZ sample) & 440 \\
\quad with $p_{\rm CHZ}>0.5$ & 324 \\
\cutinhead{HZ sample by tier}
A (gold sample) & 24 \\
B (strict or $p_{\rm dark}>0.5$) & 166 \\
C (other) & 242 \\
D (flagged) & 8 \\
\enddata
\tablecomments{Each indented row is a subset of the row above. $p_{\rm planet}$, $p_{\rm OHZ}$ and $p_{\rm CHZ}$ are defined in Sections~\ref{sec:mass} and \ref{sec:hz}, and the tiers and $p_{\rm dark}$ in Section~\ref{sec:vetting}. $^{a}$\texttt{Orbital} or \texttt{OrbitalAlternative}
solution with positive $a_0$ and parallax, from the main or supplementary orbit table; entries flagged as rejected,
spurious or binary in the catalog comments are removed.}
\end{deluxetable}

%% file: table_rv.tex
\begin{deluxetable*}{llcrrrrrrrl}
\tablecaption{Archival HARPS velocities compared with the DR4 orbits of HZ candidates.\label{tab:rv}}
\tablewidth{0pt}\tabletypesize{\footnotesize}
\tablehead{\colhead{Name} & \colhead{ASOI} & \colhead{Tier} & \colhead{$N_{\rm RV}$} & \colhead{Span} & \colhead{$P_{\rm DR4}$} & \colhead{$K_{\rm pred}$} &
\colhead{95\% range} & \colhead{$K_{\rm fit}$} & \colhead{$\Delta\chi^2$} & \colhead{Verdict} \\
\colhead{} & \colhead{} & \colhead{} & \colhead{} & \colhead{(yr)} & \colhead{(d)} & \colhead{(m\,s$^{-1}$)} & \colhead{(m\,s$^{-1}$)} & \colhead{(m\,s$^{-1}$)} & \colhead{} & \colhead{}}
\startdata
HD~196050 & 05491 & B & 55 & 17.1 & 1430 & 50 & 23--101 & $48\pm1$ & 1572 & consistent \\
HD~213240 & 06517 & B & 13 & 16.6 & 901 & 85 & 63--115 & $76\pm11$ & 48 & consistent \\
HD~216437 & 05677 & B & 116 & 13.8 & 1383 & 45 & 34--57 & $35\pm1$ & 1329 & consistent \\
HD~222582 & 03110 & B & 55 & 14.3 & 579 & 176 & 121--290 & $175\pm7$ & 567 & consistent \\
HD~89839 & 04637 & C & 98 & 17.0 & 1608 & 46 & 28--140 & $2\pm1$ & 3 & inconsistent \\
HD~221420 & 07640 & C & 90 & 18.2 & 1749 & 66 & 56--84 & $5\pm1$ & 29 & inconsistent \\
HD~224538 & 05848 & B & 25 & 6.0 & 1166 & 125 & 69--181 & $38\pm3$ & 228 & inconsistent \\
HD~20868 & 08218 & B & 51 & 4.8 & 382 & 242 & 0--1246 & $118\pm2$ & 4225 & unconstrained \\
HD~23079 & 04218 & B & 35 & 17.9 & 758 & 34 & 2--85 & $20\pm3$ & 51 & unconstrained \\
HD~221287 & 05938 & B & 32 & 7.0 & 457 & 44 & 4--205 & $80\pm2$ & 1631 & unconstrained \\
GJ~876 & 00073 & D & 270 & 15.7 & 61 & 194 & 145--245 & $96\pm0$ & 47681 & multi-planet \\
HD~169830 & 08215 & B & 86 & 5.3 & 1639 & 68 & 5--142 & $118\pm2$ & 3209 & multi-planet \\
\enddata
\tablecomments{Velocities from the HARPS database of \citet{Trifonov2020} as updated by \citet{Perdelwitz2024}. $K_{\rm pred}$ is the
semi-amplitude implied by the DR4 orbit, with its central 95\% range from the DR4 uncertainties. $K_{\rm fit}$ is fitted to the velocities
with every other element of the DR4 orbit (period, eccentricity, argument and time of periastron) held fixed, and $\Delta\chi^2$ is its
improvement over a constant velocity. ``Consistent'': $\Delta\chi^2>25$ and $K_{\rm fit}$ lies within the 95\% range of $K_{\rm pred}$; ``inconsistent'': either condition fails; ``unconstrained'': the 95\% range of $K_{\rm pred}$ spans more than a factor of ten; ``multi-planet'': the velocities are dominated by other planets that a single Keplerian does not model.}
\end{deluxetable*}

%% file: table_top.tex
\begin{longrotatetable}
\begin{deluxetable*}{rllrrrcrrrrrrrrrrrrc}
\tablecaption{The twenty highest-ranked tier A and B habitable-zone giant-planet candidates.\label{tab:top}}
\tablewidth{0pt}\tabletypesize{\scriptsize}
\tablehead{\colhead{Rank} & \colhead{ASOI} & \colhead{Name} & \colhead{$d$} & \colhead{$M_1$} & \colhead{$T_{\rm eff}$} &
\colhead{$M_2$} & \colhead{$P$} & \colhead{$e$} & \colhead{$\sigma_e$} & \colhead{$\langle S\rangle$} & \colhead{$p_{\rm OHZ}$} & \colhead{$p_{\rm CHZ}$} & \colhead{$P_{\rm exo}$} & \colhead{$a_0/\sigma_{a_0}$} &
\colhead{$a_{\rm crit}$} & \colhead{$f_{\rm Troj}$} & \colhead{$\theta_m$} & \colhead{$K$} & \colhead{Tier} \\
\colhead{} & \colhead{} & \colhead{} & \colhead{(pc)} & \colhead{($M_\odot$)} & \colhead{(K)} & \colhead{($M_{\rm J}$)} & \colhead{(d)} &
\colhead{} & \colhead{} & \colhead{($S_\oplus$)} & \colhead{} & \colhead{} & \colhead{} & \colhead{} & \colhead{($R_p$)} & \colhead{} & \colhead{(mas)} & \colhead{(m\,s$^{-1}$)} & \colhead{}}
\startdata
1 & 08212 & HD~10697$^{c}$ & 33.1 & 1.06 & 5612 & $6.6_{-0.6}^{+0.6}$ & 1087 & 0.07 & 0.10 & 0.66 & 1.00 & 1.00 & \nodata & 18.3 & 206 & 1.00 & 2.97 & 115 & B \\
2 & 00160 & TYC~4885-1567-1 & 18.1 & 0.89 & 5168 & $3.6_{-0.9}^{+1.0}$ & 485 & 0.59 & 0.23 & 0.39 & 0.99 & 0.87 & 1.00 & 4.1 & 36 & 0.00 & 0.96 & 117 & A \\
3 & 04218 & HD~23079$^{c}$ & 33.5 & 1.02 & 5993 & $3.4_{-0.6}^{+0.6}$ & 758 & 0.22 & 0.33 & 0.53 & 0.99 & 0.98 & 0.87 & 7.5 & 107 & 1.00 & 1.53 & 34 & B \\
4 & 04003 & HD~111998$^{c}$ & 33.3 & 1.36 & 6518 & $5.5_{-0.7}^{+0.9}$ & 801 & 0.35 & 0.24 & 0.99 & 0.99 & 0.87 & 0.93 & 8.1 & 103 & 0.33 & 1.48 & 103 & B \\
5 & 03055 & HIP~107868$^{e}$ & 62.0 & 1.11 & 5946 & $7.9_{-1.2}^{+1.2}$ & 584 & 0.24 & 0.20 & 0.64 & 1.00 & 1.00 & 1.00 & 7.0 & 117 & 0.22 & 0.90 & 124 & B \\
6 & 06517 & HD~213240$^{c}$ & 41.2 & 1.20 & 5871 & $5.1_{-0.4}^{+0.5}$ & 901 & 0.43 & 0.14 & 0.78 & 1.00 & 0.99 & 0.51 & 14.5 & 94 & 0.11 & 1.09 & 85 & B \\
7 & 06143 & HIP~116063 & 30.3 & 1.06 & 5878 & $1.9_{-0.2}^{+0.3}$ & 848 & 0.09 & 0.18 & 0.35 & 0.86 & 0.41 & 1.00 & 8.0 & 112 & 1.00 & 1.77 & 24 & B \\
8 & 03110 & HD~222582$^{c}$ & 42.1 & 1.01 & 5812 & $7.2_{-1.1}^{+1.2}$ & 579 & 0.48 & 0.18 & 0.78 & 0.99 & 0.94 & 0.73 & 7.6 & 70 & 0.00 & 0.80 & 175 & B \\
9 & 00710 & \nodata$^{f}$ & 62.4 & 0.70 & 4501 & $11.9_{-1.1}^{+1.1}$ & 136 & 0.16 & 0.12 & 0.59 & 0.83 & 0.83 & 1.00 & 11.0 & 56 & 0.11 & 0.43 & 231 & B \\
10 & 02136$^{i}$ & HIP~65921 & 64.9 & 1.25 & 6552 & $3.2_{-0.5}^{+0.6}$ & 1343 & 0.09 & 0.26 & 0.47 & 0.98 & 0.88 & 0.69 & 7.4 & 182 & 1.00 & 1.34 & 51 & B \\
11 & 05677 & HD~216437$^{c}$ & 26.7 & 1.08 & 5794 & $2.8_{-0.3}^{+0.3}$ & 1383 & 0.42 & 0.12 & 0.41 & 1.00 & 0.92 & 0.49 & 11.4 & 104 & 0.33 & 1.86 & 44 & B \\
12 & 06981$^{a}$$^{g}$ & TYC~3462-2169-1 & 17.8 & 0.46 & 3918 & $2.0_{-0.4}^{+0.4}$ & 77 & 0.05 & 0.35 & 0.46 & 0.99 & 0.99 & 0.81 & 5.3 & 23 & 1.00 & 0.63 & 149 & B \\
13 & 05884$^{i}$ & HIP~41282 & 34.5 & 1.31 & 6768 & $5.9_{-0.8}^{+0.8}$ & 900 & 0.48 & 0.12 & 1.07 & 1.00 & 0.86 & 0.73 & 10.0 & 89 & 0.11 & 1.23 & 97 & B \\
14 & 02819 & TYC~4233-423-1 & 84.0 & 1.21 & 6012 & $9.5_{-1.1}^{+1.1}$ & 1066 & 0.28 & 0.14 & 0.87 & 1.00 & 0.98 & \nodata & 12.8 & 173 & 0.22 & 0.98 & 131 & B \\
15 & 00996$^{b}$$^{g}$$^{h}$ & TYC~9176-1159-1 & 106.2 & 0.98 & 5773 & $4.7_{-0.9}^{+0.9}$ & 533 & 0.00 & \nodata & 0.61 & 1.00 & 1.00 & 1.00 & 5.4 & 126 & 1.00 & 0.57 & 103 & B \\
16 & 04900 & TYC~8144-1945-1 & 101.8 & 1.08 & 6364 & $6.6_{-0.6}^{+0.6}$ & 936 & 0.16 & 0.15 & 0.77 & 1.00 & 1.00 & 0.58 & 10.9 & 167 & 1.00 & 0.78 & 103 & B \\
17 & 00653 & TYC~1995-840-1 & 100.2 & 0.96 & 5596 & $10.7_{-1.3}^{+1.3}$ & 563 & 0.21 & 0.13 & 0.43 & 0.95 & 0.94 & 1.00 & 11.0 & 130 & 0.00 & 0.62 & 149 & A \\
18 & 00537 & TYC~6472-271-1 & 123.7 & 0.90 & 5600 & $8.2_{-1.2}^{+1.3}$ & 498 & 0.31 & 0.16 & 0.75 & 1.00 & 0.99 & 0.49 & 9.0 & 95 & 0.00 & 0.37 & 116 & A \\
19 & 02364 & HIP~71825 & 83.0 & 1.11 & 5966 & $3.3_{-0.6}^{+0.7}$ & 1236 & 0.23 & 0.28 & 0.56 & 0.99 & 0.99 & 0.58 & 6.4 & 144 & 1.00 & 0.83 & 59 & B \\
20 & 06895 & HIP~98414 & 98.2 & 1.18 & 6254 & $3.6_{-0.7}^{+0.8}$ & 798 & 0.16 & 0.25 & 0.73 & 1.00 & 0.99 & 0.75 & 6.1 & 122 & 1.00 & 0.60 & 58 & B \\
\enddata
\tablecomments{ASOI is the \textit{Gaia} DR4 candidate number (Gaia-ASOI-NNNNN). Names are the known-system designation from the DR4
catalog or, otherwise, the Hipparcos or Tycho-2 counterpart from the \textit{Gaia} DR3 best-neighbor tables. $M_2$ is the median and
16th--84th percentile range of the Monte Carlo companion mass. $p_{\rm OHZ}$ and $p_{\rm CHZ}$ are the probabilities of lying in the
optimistic and conservative habitable zones, $P_{\rm exo}$ the DPAC exoplanet probability and $a_0/\sigma_{a_0}$ the significance of the orbit. $a_{\rm crit}$ is the prograde satellite stability limit, $f_{\rm Troj}$ the fraction
of $L_4$/$L_5$ test particles that remain co-orbital for $10^4$ orbits, $\theta_m$ the angular size of $a_{\rm crit}$, and $K$ the stellar RV semi-amplitude implied
by the DR4 orbit. $^{a}$Period within 10\% of one year or within 2\% of a scanning-law frequency (Section~\ref{sec:vetting}).
$^{b}$DR4 eccentricity not fitted (exactly zero, or without an uncertainty). $^{c}$Planet known before DR4. $^{e}$HARPS-N velocities compatible with the DR4 orbit (``validated'' by \citealt{Sozzetti2026}, pending full confirmation). $^{f}$No Hipparcos, Tycho-2 or literature name; \textit{Gaia} DR3 5615136068376297344.
$^{g}$In tier B only through $p_{\rm dark}>0.5$, not in the DPAC strict sample.
$^{h}$A star brighter than the host within 10\arcsec\ (Section~\ref{sec:vetting}).
$^{i}$RVS velocities variable ($p<10^{-3}$ of constancy; Section~\ref{sec:rvcheck}).
Ranks are within tiers A and B; the machine-readable table ranks all tiers.}
\end{deluxetable*}
\end{longrotatetable}

%% file: table_rvplan.tex
\begin{deluxetable*}{rlrrrrlllll}
\tablecaption{Radial-velocity follow-up of the fifteen highest-ranked new tier A and B candidates.\label{tab:rvplan}}
\tablewidth{0pt}\tabletypesize{\footnotesize}
\tablehead{\colhead{Rank} & \colhead{ASOI} & \colhead{$G$} & \colhead{Dec} & \colhead{$P$} & \colhead{$K$} & \colhead{Opp.} & \colhead{Site} &
\colhead{RV extremum 1} & \colhead{RV extremum 2} & \colhead{$\sigma_\phi$} \\
\colhead{} & \colhead{} & \colhead{(mag)} & \colhead{(deg)} & \colhead{(d)} & \colhead{(m\,s$^{-1}$)} & \colhead{} & \colhead{} & \colhead{} & \colhead{} & \colhead{(d)}}
\startdata
2 & 00160 & 7.0 & $-$3 & 485 & 117 & Feb & N,S & 2027 Jan 20 & 2028 Mar 07 & 77 \\
5 & 03055 & 8.4 & +8 & 584 & 124 & Aug & N,S & 2027 Apr 09 & 2028 Apr 20 & 73 \\
7 & 06143 & 7.0 & $-$69 & 848 & 24 & Sep & S & 2027 Aug 07 & 2028 Nov 08 & 110 \\
9 & 00710 & 11.2 & $-$24 & 136 & 231 & Jan & N,S & 2027 Feb 13 & 2027 Apr 10 & 7 \\
10 & 02136$^{a}$ & 7.5 & +24 & 1343 & 51 & Apr & N,S & 2028 Sep 13 & 2030 May 03 & 190 \\
12 & 06981 & 10.2 & +49 & 77 & 149 & Apr & N & 2027 Feb 03 & 2027 Mar 11 & 11 \\
13 & 05884$^{a}$ & 5.9 & $-$21 & 900 & 97 & Jan & N,S & 2027 Jan 22 & 2027 Jul 31 & 52 \\
14 & 02819 & 7.8 & +62 & 1066 & 131 & Jul & N & 2027 Oct 12 & 2029 Jun 02 & 72 \\
15 & 00996 & 9.8 & $-$75 & 533 & 103 & Dec & S & 2027 Jul 15 & 2028 Apr 07 & 87 \\
16 & 04900 & 8.6 & $-$50 & 936 & 103 & Jan & S & 2028 Jun 01 & 2029 Jun 22 & 74 \\
17 & 00653 & 10.0 & +29 & 563 & 149 & Apr & N,S & 2027 Sep 18 & 2028 Jul 13 & 46 \\
18 & 00537 & 10.2 & $-$28 & 498 & 116 & Dec & N,S & 2027 Apr 23 & 2028 Feb 02 & 50 \\
19 & 02364 & 8.1 & +44 & 1236 & 59 & Apr & N & 2027 Dec 11 & 2029 Feb 23 & 178 \\
20 & 06895 & 8.8 & $-$71 & 798 & 58 & Jul & S & 2027 Dec 11 & 2028 Oct 26 & 141 \\
22 & 00390 & 9.6 & +5 & 639 & 173 & Jun & N,S & 2027 Nov 17 & 2028 Apr 19 & 55 \\
\enddata
\tablecomments{Rank is within tiers A and B, as in Table~\ref{tab:top}. $K$ is the semi-amplitude predicted from the DR4 orbit for a dark companion. Opp.\ is the month in which the host is opposite the Sun, and Site gives whether it rises above airmass 2 at a northern (N, La Palma) or southern (S, La Silla) site. The two RV extrema are the first maximum and minimum of the predicted curve after 2027 January 1; astrometry does not fix the sign of the curve, so either may be the maximum. $\sigma_\phi$ is the timing uncertainty in mid-2027 from the DR4 period error, a lower bound because the DR4 period errors are underestimated at long periods (Section~\ref{sec:epoch}). A stellar companion would instead give an amplitude of about 1\,km\,s$^{-1}$ or more, or a second set of lines. $^{a}$RVS velocities variable (Section~\ref{sec:rvcheck}). The full list is in the repository (\texttt{results/rv\_plan.csv}).}
\end{deluxetable*}

%% file: table_sens.tex
\begin{deluxetable*}{lrrrrrrr}
\tablecaption{Sensitivity of the main counts to the adopted assumptions.\label{tab:sens}}
\tablehead{\colhead{Variant} & \colhead{$N_{\rm OHZ}$} & \colhead{$N_{\rm CHZ}$} & \colhead{$N_{\rm A+B}$} & \colhead{$N_{<100\,{\rm pc}}$} &
\colhead{$N_{\rm whole\,orbit}$} & \colhead{$N_{\rm moon\,window}$} & \colhead{median $e$}}
\startdata
Baseline & 440 & 324 & 190 & 90 & 80 & 377 & 0.36 \\
\cutinhead{Stellar parameters}
FLAME luminosities and GSP-Phot $T_{\rm eff}$ & 487 & 360 & 222 & 104 & 94 & 428 & 0.36 \\
$L$ raised by 0.1\,dex & 570 & 424 & 233 & 104 & 112 & 481 & 0.39 \\
$L$ lowered by 0.1\,dex & 319 & 238 & 146 & 72 & 52 & 280 & 0.36 \\
$L$ raised by 0.025\,dex & 468 & 343 & 194 & 91 & 88 & 399 & 0.37 \\
$L$ lowered by 0.025\,dex & 400 & 296 & 173 & 83 & 70 & 340 & 0.36 \\
No extinction correction & 403 & 298 & 185 & 87 & 72 & 344 & 0.36 \\
Extinction doubled & 470 & 347 & 192 & 90 & 92 & 398 & 0.37 \\
Exclude evolved hosts (FLAME stage $>360$) & 330 & 240 & 155 & 74 & 51 & 276 & 0.37 \\
Orbital elements drawn independently & 434 & 314 & 183 & 86 & 75 & 361 & 0.37 \\
\cutinhead{Orbits and sample definition}
Lucy--Sweeney: $e=0$ if $e<2.45\sigma_e$ & 419 & 318 & 182 & 86 & 303 & 361 & 0.00 \\
Literature $e$ for known planets & 439 & 324 & 190 & 89 & 82 & 377 & 0.36 \\
Empirical periods above 1400\,d & 361 & 247 & 174 & 78 & 63 & 292 & 0.36 \\
Include \texttt{OrbitalPoorlyConstrained} & 440 & 330 & 189 & 91 & 81 & 376 & 0.37 \\
\cutinhead{Moon parameters}
Moon Bond albedo 0.1 & 440 & 324 & 190 & 90 & 80 & 343 & 0.36 \\
Moon Bond albedo 0.5 & 440 & 324 & 190 & 90 & 80 & 406 & 0.36 \\
Runaway limit 270\,W\,m$^{-2}$ & 440 & 324 & 190 & 90 & 80 & 367 & 0.36 \\
Runaway limit 320\,W\,m$^{-2}$ & 440 & 324 & 190 & 90 & 80 & 385 & 0.36 \\
Moon eccentricity $e_m=0.01$ & 440 & 324 & 190 & 90 & 80 & 373 & 0.36 \\
Moon eccentricity $e_m=10^{-4}$ & 440 & 324 & 190 & 90 & 80 & 378 & 0.36 \\
Moon $k_2/Q$ lowered tenfold & 440 & 324 & 190 & 90 & 80 & 378 & 0.36 \\
Moon $k_2/Q$ raised tenfold & 440 & 324 & 190 & 90 & 80 & 375 & 0.36 \\
Moon limit of \citet{Domingos2006} & 440 & 324 & 190 & 90 & 80 & 389 & 0.36 \\
\cutinhead{Monte Carlo noise}
Different random seed & 440 & 328 & 189 & 90 & 77 & 379 & 0.36 \\
\enddata
\tablecomments{$N_{\rm OHZ}$ and $N_{\rm CHZ}$ count candidates with probability $>0.5$ of lying in the optimistic and conservative HZ; $N_{\rm A+B}$ counts the HZ candidates in tiers A and B, and $N_{<100\,{\rm pc}}$ those within 100\,pc. The median $e$ is over the HZ sample.
$N_{\rm whole\,orbit}$ counts planets that stay in the optimistic HZ at pericenter and apocenter; $N_{\rm moon\,window}$ counts
planets with $p_{\rm win}>0.5$, that is, with $a_{\rm crit}>a_{\rm heat}$ (Section~\ref{sec:moons}).}
\end{deluxetable*}

%% file: ms.bbl
\begin{thebibliography}{}
\expandafter\ifx\csname natexlab\endcsname\relax\def\natexlab#1{#1}\fi
\providecommand{\url}[1]{\href{#1}{#1}}
\providecommand{\dodoi}[1]{doi:~\href{http://doi.org/#1}{\nolinkurl{#1}}}
\providecommand{\doeprint}[1]{\href{http://ascl.net/#1}{\nolinkurl{http://ascl.net/#1}}}
\providecommand{\doarXiv}[1]{\href{https://arxiv.org/abs/#1}{\nolinkurl{https://arxiv.org/abs/#1}}}

\bibitem[{Akeson {et~al.}(2013)Akeson, Chen, Ciardi, Crane, Good, Harbut,
  Jackson, Kane, Laity, Leifer, Lynn, McElroy, Papin, Plavchan, Ramirez, Rey,
  von Braun, Wittman, Abajian, Ali, Beichman, Beekley, Berriman, Berukoff,
  Bryden, Chan, Groom, Lau, Payne, Regelson, Saucedo, Schmitz, Stauffer, Wyatt,
  \& Zhang}]{Akeson2013}
Akeson, R.~L., Chen, X., Ciardi, D., {et~al.} 2013, \pasp, 125, 989,
  \dodoi{10.1086/672273}

\bibitem[{{An-Axolotl}(2026)}]{PlanetsOfInterest2026}
{An-Axolotl}. 2026, Planets Of Interest: Gaia + Roman Dataset Analysis,
  \url{https://github.com/An-Axolotl/Planets-Of-Interest}

\bibitem[{Andrae {et~al.}(2018)Andrae, Fouesneau, Creevey, Ordenovic, Mary,
  Burlacu, Chaoul, Jean-Antoine-Piccolo, Kordopatis, Korn, Lebreton, Panem,
  Pichon, Thevenin, Walmsley, \& Bailer-Jones}]{Andrae2018}
Andrae, R., Fouesneau, M., Creevey, O., {et~al.} 2018, \aap, 616, A8,
  \dodoi{10.1051/0004-6361/201732516}

\bibitem[{Andrae {et~al.}(2023)Andrae, Fouesneau, Sordo, Bailer-Jones,
  Dharmawardena, Rybizki, De~Angeli, Lindstr{\o}m, Marshall, Drimmel, Korn,
  Soubiran, Brouillet, Casamiquela, Rix, Abreu~Aramburu, {\'A}lvarez, Bakker,
  Bellas-Velidis, Bijaoui, Brugaletta, Burlacu, Carballo, Chaoul, Chiavassa,
  Contursi, Cooper, Creevey, Dafonte, Dapergolas, de~Laverny, Delchambre,
  Demouchy, Edvardsson, Fr{\'e}mat, Garabato, Garc{\'\i}a-Lario,
  Garc{\'\i}a-Torres, Gavel, Gomez, Gonz{\'a}lez-Santamar{\'\i}a,
  Hatzidimitriou, Heiter, Jean-Antoine~Piccolo, Kontizas, Kordopatis,
  Lanzafame, Lebreton, Licata, Livanou, Lobel, Lorca, Magdaleno~Romeo,
  Manteiga, Marocco, Mary, Nicolas, Ordenovic, Pailler, Palicio,
  Pallas-Quintela, Panem, Pichon, Poggio, Recio-Blanco, Riclet, Robin,
  Santove{\~n}a, Sarro, Schultheis, Segol, Silvelo, Slezak, Smart, S{\"u}veges,
  Th{\'e}venin, Torralba~Elipe, Ulla, Utrilla, Vallenari, van Dillen, Zhao, \&
  Zorec}]{Andrae2023}
Andrae, R., Fouesneau, M., Sordo, R., {et~al.} 2023, \aap, 674, A27,
  \dodoi{10.1051/0004-6361/202243462}

\bibitem[{Arenou {et~al.}(2026)Arenou, Panuzzo, Leclerc, Halbwachs, Faes, Roux,
  Bastian, Gavras, Steidelm{\"u}ller, Klioner, Gerlach, Geyer, Hern{\'a}ndez,
  Ramos-Lerate, Babusiaux, Delisle, Holl, Sahlmann, S{\'e}gransan, Damerdji,
  Bauchet, Cassam-Chena{\"\i}, Teyssier, Barbier, Mohamed, Polidoro, \&
  Pourbaix}]{Arenou2026}
Arenou, F., Panuzzo, P., Leclerc, N., {et~al.} 2026, arXiv e-prints.
\newblock \doarXiv{2612.04623}

\bibitem[{{Astropy Collaboration} {et~al.}(2022){Astropy Collaboration},
  Price-Whelan, Lim, Earl, Starkman, Bradley, Shupe, Patil, Corrales, Brasseur,
  N{\"o}the, Donath, Tollerud, Morris, Ginsburg, Vaher, Weaver, Tocknell,
  Jamieson, van Kerkwijk, Robitaille, Merry, Bachetti, G{\"u}nther, Aldcroft,
  Alvarado-Montes, Archibald, B{\'o}di, Bapat, Barentsen, Baz{\'a}n, Biswas,
  Boquien, Burke, Cara, Cara, Conroy, Conseil, Craig, Cross, Cruz, D'Eugenio,
  Dencheva, Devillepoix, Dietrich, Eigenbrot, Erben, Ferreira, Foreman-Mackey,
  Fox, Freij, Garg, Geda, Glattly, Gondhalekar, Gordon, Grant, Greenfield,
  Groener, Guest, Gurovich, Handberg, Hart, Hatfield-Dodds, Homeier,
  Hosseinzadeh, Jenness, Jones, Joseph, Kalmbach, Karamehmetoglu,
  Ka{\l}uszy{\'n}ski, Kelley, Kern, Kerzendorf, Koch, Kulumani, Lee, Ly, Ma,
  MacBride, Maljaars, Muna, Murphy, Norman, O'Steen, Oman, Pacifici, Pascual,
  Pascual-Granado, Patil, Perren, Pickering, Rastogi, Roulston, Ryan, Rykoff,
  Sabater, Sakurikar, Salgado, Sanghi, Saunders, Savchenko, Schwardt,
  Seifert-Eckert, Shih, Jain, Shukla, Sick, Simpson, Singanamalla, Singer,
  Singhal, Sinha, Sip{\H{o}}cz, Spitler, Stansby, Streicher, {\v{S}}umak,
  Swinbank, Taranu, Tewary, Tremblay, de~Val-Borro, Van~Kooten, Vasovi{\'c},
  Verma, de~Miranda~Cardoso, Williams, Wilson, Winkel, Wood-Vasey, Xue,
  Yoachim, ZHANG, \& Zonca}]{Astropy2022}
{Astropy Collaboration}, Price-Whelan, A.~M., Lim, P.~L., {et~al.} 2022, \apj,
  935, 167, \dodoi{10.3847/1538-4357/ac7c74}

\bibitem[{Barnes \& O'Brien(2002)}]{Barnes2002}
Barnes, J.~W., \& O'Brien, D.~P. 2002, \apj, 575, 1087, \dodoi{10.1086/341477}

\bibitem[{Bashi {et~al.}(2026)Bashi, Mazeh, Faigler, Seabroke, Cropper,
  Dolding, Benson, Smith, Baker, Sartoretti, Panuzzo, Arenou, Blomme, Guerrier,
  Katz, Fr{\'e}mat, Lobel, Haigron, Marchal, Barbier, Babusiaux, Casamiquela,
  Chosson, Hottier, Royer, Snaith, Soubiran, Vanel, Weingrill, Teyssier,
  Brouillet, Caffau, Chemin, Huckle, Halbwachs, \& Leclerc}]{Bashi2026}
Bashi, D., Mazeh, T., Faigler, S., {et~al.} 2026, arXiv e-prints.
\newblock \doarXiv{2612.02782}

\bibitem[{Bowler {et~al.}(2026)Bowler, Petigura, Morgan, Van~Zandt, Xuan,
  Fulton, Biddle, Foley, Franson, Isaacson, Kiman, Yee, \& Zhang}]{Bowler2026}
Bowler, B.~P., Petigura, E.~A., Morgan, M., {et~al.} 2026, arXiv e-prints.
\newblock \doarXiv{2612.20585}

\bibitem[{Brise{\~n}o {et~al.}(2026)Brise{\~n}o, Quarles, \&
  Rosario-Franco}]{Briseno2026}
Brise{\~n}o, A., Quarles, B., \& Rosario-Franco, M. 2026, arXiv e-prints.
\newblock \doarXiv{2607.14323}

\bibitem[{Canup \& Ward(2006)}]{Canup2006}
Canup, R.~M., \& Ward, W.~R. 2006, \nat, 441, 834, \dodoi{10.1038/nature04860}

\bibitem[{Chachan {et~al.}(2026)Chachan, Blunt, \& Fortney}]{Chachan2026b}
Chachan, Y., Blunt, S., \& Fortney, J.~J. 2026, arXiv e-prints.
\newblock \doarXiv{2612.33023}

\bibitem[{Chachan \& Fortney(2026)}]{Chachan2026a}
Chachan, Y., \& Fortney, J.~J. 2026, arXiv e-prints.
\newblock \doarXiv{2611.40732}

\bibitem[{Chen \& Kipping(2017)}]{Chen2017}
Chen, J., \& Kipping, D. 2017, \apj, 834, 17,
  \dodoi{10.3847/1538-4357/834/1/17}

\bibitem[{Creevey {et~al.}(2023)Creevey, Sordo, Pailler, Fr{\'e}mat, Heiter,
  Th{\'e}venin, Andrae, Fouesneau, Lobel, Bailer-Jones, Garabato,
  Bellas-Velidis, Brugaletta, Lorca, Ordenovic, Palicio, Sarro, Delchambre,
  Drimmel, Rybizki, Torralba~Elipe, Korn, Recio-Blanco, Schultheis, De~Angeli,
  Montegriffo, Abreu~Aramburu, Accart, {\'A}lvarez, Bakker, Brouillet, Burlacu,
  Carballo, Casamiquela, Chiavassa, Contursi, Cooper, Dafonte, Dapergolas,
  de~Laverny, Dharmawardena, Edvardsson, Le~Fustec, Garc{\'\i}a-Lario,
  Garc{\'\i}a-Torres, Gomez, Gonz{\'a}lez-Santamar{\'\i}a, Hatzidimitriou,
  Jean-Antoine~Piccolo, Kontizas, Kordopatis, Lanzafame, Lebreton, Licata,
  Lindstr{\o}m, Livanou, Magdaleno~Romeo, Manteiga, Marocco, Marshall, Mary,
  Nicolas, Pallas-Quintela, Panem, Pichon, Poggio, Riclet, Robin,
  Santove{\~n}a, Silvelo, Slezak, Smart, Soubiran, S{\"u}veges, Ulla, Utrilla,
  Vallenari, Zhao, Zorec, Barrado, Bijaoui, Bouret, Blomme, Brott, Cassisi,
  Kochukhov, Martayan, Shulyak, \& Silvester}]{Creevey2023}
Creevey, O.~L., Sordo, R., Pailler, F., {et~al.} 2023, \aap, 674, A26,
  \dodoi{10.1051/0004-6361/202243688}

\bibitem[{Creevey {et~al.}(2026)Creevey, Andrae, Baudeau, Bellas-Velidis,
  Delchambre, Drimmel, Fouesneau, Fr{\'e}mat, Garabato, Hatzidimitriou, Heiter,
  Jamal, Lanzafame, Licata, Ordenovic, Oreshina-Slezak, Pailler, Palicio,
  Pallas-Quintela, Recio-Blanco, Robin, Sarro, Sordo, Zhao, Abreu~Aramburu,
  {\'A}lvarez, Baig, Bailer-Jones, Bakker, Barbier, Bland-Hawthorn, Bratsolis,
  Brouillet, Carballo, Casamiquela, Chiavassa, Cooper, Cristi-Cambiaso,
  Dafonte, de~Laverny, Denis, Dharmawardena, Di~Giacomo, Dirk,
  Garc{\'\i}a-Lario, Gomez, Kordopatis, Korn, Lebreton, Livanou, Lobel, Lorca,
  Manteiga, Marcellino, Marshall, M{\'e}sz{\'a}ros, Nardetto, Navarrete,
  P{\'e}rez-Couto, Pichon, Poggio, Santove{\~n}a, Schultheis, Silvelo, Smart,
  Soubiran, Spitoni, Tepper-Garc{\'\i}a, Th{\'e}venin, Torralba~Elipe, Trentin,
  Ulla, Utrilla, Vallenari, \& Zorec}]{Creevey2026}
Creevey, O.~L., Andrae, R., Baudeau, N., {et~al.} 2026, arXiv e-prints.
\newblock \doarXiv{2612.04802}

\bibitem[{Croft(2026)}]{Croft2026}
Croft, S. 2026, arXiv e-prints.
\newblock \doarXiv{2611.31943}

\bibitem[{Cumming {et~al.}(2008)Cumming, Butler, Marcy, Vogt, Wright, \&
  Fischer}]{Cumming2008}
Cumming, A., Butler, R.~P., Marcy, G.~W., {et~al.} 2008, \pasp, 120, 531,
  \dodoi{10.1086/588487}

\bibitem[{Cuntz {et~al.}(2013)Cuntz, Quarles, Eberle, \& Shukayr}]{Cuntz2013}
Cuntz, M., Quarles, B., Eberle, J., \& Shukayr, A. 2013, PASA, 30, e033,
  \dodoi{10.1017/pas.2013.011}

\bibitem[{Danby(1964)}]{Danby1964}
Danby, J.~M.~A. 1964, \aj, 69, 165, \dodoi{10.1086/109254}

\bibitem[{Dobos {et~al.}(2022)Dobos, Haris, Kamp, \& van~der Tak}]{Dobos2022}
Dobos, V., Haris, A., Kamp, I.~E.~E., \& van~der Tak, F.~F.~S. 2022, \mnras,
  513, 5290, \dodoi{10.1093/mnras/stac1180}

\bibitem[{Dobos {et~al.}(2017)Dobos, Heller, \& Turner}]{Dobos2017}
Dobos, V., Heller, R., \& Turner, E.~L. 2017, \aap, 601, A91,
  \dodoi{10.1051/0004-6361/201730541}

\bibitem[{Domingos {et~al.}(2006)Domingos, Winter, \& Yokoyama}]{Domingos2006}
Domingos, R.~C., Winter, O.~C., \& Yokoyama, T. 2006, \mnras, 373, 1227,
  \dodoi{10.1111/j.1365-2966.2006.11104.x}

\bibitem[{Dubey {et~al.}(2026)Dubey, Molaverdikhani, Ercolano, \&
  Gr{\"u}bel}]{Dubey2026}
Dubey, D., Molaverdikhani, K., Ercolano, B., \& Gr{\"u}bel, F. 2026, arXiv
  e-prints.
\newblock \doarXiv{2612.28484}

\bibitem[{Dvorak {et~al.}(2004)Dvorak, Pilat-Lohinger, Schwarz, \&
  Freistetter}]{Dvorak2004}
Dvorak, R., Pilat-Lohinger, E., Schwarz, R., \& Freistetter, F. 2004, \aap,
  426, L37, \dodoi{10.1051/0004-6361:200400075}

\bibitem[{Eberle {et~al.}(2011)Eberle, Cuntz, Quarles, \&
  Musielak}]{Eberle2011}
Eberle, J., Cuntz, M., Quarles, B., \& Musielak, Z.~E. 2011, International
  Journal of Astrobiology, 10, 325, \dodoi{10.1017/S1473550411000176}

\bibitem[{Edenhofer {et~al.}(2024)Edenhofer, Zucker, Frank, Saydjari, Speagle,
  Finkbeiner, \& En{\ss}lin}]{Edenhofer2024}
Edenhofer, G., Zucker, C., Frank, P., {et~al.} 2024, \aap, 685, A82,
  \dodoi{10.1051/0004-6361/202347628}

\bibitem[{El-Badry {et~al.}(2021)El-Badry, Rix, \& Heintz}]{ElBadry2021}
El-Badry, K., Rix, H.-W., \& Heintz, T.~M. 2021, \mnras, 506, 2269,
  \dodoi{10.1093/mnras/stab323}

\bibitem[{El-Badry {et~al.}(2026)El-Badry, Rix, Lam, Yamaguchi, Shariat,
  Betancourt, Burdge, Gull, Lu, Mahy, Mazeh, Mo, M{\"u}ller-Horn, Nagarajan,
  Pennell, Rowan, Shahaf, \& Stoop}]{ElBadry2026}
El-Badry, K., Rix, H.-W., Lam, C.~Y., {et~al.} 2026, arXiv e-prints.
\newblock \doarXiv{2612.30798}

\bibitem[{Enriquez {et~al.}(2017)Enriquez, Siemion, Foster, Gajjar, Hellbourg,
  Hickish, Isaacson, Price, Croft, DeBoer, Lebofsky, MacMahon, \&
  Werthimer}]{Enriquez2017}
Enriquez, J.~E., Siemion, A., Foster, G., {et~al.} 2017, \apj, 849, 104,
  \dodoi{10.3847/1538-4357/aa8d1b}

\bibitem[{Ford \& Gaudi(2006)}]{Ford2006}
Ford, E.~B., \& Gaudi, B.~S. 2006, \apjl, 652, L137, \dodoi{10.1086/510235}

\bibitem[{Fulton {et~al.}(2021)Fulton, Rosenthal, Hirsch, Isaacson, Howard,
  Dedrick, Sherstyuk, Blunt, Petigura, Knutson, Behmard, Chontos, Crepp,
  Crossfield, Dalba, Fischer, Henry, Kane, Kosiarek, Marcy, Rubenzahl, Weiss,
  \& Wright}]{Fulton2021}
Fulton, B.~J., Rosenthal, L.~J., Hirsch, L.~A., {et~al.} 2021, \apjs, 255, 14,
  \dodoi{10.3847/1538-4365/abfcc1}

\bibitem[{{Gaia Collaboration} {et~al.}(2026{\natexlab{a}}){Gaia
  Collaboration}, Kervella, Panuzzo, Arenou, Lindegren,
  {et~al.}}]{Kervella2026}
{Gaia Collaboration}, Kervella, P., Panuzzo, P., {et~al.} 2026{\natexlab{a}},
  arXiv e-prints.
\newblock \doarXiv{2612.03619}

\bibitem[{{Gaia Collaboration} {et~al.}(2016){Gaia Collaboration}, Prusti,
  de~Bruijne, {et~al.}}]{Gaia2016}
{Gaia Collaboration}, Prusti, T., de~Bruijne, J.~H.~J., {et~al.} 2016, \aap,
  595, A1, \dodoi{10.1051/0004-6361/201629272}

\bibitem[{{Gaia Collaboration} {et~al.}(2018){Gaia Collaboration}, Babusiaux,
  van Leeuwen, Barstow, Jordi, Vallenari, Bossini, Bressan, Cantat-Gaudin, van
  Leeuwen, Brown, Prusti, de~Bruijne, Bailer-Jones, Biermann, Evans, Eyer,
  Jansen, Klioner, Lammers, Lindegren, Luri, Mignard, Panem, Pourbaix, Randich,
  Sartoretti, Siddiqui, Soubiran, Walton, Arenou, Bastian, Cropper, Drimmel,
  Katz, Lattanzi, Bakker, Cacciari, Casta{\~n}eda, Chaoul, Cheek, DeAngeli,
  Fabricius, Guerra, Holl, Masana, Messineo, Mowlavi, Nienartowicz, Panuzzo,
  Portell, Riello, Seabroke, Tanga, Th{\'e}venin, Gracia-Abril, Comoretto,
  Garcia-Reinaldos, Teyssier, Altmann, Andrae, Audard, Bellas-Velidis, Benson,
  Berthier, Blomme, Burgess, Busso, Carry, Cellino, Clementini, Clotet,
  Creevey, Davidson, DeRidder, Delchambre, Dell'Oro, Ducourant,
  Fern{\'a}ndez-Hern{\'a}ndez, Fouesneau, Fr{\'e}mat, Galluccio,
  Garc{\'\i}a-Torres, Gonz{\'a}lez-N{\'u}{\~n}ez, Gonz{\'a}lez-Vidal, Gosset,
  Guy, Halbwachs, Hambly, Harrison, Hern{\'a}ndez, Hestroffer, Hodgkin, Hutton,
  Jasniewicz, Jean-Antoine-Piccolo, Jordan, Korn, Krone-Martins, Lanzafame,
  Lebzelter, L{\"o}ffler, Manteiga, Marrese, Mart{\'\i}n-Fleitas, Moitinho,
  Mora, Muinonen, Osinde, Pancino, Pauwels, Petit, Recio-Blanco, Richards,
  Rimoldini, Robin, Sarro, Siopis, Smith, Sozzetti, S{\"u}veges, Torra,
  vanReeven, Abbas, Abreu~Aramburu, Accart, Aerts, Altavilla, {\'A}lvarez,
  Alvarez, Alves, Anderson, Andrei, Anglada~Varela, Antiche, Antoja, Arcay,
  Astraatmadja, Bach, Baker, Balaguer-N{\'u}{\~n}ez, Balm, Barache, Barata,
  Barbato, Barblan, Barklem, Barrado, Barros, Bartholom{\'e}~Mu{\~n}oz,
  Bassilana, Becciani, Bellazzini, Berihuete, Bertone, Bianchi, Bienaym{\'e},
  Blanco-Cuaresma, Boch, Boeche, Bombrun, Borrachero, Bouquillon, Bourda,
  Bragaglia, Bramante, Breddels, Brouillet, Br{\"u}semeister, Brugaletta,
  Bucciarelli, Burlacu, Busonero, Butkevich, Buzzi, Caffau, Cancelliere,
  Cannizzaro, Carballo, Carlucci, Carrasco, Casamiquela, Castellani,
  Castro-Ginard, Charlot, Chemin, Chiavassa, Cocozza, Costigan, Cowell, Crifo,
  Crosta, Crowley, Cuypers, Dafonte, Damerdji, Dapergolas, David, David,
  deLaverny, DeLuise, DeMarch, deMartino, deSouza, deTorres, Debosscher,
  delPozo, Delbo, Delgado, Delgado, Diakite, Diener, Distefano, Dolding,
  Drazinos, Dur{\'a}n, Edvardsson, Enke, Eriksson, Esquej, Eynard~Bontemps,
  Fabre, Fabrizio, Faigler, Falc{\~a}o, Farr{\`a}s~Casas, Federici, Fedorets,
  Fernique, Figueras, Filippi, Findeisen, Fonti, Fraile, Fraser, Fr{\'e}zouls,
  Gai, Galleti, Garabato, Garc{\'\i}a-Sedano, Garofalo, Garralda, Gavel,
  Gavras, Gerssen, Geyer, Giacobbe, Gilmore, Girona, Giuffrida, Glass, Gomes,
  Granvik, Gueguen, Guerrier, Guiraud, Guti{\'e}rrez-S{\'a}nchez, Haigron,
  Hatzidimitriou, Hauser, Haywood, Heiter, Helmi, Heu, Hilger, Hobbs, Hofmann,
  Holland, Huckle, Hypki, Icardi, Jan{\ss}en, JevardatdeFombelle, Jonker,
  Juh{\'a}sz, Julbe, Karampelas, Kewley, Klar, Kochoska, Kohley, Kolenberg,
  Kontizas, Kontizas, Koposov, Kordopatis, Kostrzewa-Rutkowska, Koubsky,
  Lambert, Lanza, Lasne, Lavigne, LeFustec, LePoncin-Lafitte, Lebreton, Leccia,
  Leclerc, Lecoeur-Taibi, Lenhardt, Leroux, Liao, Licata, Lindstr{\o}m, Lister,
  Livanou, Lobel, L{\'o}pez, Managau, Mann, Mantelet, Marchal, Marchant,
  Marconi, Marinoni, Marschalk{\'o}, Marshall, Martino, Marton, Mary, Massari,
  Matijevi{\v{c}}, Mazeh, McMillan, Messina, Michalik, Millar, Molina,
  Molinaro, Moln{\'a}r, Montegriffo, Mor, Morbidelli, Morel, Morris, Mulone,
  Muraveva, Musella, Nelemans, Nicastro, Noval, O'Mullane, Ord{\'e}novic,
  Ord{\'o}{\~n}ez-Blanco, Osborne, Pagani, Pagano, Pailler, Palacin, Palaversa,
  Panahi, Pawlak, Piersimoni, Pineau, Plachy, Plum, Poggio, Poujoulet,
  Pr{\v{s}}a, Pulone, Racero, Ragaini, Rambaux, Ramos-Lerate, Regibo,
  Reyl{\'e}, Riclet, Ripepi, Riva, Rivard, Rixon, Roegiers, Roelens,
  Romero-G{\'o}mez, Rowell, Royer, Ruiz-Dern, Sadowski,
  Sagrist{\`a}~Sell{\'e}s, Sahlmann, Salgado, Salguero, Sanna, Santana-Ros,
  Sarasso, Savietto, Schultheis, Sciacca, Segol, Segovia, S{\'e}gransan, Shih,
  Siltala, Silva, Smart, Smith, Solano, Solitro, Sordo, SoriaNieto, Souchay,
  Spagna, Spoto, Stampa, Steele, Steidelm{\"u}ller, Stephenson, Stoev, Suess,
  Surdej, Szabados, Szegedi-Elek, Tapiador, Taris, Tauran, Taylor, Teixeira,
  Terrett, Teyssandier, Thuillot, Titarenko, TorraClotet, Turon, Ulla, Utrilla,
  Uzzi, Vaillant, Valentini, Valette, vanElteren, Van~Hemelryck, Vaschetto,
  Vecchiato, Veljanoski, Viala, Vicente, Vogt, vonEssen, Voss, Votruba,
  Voutsinas, Walmsley, Weiler, Wertz, Wevers, Wyrzykowski, Yoldas,
  {\v{Z}}erjal, Ziaeepour, Zorec, Zschocke, Zucker, Zurbach, \&
  Zwitter}]{Babusiaux2018}
{Gaia Collaboration}, Babusiaux, C., van Leeuwen, F., {et~al.} 2018, \aap, 616,
  A10, \dodoi{10.1051/0004-6361/201832843}

\bibitem[{{Gaia Collaboration} {et~al.}(2026{\natexlab{b}}){Gaia
  Collaboration}, Brown, Vallenari, Sahlmann, de~Bruijne, Prusti, Arenou,
  Babusiaux, Bakker, Barbier, Biermann, Creevey, Ducourant, Evans, Eyer, Jordi,
  Klioner, Lammers, Lindegren, Luri, Mignard, Randich, Sartoretti, Smiljanic,
  Tanga, Teyssier, Walton, Aerts, Bailer-Jones, Bastian, Cropper, Drimmel,
  Hutton, Jansen, Katz, Lattanzi, Nicolas, Soubiran, Th{\'e}venin, van Leeuwen,
  Andrae, Audard, Blomme, Casta{\~n}eda, De~Angeli, Fabricius, Fouesneau,
  Fr{\'e}mat, Galluccio, Guerrier, Heiter, Masana, Messineo, Nienartowicz,
  Pailler, Panuzzo, Roux, Seabroke, Sordo, Gracia-Abril, Mora, Portell,
  Altmann, Benson, Berthier, Burgess, Busonero, Busso, Cacciari, C{\'a}novas,
  Carrasco, Carry, Cellino, Cheek, Clementini, Damerdji, Davidson, de~Teodoro,
  Delchambre, Dell'Oro, Fraile~Garcia, Garabato, Garc{\'\i}a-Lario,
  Garralda~Torres, Gavras, Haigron, Hambly, Harrison, Hatzidimitriou,
  Hern{\'a}ndez, Hestroffer, Hodgkin, Holl, Jamal, {Jevardat de Fombelle},
  Jordan, Krone-Martins, Lanzafame, Lobel, L{\"o}ffler, Lorca, Marchal,
  Marrese, Moitinho, Montegriffo, Muinonen, Nu{\~n}ez~Campos, Oreshina-Slezak,
  Osborne, Pancino, Pauwels, Recio-Blanco, Riello, Robin, Roegiers, Sarro,
  Siopis, Smith, Sozzetti, Utrilla, Weingrill, Zhao, Abbas, {\'A}brah{\'a}m,
  Abreu~Aramburu, Ahmed, Akhmetov, Alessi, Almeida, Altavilla, {\'A}lvarez,
  Anders, Anderson, Anglada~Varela, Antoja, Baig, Baines, Bakaev, Baker,
  Balaguer-N{\'u}{\~n}ez, Balog, Barache, Barbieri, Barstow, Bartolom{\'e},
  Bashi, Bassilana, Baudeau, Becciani, Bellas-Velidis, Bellazzini, Beordo,
  Bernet, Bertolotto, Bertone, Bianchi, Binnenfeld, Bland-Hawthorn, Boch,
  Boeche, Boix~Duran, Bombrun, Bossini, Bouquillon, Bragaglia, Braine,
  Bramante, Breedt, Brouillet, Bucciarelli, Butkevich, Buzzi, Caballero,
  Cabezas, Caffau, Cancelliere, Cantat-Gaudin, Cantero~Mitjans,
  Capilla~Guilarte, Carballo, Carlucci, Carnerero, Casamiquela, Casey,
  Cassam-Chena{\"\i}, Castellani, Castro-Ginard, Cesare, Chamarthi, Charlot,
  Chaudet, Chemin, Chiavassa, Chornay, Chosson, Chritin, Cooper, Cornez,
  Couanon, Cowell, Cristi-Cambiaso, Crosta, Crowley, Cruz~Reyes, Dafonte,
  Dal~Ponte, David, de~Laverny, De~March, De~Ridder, De~Somma, de~Souza,
  de~Torres, del Peloso, Delbo, Delgado, Delisle, Demleitner, Denglos,
  Dharmawardena, Di~Giacomo, Di~Matteo, Diener, Distefano, Dolding, Dolgakov,
  Dsilva, El-Badry, Enke, Escribano, Esquej, Fabrizio, Faes, Faherty, Faigler,
  Fatovi{\'c}, Fedorets, Fernandez~Centeno, Fern{\'a}ndez-Hern{\'a}ndez,
  Fernique, Fienga, Figueras, Filipello, Fouron, Gai, Gaillard, Galinier,
  Garcia-Serrano, Garofalo, Gerlach, Geyer, Giacobbe, Gilmore, Girona,
  Giuffrida, Gomboc, Gomez, Gonz{\'a}lez-N{\'u}{\~n}ez, Gosset, Granvik,
  Gregori~Barrera, Grieger, Guerra, Guti{\'e}rrez-S{\'a}nchez, Halbwachs,
  Harnqvist, Haywood, Helmi, Hidalgo, Hilger, Hobbs, Hottier, Huckle, Huijse,
  Hurtado~Moreno, Illingworth, Jim{\'e}nez-Arranz, Jorissen, Juaristi~Campillo,
  Juhasz, Kaczmarek, Kallimanis, Kervella, Khanna, Kordopatis, Korn,
  K{\'o}sp{\'a}l, Kostrzewa-Rutkowska, Kruszy{\'n}ska, Lainey, Lambert, Lanza,
  Laporte, Latorre, Le~Campion, Lebreton, Lebzelter, Leccia, Leclerc,
  Lecoeur-Taibi, Lecoutre, Liao, Liberato, Licata, Lister, Liu,
  L{\'o}pez-Miralles, Loup, Madar{\'a}sz, Mahy, Makan, Manche, Manick, Mann,
  Manteiga, Marcellino, Marchant, Marconi, Mar{\'\i}n~Pina, Marinoni, Marshall,
  Mart{\'\i}n~Lozano, Martin~Polo, Mart{\'\i}n-Fleitas, Marton, Mas,
  Mascarenhas, Masip, Massalkhi, Mazeh, McMillan, Meichsner, Merc, Messina,
  M{\'e}sz{\'a}ros, Millar, Mints, Mohamed, Mohandasan, Molina, Molinaro,
  Moln{\'a}r, Monari, Mongui{\'o}, Montero, Monti, Morbidelli, Moreira, Morel,
  Morris, Mowlavi, Mudimadugula, Muraveva, Murphy, Musella, Nagy, Nardetto,
  Navarrete, O'Brien, Ogden, Oliveira, Ordenovic, Orenstein, {Ortiz de
  Landaluce}, Pagani, Pagano, Palacios~Calatayud, Palaversa, Palicio,
  Pallas-Quintela, Panem, Pawlak, Payne-Wardenaar, Pearson, Penttil{\"a},
  P{\'e}rez-Couto, Perina, Phillips, Pinamonti, Pineau, Plachy, Plum, Poggio,
  Polidoro, Pourbaix$^\dagger$, Price-Whelan, Pr{\v{s}}a, Pulone, Rainer,
  Raiteri, Ramos, Ramos-Lerate, Ratajczak, Re~Fiorentin, Reyl{\'e}, Rimoldini,
  Rios~Diaz, Ripepi, Riva, Rix, Rixon, Robichon, Robin, Romero-G{\'o}mez,
  Roquette, Rowell, Royer, Ruz~Mieres, Rybicki, Sadowski,
  S{\'a}ez~N{\'u}{\~n}ez, Sagrist{\`a}~Sell{\'e}s, Sairam, Saiz~Santos,
  Sanchez~Gimenez, Sanna, Santana-Ros, Sarasso, Sch{\"o}lch, Schultheis,
  Sciacca, S{\'e}gransan, Semczuk, Serpell, Shahaf, Siebert, Siltala, Slezak,
  Smart, Snaith, Solano, Soler-Terricabras, Solitro, Souami, Spoto, Squillante,
  Steele, Steidelm{\"u}ller, Stuhlinger, Szabados, Szil{\'a}gyi, Taris, Taylor,
  Teixeira, Tepper-Garcia, Thuillot, Tolomei, Tonello, Torra, Torralba~Elipe,
  Trabucchi, Trentin, Tsantaki, Turon, Ulla, Unger, van Leeuwen, Vanel,
  Vecchiato, Dirk, Vicente, Villar, Voutsinas, Weiler, Wicker, Wyrzykowski,
  Yoldas, Zalma, Zorec, Zucker, \& {\v{Z}}upi{{\'c}}}]{GaiaDR4}
{Gaia Collaboration}, Brown, A.~G.~A., Vallenari, A., {et~al.}
  2026{\natexlab{b}}, arXiv e-prints.
\newblock \doarXiv{2612.06191}

\bibitem[{{Gaia Collaboration} {et~al.}(2026{\natexlab{c}}){Gaia
  Collaboration}, Sozzetti, Pinamonti, Abbas, Babusiaux, Binnenfeld, Damerdji,
  Gosset, Hodgkin, Arenou, Bashi, Cantero~Mitjans, Delisle, Giacobbe, Holl,
  Kervella, Lattanzi, Pagano, Panuzzo, S{\'e}gransan, Tsantaki, Zucker, Brown,
  Vallenari, Sahlmann, de~Bruijne, Prusti, Bakker, Barbier, Biermann, Creevey,
  Ducourant, Evans, Eyer, Jordi, Klioner, Lammers, Lindegren, Luri, Mignard,
  Randich, Sartoretti, Smiljanic, Tanga, Teyssier, Walton, Aerts, Bailer-Jones,
  Bastian, Cropper, Drimmel, Hutton, Jansen, Katz, Nicolas, Soubiran,
  Th{\'e}venin, van Leeuwen, Andrae, Audard, Blomme, Casta{\~n}eda, De~Angeli,
  Fabricius, Fouesneau, Fr{\'e}mat, Galluccio, Guerrier, Heiter, Masana,
  Messineo, Nienartowicz, Pailler, Roux, Seabroke, Sordo, Gracia-Abril, Mora,
  Portell, Altmann, Benson, Berthier, Burgess, Busonero, Busso, C{\'a}novas,
  Carrasco, Carry, Cellino, Cheek, Clementini, Davidson, de~Teodoro,
  Delchambre, Dell'Oro, Fraile~Garcia, Garabato, Garc{\'\i}a-Lario,
  Garralda~Torres, Gavras, Haigron, Hambly, Harrison, Hatzidimitriou,
  Hern{\'a}ndez, Jamal, {Jevardat de Fombelle}, Jordan, Krone-Martins,
  Lanzafame, Lobel, L{\"o}ffler, Lorca, Marchal, Marrese, Moitinho,
  Montegriffo, Muinonen, Nu{\~n}ez~Campos, Oreshina-Slezak, Osborne, Pancino,
  Pauwels, Recio-Blanco, Riello, Robin, Roegiers, Sarro, Siopis, Smith,
  Utrilla, Weingrill, Zhao, {\'A}brah{\'a}m, Abreu~Aramburu, Ahmed, Akhmetov,
  Alessi, Almeida, Altavilla, {\'A}lvarez, Anders, Anderson, Anglada~Varela,
  Antoja, Baig, Baines, Baker, Balaguer-N{\'u}{\~n}ez, Balog, Barache,
  Barbieri, Barstow, Bartolom{\'e}, Bassilana, Baudeau, Becciani, Bellazzini,
  Beordo, Bernet, Bertolotto, Bertone, Bianchi, Bland-Hawthorn, Boch, Boeche,
  Boix~Duran, Bombrun, Bossini, Bouquillon, Braine, Bramante, Breedt,
  Brouillet, Bucciarelli, Butkevich, Buzzi, Caballero, Cabezas, Caffau,
  Cancelliere, Cantat-Gaudin, Capilla~Guilarte, Carballo, Carnerero,
  Casamiquela, Casey, Castellani, Castro-Ginard, Cesare, Chamarthi, Charlot,
  Chaudet, Chemin, Chiavassa, Chornay, Chosson, Chritin, Cooper, Cornez,
  Couanon, Cowell, Cristi-Cambiaso, Crosta, Crowley, Cruz~Reyes, Dafonte,
  Dal~Ponte, de~Laverny, De~March, De~Somma, de~Souza, de~Torres, del Peloso,
  Delbo, Delgado, Denglos, Dharmawardena, Di~Giacomo, Diener, Distefano,
  Dolding, Dolgakov, Dsilva, El-Badry, Enke, Escribano, Esquej, Fabrizio, Faes,
  Faigler, Fatovi{\'c}, Fedorets, Fernandez~Centeno,
  Fern{\'a}ndez-Hern{\'a}ndez, Fernique, Fienga, Figueras, Filipello, Fouron,
  Gai, Gaillard, Galinier, Garcia-Serrano, Garofalo, Gerlach, Geyer, Gilmore,
  Girona, Giuffrida, Gomboc, Gomez, Gonz{\'a}lez-N{\'u}{\~n}ez, Granvik,
  Gregori~Barrera, Grieger, Guerra, Guti{\'e}rrez-S{\'a}nchez, Harnqvist,
  Haywood, Helmi, Hidalgo, Hilger, Hobbs, Hottier, Huckle, Huijse,
  Hurtado~Moreno, Illingworth, Jim{\'e}nez-Arranz, Jorissen, Juaristi~Campillo,
  Juhasz, Kaczmarek, Kallimanis, Khanna, Kordopatis, Korn, K{\'o}sp{\'a}l,
  Kostrzewa-Rutkowska, Kruszy{\'n}ska, Lainey, Lambert, Lanza, Laporte,
  Latorre, Le~Campion, Lebreton, Lebzelter, Leccia, Leclerc, Lecoeur-Taibi,
  Lecoutre, Liao, Liberato, Licata, Lister, Liu, L{\'o}pez-Miralles, Loup,
  Madar{\'a}sz, Mahy, Makan, Manche, Manick, Mann, Manteiga, Marcellino,
  Marchant, Marconi, Mar{\'\i}n~Pina, Marinoni, Marshall, Mart{\'\i}n~Lozano,
  Martin~Polo, Mart{\'\i}n-Fleitas, Marton, Mas, Mascarenhas, Masip, Massalkhi,
  Mazeh, McMillan, Meichsner, Merc, Messina, M{\'e}sz{\'a}ros, Millar, Mints,
  Mohamed, Mohandasan, Molina, Molinaro, Moln{\'a}r, Monari, Mongui{\'o},
  Montero, Monti, Moreira, Morris, Mowlavi, Mudimadugula, Muraveva, Murphy,
  Musella, Nagy, Nardetto, Navarrete, O'Brien, Ogden, Oliveira, Ordenovic,
  Orenstein, {Ortiz de Landaluce}, Pagani, Palacios~Calatayud, Palaversa,
  Palicio, Pallas-Quintela, Pawlak, Payne-Wardenaar, Pearson, Penttil{\"a},
  P{\'e}rez-Couto, Perina, Phillips, Pineau, Plachy, Plum, Poggio, Polidoro,
  Pourbaix, Pr{\v{s}}a, Pulone, Rainer, Raiteri, Ramos, Ramos-Lerate,
  Ratajczak, Re~Fiorentin, Reyl{\'e}, Rimoldini, Rios~Diaz, Ripepi, Riva, Rix,
  Rixon, Robichon, Robin, Romero-G{\'o}mez, Rowell, Ruz~Mieres, Rybicki,
  Sadowski, S{\'a}ez~N{\'u}{\~n}ez, Sagrist{\`a}~Sell{\'e}s, Sairam,
  Saiz~Santos, Sanchez~Gimenez, Sanna, Santana-Ros, Sarasso, Sch{\"o}lch,
  Schultheis, Sciacca, Semczuk, Serpell, Shahaf, Siebert, Siltala, Slezak,
  Smart, Snaith, Solano, Soler-Terricabras, Solitro, Souami, Spoto, Squillante,
  Steele, Steidelm{\"u}ller, Stuhlinger, Szabados, Szil{\'a}gyi, Taris, Taylor,
  Teixeira, Tepper-Garcia, Thuillot, Tolomei, Tonello, Torra, Torralba~Elipe,
  Trabucchi, Trentin, Turon, Ulla, Unger, van Leeuwen, Vanel, Vecchiato, Dirk,
  Vicente, Villar, Voutsinas, Weiler, Wicker, Wyrzykowski, Yoldas, Zorec, \&
  {\v{Z}}upi{\'c}}]{Sozzetti2026}
{Gaia Collaboration}, Sozzetti, A., Pinamonti, M., {et~al.} 2026{\natexlab{c}},
  arXiv e-prints.
\newblock \doarXiv{2612.15775}

\bibitem[{{Gaia Collaboration} {et~al.}(2026{\natexlab{d}}){Gaia
  Collaboration}, S{\'e}gransan, Delisle, Sahlmann, Mazeh, Holl,
  Cantero~Mitjans, Arenou, Babusiaux, Barbieri, Pinamonti, Sozzetti, Brown,
  Vallenari, de~Bruijne, Prusti, Bakker, Barbier, Biermann, Creevey, Ducourant,
  Evans, Eyer, Jordi, Klioner, Lammers, Lindegren, Luri, Mignard, Randich,
  Sartoretti, Smiljanic, Tanga, Teyssier, Walton, Aerts, Bailer-Jones, Bastian,
  Cropper, Drimmel, Hutton, Jansen, Katz, Lattanzi, Nicolas, Soubiran,
  Th{\'e}venin, van Leeuwen, Andrae, Audard, Blomme, Casta{\~n}eda, De~Angeli,
  Fabricius, Fouesneau, Fr{\'e}mat, Galluccio, Guerrier, Heiter, Masana,
  Messineo, Nienartowicz, Pailler, Panuzzo, Roux, Seabroke, Sordo,
  Gracia-Abril, Mora, Portell, Altmann, Benson, Berthier, Burgess, Busonero,
  Busso, C{\'a}novas, Carrasco, Carry, Cellino, Cheek, Clementini, Damerdji,
  Davidson, de~Teodoro, Delchambre, Dell'Oro, Fraile~Garcia, Garabato,
  Garc{\'\i}a-Lario, Garralda~Torres, Gavras, Haigron, Hambly, Harrison,
  Hatzidimitriou, Hern{\'a}ndez, Hodgkin, Jamal, {Jevardat de Fombelle},
  Jordan, Krone-Martins, Lanzafame, Lobel, L{\"o}ffler, Lorca, Marchal,
  Marrese, Moitinho, Montegriffo, Muinonen, Nu{\~n}ez~Campos, Oreshina-Slezak,
  Osborne, Pancino, Pauwels, Recio-Blanco, Riello, Robin, Roegiers, Sarro,
  Siopis, Smith, Utrilla, Weingrill, Zhao, Abbas, {\'A}brah{\'a}m,
  Abreu~Aramburu, Ahmed, Akhmetov, Alessi, Almeida, Altavilla, {\'A}lvarez,
  Anders, Anderson, Anglada~Varela, Antoja, Baig, Baines, Baker,
  Balaguer-N{\'u}{\~n}ez, Balog, Barache, Barstow, Bartolom{\'e}, Bashi,
  Bassilana, Baudeau, Becciani, Bellazzini, Beordo, Bernet, Bertolotto,
  Bertone, Bianchi, Binnenfeld, Bland-Hawthorn, Boch, Boeche, Boix~Duran,
  Bombrun, Bossini, Bouquillon, Braine, Bramante, Breedt, Brouillet,
  Bucciarelli, Butkevich, Buzzi, Caballero, Cabezas, Caffau, Cancelliere,
  Cantat-Gaudin, Capilla~Guilarte, Carballo, Carnerero, Casamiquela, Casey,
  Castellani, Castro-Ginard, Cesare, Chamarthi, Charlot, Chaudet, Chemin,
  Chiavassa, Chornay, Chosson, Chritin, Cooper, Cornez, Couanon, Cowell,
  Cristi-Cambiaso, Crosta, Crowley, Cruz~Reyes, Dafonte, Dal~Ponte, David,
  de~Laverny, De~March, De~Somma, de~Souza, de~Torres, del Peloso, Delbo,
  Delgado, Denglos, Dharmawardena, Di~Giacomo, Diener, Distefano, Dolding,
  Dolgakov, Dsilva, El-Badry, Enke, Escribano, Esquej, Fabrizio, Faes, Faigler,
  Fatovi{\'c}, Fedorets, Fernandez~Centeno, Fern{\'a}ndez-Hern{\'a}ndez,
  Fernique, Fienga, Figueras, Filipello, Fouron, Gai, Gaillard, Galinier,
  Garcia-Serrano, Garofalo, Gerlach, Geyer, Giacobbe, Gilmore, Girona,
  Giuffrida, Gomboc, Gomez, Gonz{\'a}lez-N{\'u}{\~n}ez, Gosset, Granvik,
  Gregori~Barrera, Grieger, Guerra, Guti{\'e}rrez-S{\'a}nchez, Halbwachs,
  Harnqvist, Haywood, Helmi, Hidalgo, Hilger, Hobbs, Hottier, Huckle, Huijse,
  Hurtado~Moreno, Illingworth, Jim{\'e}nez-Arranz, Jorissen, Juaristi~Campillo,
  Juhasz, Kaczmarek, Kallimanis, Kervella, Khanna, Kordopatis, Korn,
  K{\'o}sp{\'a}l, Kostrzewa-Rutkowska, Kruszy{\'n}ska, Lainey, Lambert, Lanza,
  Laporte, Latorre, Le~Campion, Lebreton, Lebzelter, Leccia, Leclerc,
  Lecoeur-Taibi, Lecoutre, Liao, Liberato, Licata, Lister, Liu,
  L{\'o}pez-Miralles, Loup, Madar{\'a}sz, Mahy, Makan, Manche, Manick, Mann,
  Manteiga, Marcellino, Marchant, Marconi, Mar{\'\i}n~Pina, Marinoni, Marshall,
  Mart{\'\i}n~Lozano, Martin~Polo, Mart{\'\i}n-Fleitas, Marton, Mas,
  Mascarenhas, Masip, Massalkhi, McMillan, Meichsner, Merc, Messina,
  M{\'e}sz{\'a}ros, Millar, Mints, Mohamed, Mohandasan, Molina, Molinaro,
  Moln{\'a}r, Monari, Mongui{\'o}, Montero, Monti, Moreira, Morris, Mowlavi,
  Mudimadugula, Muraveva, Murphy, Musella, Nagy, Nardetto, Navarrete, O'Brien,
  Ogden, Oliveira, Ordenovic, Orenstein, {Ortiz de Landaluce}, Pagani, Pagano,
  Palacios~Calatayud, Palaversa, Palicio, Pallas-Quintela, Pawlak,
  Payne-Wardenaar, Pearson, Penttil{\"a}, P{\'e}rez-Couto, Perina, Phillips,
  Pineau, Plachy, Plum, Poggio, Polidoro, Pourbaix, Pr{\v{s}}a, Pulone, Rainer,
  Raiteri, Ramos, Ramos-Lerate, Ratajczak, Re~Fiorentin, Reyl{\'e}, Rimoldini,
  Rios~Diaz, Ripepi, Riva, Rix, Rixon, Robichon, Robin, Romero-G{\'o}mez,
  Rowell, Ruz~Mieres, Rybicki, Sadowski, S{\'a}ez~N{\'u}{\~n}ez,
  Sagrist{\`a}~Sell{\'e}s, Sairam, Saiz~Santos, Sanchez~Gimenez, Sanna,
  Santana-Ros, Sarasso, Sch{\"o}lch, Schultheis, Sciacca, Semczuk, Serpell,
  Shahaf, Siebert, Siltala, Slezak, Smart, Snaith, Solano, Soler-Terricabras,
  Solitro, Souami, Spoto, Squillante, Steele, Steidelm{\"u}ller, Stuhlinger,
  Szabados, Szil{\'a}gyi, Taris, Taylor, Teixeira, Tepper-Garcia, Thuillot,
  Tolomei, Tonello, Torra, Torralba~Elipe, Trabucchi, Trentin, Tsantaki, Turon,
  Ulla, Unger, van Leeuwen, Vanel, Vecchiato, Dirk, Vicente, Villar, Voutsinas,
  Weiler, Wicker, Wyrzykowski, Yoldas, Zorec, Zucker, \&
  {\v{Z}}upi{\'c}}]{Segransan2026}
{Gaia Collaboration}, S{\'e}gransan, D., Delisle, J.-B., {et~al.}
  2026{\natexlab{d}}, arXiv e-prints.
\newblock \doarXiv{2612.06171}

\bibitem[{Gascheau(1843)}]{Gascheau1843}
Gascheau, M. 1843, Comptes Rendus de l'Acad{\'e}mie des Sciences, 16, 393

\bibitem[{Gilbert {et~al.}(2026)Gilbert, Howard, Handley, \&
  Giacalone}]{Gilbert2026}
Gilbert, G.~J., Howard, A.~W., Handley, L.~B., \& Giacalone, S. 2026, arXiv
  e-prints.
\newblock \doarXiv{2612.37650}

\bibitem[{Halbwachs {et~al.}(2023)Halbwachs, Pourbaix, Arenou, Galluccio,
  Guillout, Bauchet, Marchal, Sadowski, \& Teyssier}]{Halbwachs2023}
Halbwachs, J.-L., Pourbaix, D., Arenou, F., {et~al.} 2023, \aap, 674, A9,
  \dodoi{10.1051/0004-6361/202243969}

\bibitem[{Harris {et~al.}(2020)Harris, Millman, van~der Walt, Gommers,
  Virtanen, Cournapeau, Wieser, Taylor, Berg, Smith, Kern, Picus, Hoyer, van
  Kerkwijk, Brett, Haldane, {Fern{\'a}ndez del R{\'\i}o}, Wiebe, Peterson,
  G{\'e}rard-Marchant, Sheppard, Reddy, Weckesser, Abbasi, Gohlke, \&
  Oliphant}]{Harris2020}
Harris, C.~R., Millman, K.~J., van~der Walt, S.~J., {et~al.} 2020, \nat, 585,
  357, \dodoi{10.1038/s41586-020-2649-2}

\bibitem[{Heller(2012)}]{Heller2012}
Heller, R. 2012, \aap, 545, L8, \dodoi{10.1051/0004-6361/201220003}

\bibitem[{Heller \& Barnes(2013)}]{Heller2013}
Heller, R., \& Barnes, R. 2013, Astrobiology, 13, 18,
  \dodoi{10.1089/ast.2012.0859}

\bibitem[{Heller \& Barnes(2015)}]{HellerBarnes2015}
---. 2015, International Journal of Astrobiology, 14, 335,
  \dodoi{10.1017/S1473550413000463}

\bibitem[{Heller \& Hippke(2024)}]{Heller2024}
Heller, R., \& Hippke, M. 2024, Nature Astronomy, 8, 193,
  \dodoi{10.1038/s41550-023-02148-w}

\bibitem[{Heller \& Pudritz(2015)}]{Heller2015}
Heller, R., \& Pudritz, R. 2015, \aap, 578, A19,
  \dodoi{10.1051/0004-6361/201425487}

\bibitem[{Heller \& Pudritz(2016)}]{Heller2016}
Heller, R., \& Pudritz, R.~E. 2016, Astrobiology, 16, 259,
  \dodoi{10.1089/ast.2015.1358}

\bibitem[{Heller {et~al.}(2014)Heller, Williams, Kipping, Limbach, Turner,
  Greenberg, Sasaki, Bolmont, Grasset, Lewis, Barnes, \& Zuluaga}]{Heller2014}
Heller, R., Williams, D., Kipping, D., {et~al.} 2014, Astrobiology, 14, 798,
  \dodoi{10.1089/ast.2014.1147}

\bibitem[{Hill {et~al.}(2023)Hill, Bott, Dalba, Fetherolf, Kane, Kopparapu, Li,
  \& Ostberg}]{Hill2023}
Hill, M.~L., Bott, K., Dalba, P.~A., {et~al.} 2023, \aj, 165, 34,
  \dodoi{10.3847/1538-3881/aca1c0}

\bibitem[{Hill {et~al.}(2018)Hill, Kane, Seperuelo~Duarte, Kopparapu, Gelino,
  \& Wittenmyer}]{Hill2018}
Hill, M.~L., Kane, S.~R., Seperuelo~Duarte, E., {et~al.} 2018, \apj, 860, 67,
  \dodoi{10.3847/1538-4357/aac384}

\bibitem[{Hinkel \& Kane(2013)}]{Hinkel2013}
Hinkel, N.~R., \& Kane, S.~R. 2013, \apj, 774, 27,
  \dodoi{10.1088/0004-637X/774/1/27}

\bibitem[{Holl {et~al.}(2023)Holl, Fabricius, Portell, Lindegren, Panuzzo,
  Bernet, Casta{\~n}eda, {Jevardat de Fombelle}, Audard, Ducourant, Harrison,
  Evans, Busso, Sozzetti, Gosset, Arenou, De~Angeli, Riello, Eyer, Rimoldini,
  Gavras, Mowlavi, Nienartowicz, Lecoeur-Ta{\"\i}bi, Garc{\'\i}a-Lario, \&
  Pourbaix}]{Holl2023a}
Holl, B., Fabricius, C., Portell, J., {et~al.} 2023, \aap, 674, A25,
  \dodoi{10.1051/0004-6361/202245353}

\bibitem[{Holman \& Wiegert(1999)}]{HolmanWiegert1999}
Holman, M.~J., \& Wiegert, P.~A. 1999, \aj, 117, 621, \dodoi{10.1086/300695}

\bibitem[{Hopper {et~al.}(2026)Hopper, Limbach, \& Bowens-Rubin}]{Hopper2026}
Hopper, S., Limbach, M.~A., \& Bowens-Rubin, R. 2026, \aj,
  \dodoi{10.3847/1538-3881/aeba7f}

\bibitem[{Hoy {et~al.}(2026)Hoy, Zurlo, Pe{\~n}a~R., K{\"o}hler, Desidera,
  Gratton, Lazzoni, Petrus, Rodler, Smoker, D'Orazi, Carleo, \&
  Giovannini}]{Hoy2026}
Hoy, K., Zurlo, A., Pe{\~n}a~R., P.~A., {et~al.} 2026, Nature,
  \dodoi{10.1038/s41586-026-10751-w}

\bibitem[{Hunter(2007)}]{Hunter2007}
Hunter, J.~D. 2007, Computing in Science and Engineering, 9, 90,
  \dodoi{10.1109/MCSE.2007.55}

\bibitem[{Isaacson {et~al.}(2017)Isaacson, Siemion, Marcy, Lebofsky, Price,
  MacMahon, Croft, DeBoer, Hickish, Werthimer, Sheikh, Hellbourg, \&
  Enriquez}]{Isaacson2017}
Isaacson, H., Siemion, A.~P.~V., Marcy, G.~W., {et~al.} 2017, \pasp, 129,
  054501, \dodoi{10.1088/1538-3873/aa5800}

\bibitem[{Johnson {et~al.}(2010)Johnson, Aller, Howard, \& Crepp}]{Johnson2010}
Johnson, J.~A., Aller, K.~M., Howard, A.~W., \& Crepp, J.~R. 2010, \pasp, 122,
  905, \dodoi{10.1086/655775}

\bibitem[{Kaib {et~al.}(2013)Kaib, Raymond, \& Duncan}]{Kaib2013}
Kaib, N.~A., Raymond, S.~N., \& Duncan, M. 2013, \nat, 493, 381,
  \dodoi{10.1038/nature11780}

\bibitem[{Kaltenegger \& Faherty(2021)}]{Kaltenegger2021}
Kaltenegger, L., \& Faherty, J.~K. 2021, \nat, 594, 505,
  \dodoi{10.1038/s41586-021-03596-y}

\bibitem[{Kane(2025)}]{Kane2025}
Kane, S.~R. 2025, \aj, 170, 329, \dodoi{10.3847/1538-3881/ae17c9}

\bibitem[{Kane {et~al.}(2016)Kane, Hill, Kasting, Kopparapu, Quintana, Barclay,
  Batalha, Borucki, Ciardi, Haghighipour, Hinkel, Kaltenegger, Selsis, \&
  Torres}]{Kane2016}
Kane, S.~R., Hill, M.~L., Kasting, J.~F., {et~al.} 2016, \apj, 830, 1,
  \dodoi{10.3847/0004-637X/830/1/1}

\bibitem[{Kipping(2026)}]{Kipping2026}
Kipping, D. 2026, arXiv e-prints.
\newblock \doarXiv{2609.05301}

\bibitem[{Kipping {et~al.}(2022)Kipping, Bryson, Burke, Christiansen,
  Hardegree-Ullman, Quarles, Hansen, Szul{\'a}gyi, \& Teachey}]{Kipping2022}
Kipping, D., Bryson, S., Burke, C., {et~al.} 2022, Nature Astronomy, 6, 367,
  \dodoi{10.1038/s41550-021-01539-1}

\bibitem[{Kipping {et~al.}(2024)Kipping, Teachey, Yahalomi, Cassese, Quarles,
  Bryson, Hansen, Szul{\'a}gyi, Burke, \& Hardegree-Ullman}]{Kipping2024}
Kipping, D., Teachey, A., Yahalomi, D.~A., {et~al.} 2024, arXiv e-prints.
\newblock \doarXiv{2401.10333}

\bibitem[{Kopparapu {et~al.}(2014)Kopparapu, Ramirez, SchottelKotte, Kasting,
  Domagal-Goldman, \& Eymet}]{Kopparapu2014}
Kopparapu, R.~K., Ramirez, R.~M., SchottelKotte, J., {et~al.} 2014, \apjl, 787,
  L29, \dodoi{10.1088/2041-8205/787/2/L29}

\bibitem[{Kopparapu {et~al.}(2013)Kopparapu, Ramirez, Kasting, Eymet, Robinson,
  Mahadevan, Terrien, Domagal-Goldman, Meadows, \& Deshpande}]{Kopparapu2013}
Kopparapu, R.~K., Ramirez, R., Kasting, J.~F., {et~al.} 2013, \apj, 765, 131,
  \dodoi{10.1088/0004-637X/765/2/131}

\bibitem[{Kreidberg {et~al.}(2019)Kreidberg, Luger, \& Bedell}]{Kreidberg2019}
Kreidberg, L., Luger, R., \& Bedell, M. 2019, \apjl, 877, L15,
  \dodoi{10.3847/2041-8213/ab20c8}

\bibitem[{Lallement {et~al.}(2022)Lallement, Vergely, Babusiaux, \&
  Cox}]{Lallement2022}
Lallement, R., Vergely, J.-L., Babusiaux, C., \& Cox, N.~L.~J. 2022, \aap, 661,
  A147, \dodoi{10.1051/0004-6361/202142846}

\bibitem[{Lammers \& Winn(2025)}]{Lammers2025}
Lammers, C., \& Winn, J.~N. 2025, arXiv e-prints.
\newblock \doarXiv{2511.04673}

\bibitem[{Lammers \& Winn(2026)}]{LammersWinn2026}
---. 2026, arXiv e-prints.
\newblock \doarXiv{2612.37695}

\bibitem[{Laughlin \& Chambers(2002)}]{Laughlin2002}
Laughlin, G., \& Chambers, J.~E. 2002, \aj, 124, 592, \dodoi{10.1086/341173}

\bibitem[{Leleu {et~al.}(2015)Leleu, Robutel, \& Correia}]{Leleu2015}
Leleu, A., Robutel, P., \& Correia, A.~C.~M. 2015, \aap, 581, A128,
  \dodoi{10.1051/0004-6361/201526175}

\bibitem[{Leleu {et~al.}(2017)Leleu, Robutel, Correia, \&
  Lillo-Box}]{Leleu2017}
Leleu, A., Robutel, P., Correia, A.~C.~M., \& Lillo-Box, J. 2017, \aap, 599,
  L7, \dodoi{10.1051/0004-6361/201630073}

\bibitem[{Li {et~al.}(2026)Li, Currie, Li, El~Morsy, Lubin, {et~al.}}]{LiJ2026}
Li, J., Currie, T., Li, Y., {et~al.} 2026, arXiv e-prints.
\newblock \doarXiv{2611.31419}

\bibitem[{Lillo-Box {et~al.}(2018)Lillo-Box, Barrado, Figueira, Leleu, Santos,
  Correia, Robutel, \& Faria}]{LilloBox2018}
Lillo-Box, J., Barrado, D., Figueira, P., {et~al.} 2018, \aap, 609, A96,
  \dodoi{10.1051/0004-6361/201730652}

\bibitem[{Limbach {et~al.}(2026)Limbach, Dacus, Kotten, Lane, Lustig-Yaeger,
  MacDonald, Robinson, Ruffio, \& Vanderburg}]{Limbach2026}
Limbach, M.~A., Dacus, B., Kotten, B., {et~al.} 2026, arXiv e-prints,
  arXiv:2601.20002.
\newblock \doarXiv{2601.20002}

\bibitem[{Lucy \& Sweeney(1971)}]{Lucy1971}
Lucy, L.~B., \& Sweeney, M.~A. 1971, \aj, 76, 544, \dodoi{10.1086/111159}

\bibitem[{McKinney(2010)}]{McKinney2010}
McKinney, W. 2010, in Proceedings of the 9th Python in Science Conference, 56,
  \dodoi{10.25080/Majora-92bf1922-00a}

\bibitem[{M{\'e}ndez \& Rivera-Valent{\'\i}n(2017)}]{Mendez2017}
M{\'e}ndez, A., \& Rivera-Valent{\'\i}n, E.~G. 2017, \apjl, 837, L1,
  \dodoi{10.3847/2041-8213/aa5f13}

\bibitem[{Nagpal {et~al.}(2026)Nagpal, Lu, Rice, Modak, Hamilton, Price-Whelan,
  Powell, \& Behmard}]{Nagpal2026}
Nagpal, V., Lu, T., Rice, M., {et~al.} 2026, arXiv e-prints.
\newblock \doarXiv{2611.15913}

\bibitem[{Naoz(2016)}]{Naoz2016}
Naoz, S. 2016, \araa, 54, 441, \dodoi{10.1146/annurev-astro-081915-023315}

\bibitem[{Nauenberg(2002)}]{Nauenberg2002}
Nauenberg, M. 2002, \aj, 124, 2332.
\newblock \doarXiv{astro-ph/0204228}

\bibitem[{Ochsenbein {et~al.}(2000)Ochsenbein, Bauer, \&
  Marcout}]{Ochsenbein2000}
Ochsenbein, F., Bauer, P., \& Marcout, J. 2000, \aaps, 143, 23,
  \dodoi{10.1051/aas:2000169}

\bibitem[{Patel {et~al.}(2025)Patel, Quarles, Weinberg, \& Cuntz}]{Patel2025}
Patel, S.~D., Quarles, B., Weinberg, N.~N., \& Cuntz, M. 2025, arXiv e-prints,
  arXiv:2511.03625.
\newblock \doarXiv{2511.03625}

\bibitem[{Perdelwitz {et~al.}(2024)Perdelwitz, Trifonov, Teklu, Sreenivas, \&
  Tal-Or}]{Perdelwitz2024}
Perdelwitz, V., Trifonov, T., Teklu, J.~T., Sreenivas, K.~R., \& Tal-Or, L.
  2024, \aap, 683, A125.
\newblock \doarXiv{2311.12438}

\bibitem[{P{\'e}rez-Rodrigo \& Rebollido(2026)}]{PerezRodrigo2026}
P{\'e}rez-Rodrigo, A., \& Rebollido, I. 2026, arXiv e-prints, arXiv:2609.07320.
\newblock \doarXiv{2609.07320}

\bibitem[{Petigura {et~al.}(2026)Petigura, Bowler, Weiss, Isaacson, Biddle,
  {et~al.}}]{Petigura2026}
Petigura, E.~A., Bowler, B.~P., Weiss, L.~M., {et~al.} 2026, arXiv e-prints.
\newblock \doarXiv{2612.37897}

\bibitem[{Pourbaix {et~al.}(2004)Pourbaix, Tokovinin, Batten, Fekel, Hartkopf,
  Levato, Morrell, Torres, \& Udry}]{Pourbaix2004}
Pourbaix, D., Tokovinin, A.~A., Batten, A.~H., {et~al.} 2004, \aap, 424, 727,
  \dodoi{10.1051/0004-6361:20041213}

\bibitem[{Price {et~al.}(2020)Price, Enriquez, Brzycki, Croft, Czech, DeBoer,
  DeMarines, Foster, Gajjar, Gizani, Hellbourg, Isaacson, Lacki, Lebofsky,
  MacMahon, de~Pater, Siemion, Werthimer, Green, Kaczmarek, Maddalena, Mader,
  Drew, \& Worden}]{Price2020}
Price, D.~C., Enriquez, J.~E., Brzycki, B., {et~al.} 2020, \aj, 159, 86,
  \dodoi{10.3847/1538-3881/ab65f1}

\bibitem[{Ramirez~Delgado {et~al.}(2026)Ramirez~Delgado, Bedell, Casey,
  Yahalomi, Price-Whelan, \& Holl}]{RamirezDelgado2026}
Ramirez~Delgado, V., Bedell, M., Casey, A.~R., {et~al.} 2026, arXiv e-prints.
\newblock \doarXiv{2612.27324}

\bibitem[{Rein \& Liu(2012)}]{Rein2012}
Rein, H., \& Liu, S.-F. 2012, \aap, 537, A128,
  \dodoi{10.1051/0004-6361/201118085}

\bibitem[{Rein \& Tamayo(2015)}]{Rein2015}
Rein, H., \& Tamayo, D. 2015, \mnras, 452, 376, \dodoi{10.1093/mnras/stv1257}

\bibitem[{Robutel \& Leleu(2024)}]{Robutel2024}
Robutel, P., \& Leleu, A. 2024, arXiv e-prints.
\newblock \doarXiv{2402.15168}

\bibitem[{Rosario-Franco {et~al.}(2020)Rosario-Franco, Quarles, Musielak, \&
  Cuntz}]{RosarioFranco2020}
Rosario-Franco, M., Quarles, B., Musielak, Z.~E., \& Cuntz, M. 2020, \aj, 159,
  260, \dodoi{10.3847/1538-3881/ab89a7}

\bibitem[{Sahlmann {et~al.}(2026)Sahlmann, Delisle, Holl, S{\'e}gransan,
  Sozzetti, Pinamonti, Barbato, Barbieri, Cantero, Chritin, Giacobbe, Lattanzi,
  Licata, Arenou, Barbier, Gavras, Gracia-Abril, Leclerc, Mohamed, Polidoro,
  Portell, Roux, Sadowski, \& Teyssier}]{Sahlmann2026}
Sahlmann, J., Delisle, J.-B., Holl, B., {et~al.} 2026, arXiv e-prints.
\newblock \doarXiv{2612.02820}

\bibitem[{Stefansson {et~al.}(2025)Stefansson, Mahadevan, Winn, Marcussen,
  Kanodia, Albrecht, Fitzmaurice, Mikulskitye, Ca{\~n}as, Espinoza-Retamal,
  Zwart, Krolikowski, Hotnisky, Robertson, Alvarado-Montes, Bender, Blake,
  Callingham, Cochran, Delamer, Diddams, Dong, Fernandes, Giovanazzi,
  Halverson, Libby-Roberts, Logsdon, McElwain, Ninan, Rajagopal, Reji, Roy,
  Schwab, \& Wright}]{Stefansson2025}
Stefansson, G., Mahadevan, S., Winn, J.~N., {et~al.} 2025, \aj, 169, 107,
  \dodoi{10.3847/1538-3881/ada9e1}

\bibitem[{Teachey \& Kipping(2018)}]{Teachey2018}
Teachey, A., \& Kipping, D.~M. 2018, Science Advances, 4, eaav1784,
  \dodoi{10.1126/sciadv.aav1784}

\bibitem[{Trifonov {et~al.}(2020)Trifonov, Tal-Or, Zechmeister, Kaminski,
  Zucker, \& Mazeh}]{Trifonov2020}
Trifonov, T., Tal-Or, L., Zechmeister, M., {et~al.} 2020, \aap, 636, A74,
  \dodoi{10.1051/0004-6361/201936686}

\bibitem[{Vanderburg {et~al.}(2026)Vanderburg, Limbach, Tang, Garza,
  Barry-Taylor, Barrera, Ashtari, De~Furio, Adams, Barber, Cugno, Fortney,
  Franson, Kotten, Kraus, Ju, Mann, McCarthy, Mercader-Perez, Rogers,
  Soares-Furtado, Stevenson, Vos, \& Wilson}]{Vanderburg2026}
Vanderburg, A., Limbach, M.~A., Tang, Y., {et~al.} 2026, \apjl,
  \dodoi{10.3847/2041-8213/aec1da}

\bibitem[{Vergely {et~al.}(2022)Vergely, Lallement, \& Cox}]{Vergely2022}
Vergely, J.~L., Lallement, R., \& Cox, N.~L.~J. 2022, \aap, 664, A174,
  \dodoi{10.1051/0004-6361/202243319}

\bibitem[{Virtanen {et~al.}(2020)Virtanen, Gommers, Oliphant, Haberland, Reddy,
  Cournapeau, Burovski, Peterson, Weckesser, Bright, van~der Walt, Brett,
  Wilson, Millman, Mayorov, Nelson, Jones, Kern, Larson, Carey, Polat, Feng,
  Moore, VanderPlas, Laxalde, Perktold, Cimrman, Henriksen, Quintero, Harris,
  Archibald, Ribeiro, Pedregosa, van Mulbregt, \& {SciPy 1.0
  Contributors}}]{Virtanen2020}
Virtanen, P., Gommers, R., Oliphant, T.~E., {et~al.} 2020, Nature Methods, 17,
  261, \dodoi{10.1038/s41592-019-0686-2}

\bibitem[{Wagner {et~al.}(2025)Wagner, Douglas, Ertel, Grattan, Worden, Sanghi,
  Quarles, \& Beichman}]{Wagner2025}
Wagner, K., Douglas, E., Ertel, S., {et~al.} 2025, \apjl, 991, L44.
\newblock \doarXiv{2509.13513}

\bibitem[{Wagner {et~al.}(2026)Wagner, Seung, Apai, Biancalani, Bendek, Hasler,
  Kostogryz, Krishnamurthy, L{\'o}pez-Morales, McGill, Plavchan, Rackham,
  Shapiro, Tuchow, Worden, \& Zhou}]{Wagner2026}
Wagner, K., Seung, S., Apai, D., {et~al.} 2026, arXiv e-prints.
\newblock \doarXiv{2606.28523}

\bibitem[{Williams {et~al.}(1997)Williams, Kasting, \& Wade}]{Williams1997}
Williams, D.~M., Kasting, J.~F., \& Wade, R.~A. 1997, \nat, 385, 234,
  \dodoi{10.1038/385234a0}

\bibitem[{Williams \& Pollard(2002)}]{Williams2002}
Williams, D.~M., \& Pollard, D. 2002, International Journal of Astrobiology, 1,
  61, \dodoi{10.1017/S1473550402001064}

\bibitem[{Winn(2022)}]{Winn2022}
Winn, J.~N. 2022, \aj, 164, 196, \dodoi{10.3847/1538-3881/ac9126}

\bibitem[{Wlodarczyk-Sroka {et~al.}(2020)Wlodarczyk-Sroka, Garrett, \&
  Siemion}]{Wlodarczyk2020}
Wlodarczyk-Sroka, B.~S., Garrett, M.~A., \& Siemion, A.~P.~V. 2020, \mnras,
  498, 5720, \dodoi{10.1093/mnras/staa2672}

\bibitem[{Yahalomi {et~al.}(2026)Yahalomi, Lu, Tran, Cassese, Bedell,
  {et~al.}}]{Yahalomi2026}
Yahalomi, D.~A., Lu, T., Tran, Q.~H., {et~al.} 2026, arXiv e-prints.
\newblock \doarXiv{2611.41873}

\bibitem[{Yee(2026)}]{Yee2026}
Yee, S.~W. 2026, arXiv e-prints.
\newblock \doarXiv{2612.34337}

\bibitem[{Zakamska {et~al.}(2011)Zakamska, Pan, \& Ford}]{Zakamska2011}
Zakamska, N.~L., Pan, M., \& Ford, E.~B. 2011, \mnras, 410, 1895,
  \dodoi{10.1111/j.1365-2966.2010.17570.x}

\bibitem[{Zhang {et~al.}(2026)Zhang, Wang, Ma, Chen, Wang,
  {et~al.}}]{ZhangZ2026}
Zhang, Z., Wang, W., Ma, X., {et~al.} 2026, arXiv e-prints.
\newblock \doarXiv{2603.27215}

\bibitem[{Ziegler {et~al.}(2026)Ziegler, Baranec, Salama, Brice{\~n}o, \&
  Riddle}]{Ziegler2026}
Ziegler, C., Baranec, C., Salama, M., Brice{\~n}o, C., \& Riddle, R. 2026,
  arXiv e-prints.
\newblock \doarXiv{2612.17811}

\end{thebibliography}
